\documentclass[aps,prl,reprint,nofootinbib]{revtex4-2}

\usepackage{amsmath,amssymb,mathtools,bm}
\usepackage{braket}
\usepackage{physics}
\usepackage{hyperref}
\usepackage{enumitem}
\usepackage{xcolor}
\usepackage{tcolorbox}
\usepackage{multirow}
\usepackage{subcaption}
\usepackage{ulem}
\usepackage{array}

\hypersetup{colorlinks=true,linkcolor=blue,citecolor=blue,urlcolor=blue}

\newcommand{\beq}{\begin{eqnarray}}
\newcommand{\eeq}{\end{eqnarray}}

\ifdefined\BuildCompanionLabels
  \def\MainTextOnly{}
\fi

\makeatletter
\newcommand{\LoadCompanionLabels}[1]{%
  \ifdefined\BuildCompanionLabels\else
    \@input{#1.refs}%
  \fi
}
\makeatother

\newcommand{\PaperTitle}{Poisoning Across the Gap in Gap-Engineered Transmons}
\newcommand{\PaperAuthors}{%
  \author{Keiran Lewellen}%
  \author{Haoyu Guo}%
  \author{Debanjan Chowdhury}%
  \affiliation{Department of Physics, Cornell University, Ithaca NY 14853.}%
  \date{\today}%
}

\usepackage{subfiles}
\ifSubfilesClassLoaded{}{%
  \ifdefined\MainTextOnly
    \LoadCompanionLabels{supp}%
  \fi
}

\begin{document}

\title{\PaperTitle}
\PaperAuthors

\begin{abstract}
Josephson junctions in superconducting qubits are commonly modeled as collections of weakly transmitting conduction channels. Recent spectroscopy experiments have challenged this picture, but competing explanations involving stray inductances leave the prevalence of strong channels unresolved. Motivated by this, we investigate whether quasiparticle poisoning in gap-engineered transmons is sensitive to microscopic channel strength. We develop a theory of quasiparticle scattering in the presence of strong channels and a finite capacitive shunt, using a Lippmann-Schwinger formalism. For gap engineered junctions, this theory permits Andreev processes where a quasiparticle allows a qubit to decay while not asymptotically crossing the junction. These processes are not prevented by gap-engineering, and their higher order nature makes them sensitive to conduction channel strength. We additionally identify metastable hybridized states that give rise to resonances in quasiparticle-induced relaxation probabilities and quasiparticle scattering times. We discuss how the protection offered by gap engineering is weakened by these processes and address the viability of using residual quasiparticle poisoning to bound channel strengths. 
\end{abstract}

\maketitle

\begin{figure}[t]
    \centering
    \includegraphics[width=0.9\linewidth]{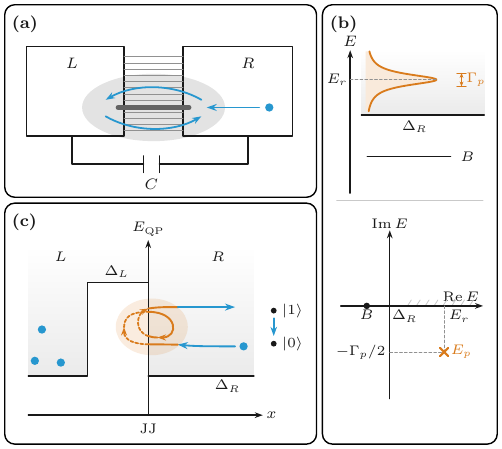}
\caption{
(a) A capacitive junction ($C$) with predominantly weak channels and a strong channel that individually contributes a disproportionally large fraction of the Josephson energy.
Due to repeated tunneling across the channel (blue arrows), a quasiparticle develops an Andreev-dressing that hybridizes it with the junction state.
(b) Hybridization gives rise to a below gap bound state ($B$) as well as above gap resonances associated with corresponding complex resonance poles.
The width of the resonance is controlled by the imaginary component $\Gamma_p$ of the pole at energy $E_p = E_r -i\Gamma_p/2$.
(c) Processes involving an even number of tunneling events provide an open error channel for the qubit to decay from $\ket{1}$ to $\ket{0}$ that is only weakly suppressed by the gap difference, $\Delta_L-\Delta_R$.
Such processes are enhanced at resonances.\label{fig:mechanism-schematic}}
\end{figure}

\textit{Introduction.-}
Josephson junctions provide the nonlinearity needed to construct controllable superconducting qubits, including transmons and fluxonium~\cite{koch2007chargeinsensitive,manucharyan2009fluxonium}.
Understanding the processes that limit their coherence is essential to improving these devices.
One such process is quasiparticle poisoning.
Despite the low operating temperatures of superconducting qubits, significant populations of nonequilibrium quasiparticles are routinely observed~\cite{glazman2021bogoliubov,aumentado2004nonequilibrium,shaw2008kinetics,lenander2011measurement,riste2013millisecond,pop2014coherent,vool2014nonpoissonian,wang2014measurement,bespalov2016howmany,serniak2018hot,serniak2019direct,diamond2022distinguishing,connolly2024coexistence}.
These quasiparticles can tunnel across a Josephson junction and exchange energy with the qubit.
Such processes contribute significantly to relaxation and dephasing in modern devices~\cite{serniak2018hot,serniak2019direct,diamond2022distinguishing}.

Poisoning becomes more severe during quasiparticle bursts.
Environmental radiation and phonon-mediated pair breaking can temporarily increase the nonequilibrium quasiparticle population across a chip, producing correlated errors in multi-qubit devices~\cite{vepsalainen2020ionizing,wilen2021correlated,cardani2021reducing,martinis2021saving,mcewen2022resolving,yelton2024phonon,liu2024pairbreaking}.
A promising mitigation strategy is ``gap engineering", in which the superconducting gap on one side of a junction is increased relative to the other.
A quasiparticle near the smaller gap cannot transfer to the higher-gap lead if its available energy, including energy released by the qubit, is insufficient to reach the final-state threshold.
By blocking this transfer, gap engineering reduces the associated qubit errors~\cite{riwar2019efficient,marchegiani2022quasiparticles}, as demonstrated in recent experiments~\cite{sun2012measurements,kamenov2024suppression,mcewen2024resisting}.

Standard theoretical descriptions of gap engineering assume weak conduction channels, whose combined Josephson potential is approximately sinusoidal~\cite{martinis2004superconducting,glazman2021bogoliubov}. However, evidence of nanoscale inhomogeneity in AlO$_x$ barriers calls this assumption into question~\cite{zeng2015direct,bayros2024pinholes,kim2026fabricationhistory}.
Models allowing strong individual channels and their associated higher Josephson harmonics improve agreement with transmon spectra across multiple devices by orders of magnitude~\cite{willsch2024josephsonharmonics}.
These analyses suggest that there may exist strong channels that individually contribute a disproportionally large fraction of the total Josephson energy; notably ``strong" does not imply non-perturbative.
Other measurements have attributed observed harmonics primarily to stray circuit inductance and place tighter bounds on individual channel contributions~\cite{kim2025seriesinductance}.
Stray inductance, however, gives poor fits to the data of Ref.~\cite{willsch2024josephsonharmonics}.
The microscopic distribution of channel transparencies therefore remains an open experimental question and may depend strongly on fabrication methods~\cite{kim2025seriesinductance}.

The possibility of strong channels in real devices raises a question of both fundamental and practical interest regarding quasiparticle poisoning and its possible suppression by gap engineering.
Standard theories treat quasiparticle transfer in the ``tunneling limit", retaining scattering amplitudes to first order in the quasiparticle tunneling Hamiltonian~\cite{catelani2011relaxationflux,catelani2011relaxationfrequency,catelani2012decoherence}.
These single-hop processes transfer the quasiparticle between leads and are energetically forbidden below the transfer threshold in a gap-engineered junction.
Higher-order processes in which a quasiparticle coherently tunnels across the junction an even number of times can instead leave it in its original lead while exchanging energy with the qubit -- a process we refer to as \textit{inelastic reflection}.
Importantly, gap engineering does not energetically forbid inelastic reflection.
Such processes can be neglected for weak channels in a nearly homogeneous junction~\cite{catelani2012decoherence}, but this need not remain valid for the stronger channels suggested by Ref.~\cite{willsch2024josephsonharmonics}.
Earlier work established inelastic reflection through two-hop processes in charge qubits focusing on the effects of disorder~\cite{Lutchyn_2007}.

In this work, we develop a Lippmann-Schwinger scattering theory that resums repeated quasiparticle tunneling in transmons.
This extends recent descriptions of Andreev bound states in transmons~\cite{houzet2023oddparity,houzet2026absqubit} to continuum quasiparticles dressed by repeated tunneling and the dynamical response of the transmon phase (Fig.~\ref{fig:mechanism-schematic}).
We find that inelastic reflection through strong channels sets an effective error plateau over the gap range studied.
For the smaller single-channel contributions to the Josephson energy predicted by Ref.~\cite{kim2025seriesinductance}, gap engineering can suppress the relaxation rate by over $10^4$, for junction parameters similar to Ref.~\cite{mcewen2024resisting} and experimentally inferred quasiparticle temperatures~\cite{connolly2024coexistence,mcewen2024resisting,nho2026recovery}. 
However, for the larger single-channel contributions found by Ref.~\cite{willsch2024josephsonharmonics}, we predict a suppression floor of $\sim10^{2}$ -- two orders of magnitude lower.

Residual quasiparticle poisoning in gap-engineered qubits could thus provide an independent probe of microscopic channel strengths, complementary to junction spectroscopy.
We also identify resonances in relaxation probabilities and scattering delays arising from metastable quasiparticle-transmon states near channel-opening thresholds.
Although these resonances do not dominate relaxation at the quasiparticle temperatures we consider, their energy dependence provides a complementary signature of the junction's microscopic structure.

\textit{Model.-}
We base our analysis on the one-quasiparticle frameworks employed in previous studies of poisoning~\cite{catelani2012decoherence,houzet2023oddparity,houzet2026absqubit}; see \cite{supp} for a summary.
We consider quasiparticles occupying a selected microscopic junction channel with tunneling constant $t_0$ for which the Hamiltonian is given by,
\begin{align}
H
=
H_{\rm qp}
+
H_{\rm phase}
+
H_T^{({\rm qp})},
\label{eq:main-H0-static}
\end{align}
where the quasiparticle Hamiltonian,
\begin{align}
H_{\rm qp}
=
\sum_{\ell\sigma}E_{L\ell}
\gamma_{L\ell\sigma}^\dagger\gamma_{L\ell\sigma}
+
\sum_{m\sigma}E_{Rm}
\gamma_{Rm\sigma}^\dagger\gamma_{Rm\sigma},
\label{eq:main-Hqp}
\end{align}
and $E_{\alpha k}=\sqrt{\xi_k^2+\Delta_\alpha^2}\simeq \Delta_\alpha +\xi_k^2/(2\Delta_\alpha)$ denotes the near-gap quasiparticle dispersion on side $\alpha\in\{L,R\}$.
Here $\Delta_L>\Delta_R$ are the superconducting gaps in the gap-engineered junctions considered below.
We define $\gamma_{\alpha k\sigma}$ to be the Bogoliubov operator for a quasiparticle in the chosen channel on side $\alpha$, in energy level $k$, and with spin $\sigma$.
See \cite{supp} for a discussion of the near-gap approximation.

\begin{figure*}
     \includegraphics[width=\linewidth]{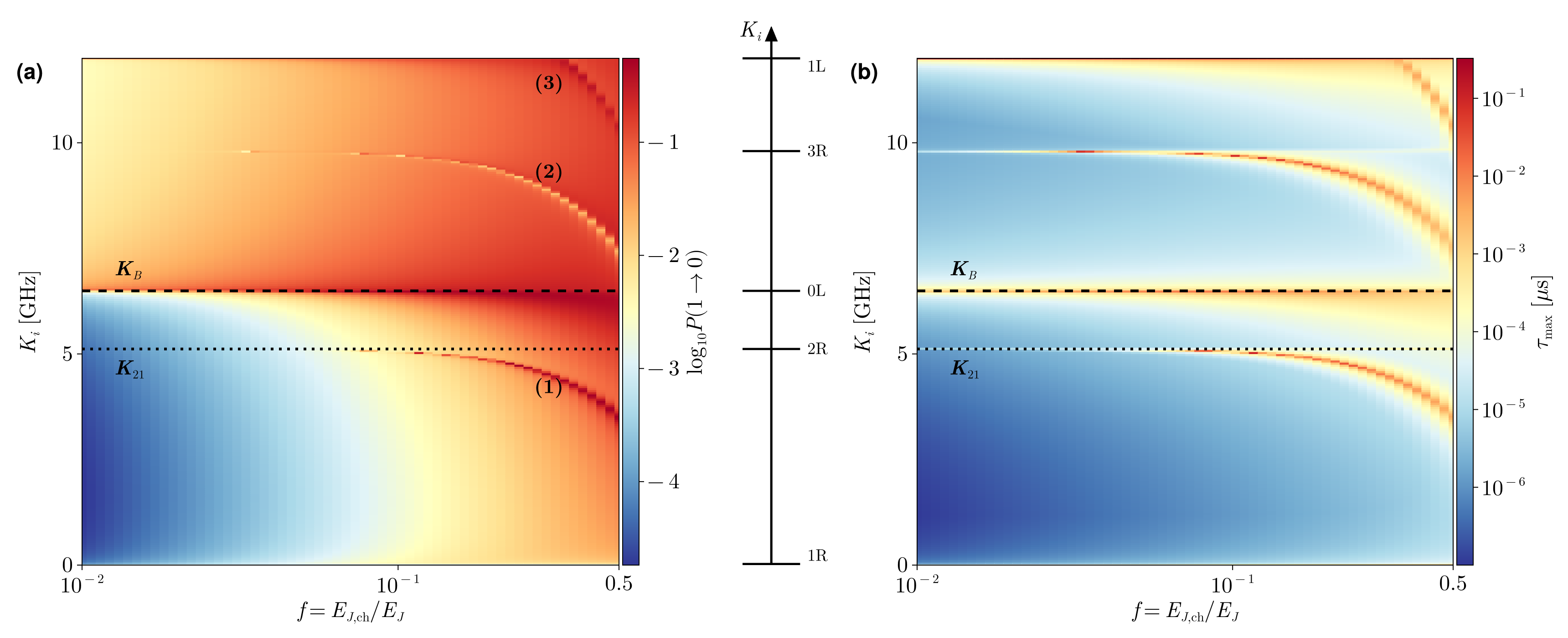}
     \caption{(a) Error probability from $\ket{1}\rightarrow\ket{0}$ in a gap engineered qubit for quasiparticles, plotted as a function of channel strength and above-gap energy.
     The junction is gap-engineered with $\delta\Delta = 12$ GHz.
     The black dashed line indicates the threshold, $K_B$ below which error processes are entirely controlled by even-hop processes. 
     Resonances are labeled by $(1),(2),(3)$, and are associated with thresholds such as $K_{21}$ (marked by the dotted line).
     (b) Maximum proper delay time $\tau_{\rm max}$ plotted on the same axes.
     In between the two plots we show an energy schematic showing the thresholds above which each channel becomes energetically open.
     As the initial state of the transmon is $\ket{1,R}$, only the 1R and 0R channels are open for all $K_i$.
     For both plots, we take $E_C/h = 0.33$ GHz, $E_J/h=13$ GHz, $\Delta_L/h=57$ GHz, and $\Delta_R/h=45$ GHz \cite{mcewen2024resisting}.}\label{fig:ge-error-ws}
\end{figure*}

The transmon Hamiltonian, $H_{\rm phase}$, contains a capacitive term which depends on the parity of the number of charges on the island and thus which side contains the quasiparticle~\cite{catelani2014parity,houzet2023oddparity,houzet2026absqubit}. 
We work in a gauge where the superconducting phase of the right lead is set to $0$ and the left island carries phase $\phi$.
In this gauge, 
\begin{align}
H_{\text{phase},m_L}
=
E_C(2n+m_L-\mathcal N)^2
-
E_J\cos\phi ,
\label{eq:main-Hm}
\end{align}
where the left island contains $m_L$ quasiparticles and has Cooper pair number operator $n$, satisfying $[\phi,n]=i$.
Here $E_C = e^2/2C$ is the charging energy,  with $C$ the capacitance of the transmon, and $E_J$ is the total Josephson energy summed across contributions from \textit{all} conduction channels. 
As we will work in the transmon regime, we will neglect the effects of the charge offset, setting $\mathcal N=0$ below~\cite{koch2007chargeinsensitive,schreier2008suppressing}.
Due to the $2\pi$-periodic phase, the junction spectrum depends only on the parity of $m_L$.
With this in mind, we define $H_R\equiv H_{\text{phase},0}$ and $H_L\equiv H_{\text{phase},1}$, with eigenstates $H_\alpha\ket{a,\alpha}=\epsilon_a^{(\alpha)}\ket{a,\alpha}$.
Here $a=0,1,2,\dots$ labels the qubit state (with $a = 0,1$ the computational states), and $\alpha\in\{L,R\}$ labels the side that contains the quasiparticle.
As higher order harmonics remain small for the larger channel strengths we consider~\cite{willsch2024josephsonharmonics,kim2025seriesinductance}, we keep only the dominant harmonic in Eq.~\eqref{eq:main-Hm}.
To parametrize the relative strength of the selected channel, we define $f = E_{J,\rm ch}/E_J$ where $E_{J,\rm ch}$ denotes its leading-order contribution to the Josephson potential.

Finally, the quasiparticle-transfer term for the selected channel is
\begin{subequations}
\begin{align}
&H_T^{(\mathrm{qp})}
=
-\frac{1}{V}\sum_{\ell m\sigma}
W_{LR}(\xi_\ell,\xi_m)
\gamma_{L\ell\sigma}^\dagger\gamma_{Rm\sigma}
+\mathrm{H.c.},
\label{eq:main-HT-qp-W}
\\
&W_{LR}(\xi_\ell,\xi_m)
=
-t_0\bigl[
u_L(\xi_\ell)u_R(\xi_m)
-v_L(\xi_\ell)v_R(\xi_m)e^{-i\phi}
\bigr],
\label{eq:bd-exact-WLR}
\end{align}
\end{subequations}
and $W_{RL}=W_{LR}^\dagger$.
Here, $u_\alpha^2(\xi) = (1+\xi/\sqrt{\Delta_\alpha^2 + \xi^2})/2$ and $v_\alpha^2(\xi) = (1-\xi/\sqrt{\Delta_\alpha^2 + \xi^2})/2$ are the superconducting coherence factors for $\alpha\in\{L,R\}$ and $u,v\ge 0$.
We find that inelastic reflection depends on interferences between particle and hole components away from the gap \cite{supp}, and do not approximate $u_\alpha = v_\alpha = 1/\sqrt{2}$~\cite{houzet2023oddparity,houzet2026absqubit}.

Single quasiparticle scattering under Eq.~\eqref{eq:main-H0-static} can be solved using the Lippmann-Schwinger formalism (see End Matter \cite{supp}), yielding an energy-dependent scattering matrix $\mathsf S(E)$ which acts on asymptotic scattering channels labeled by $\ket{a,\alpha}$ and Andreev index $s$. The validity of our single-particle treatment requires negligible many-body effects. Quasiparticles in weak channels can renormalize strong-channel scattering, and multiple quasiparticles can scatter simultaneously in strong channels. 
In the End matter we show that both effects are negligible in our regime of interest \cite{supp}.

\textit{Inelastic reflection.-}\label{sec:resonances}
We now consider an incident quasiparticle $i$ from the low-gap right lead while the junction is initially in its \(\ket{1,R}\) state. 
The probability that scattering relaxes the junction to its ground state can then be computed from the $S$-matrix by 
\begin{align}
    P_{1\rightarrow0}&(K_i)
    =
    \sum_{s_f}\left|
        \mathsf S_{0,L,s_f;1,R,s_i}(E)
    \right|^2\Theta(E-\Delta_L-\epsilon_0^{(L)})\nonumber\\
    &+\sum_{s_f}\left|
        \mathsf S_{0,R,s_f;1,R,s_i}(E)
    \right|^2\Theta(E-\Delta_R-\epsilon_0^{(R)}),
    \label{eq:ge-error-probability}
\end{align}
where we define $K_i\equiv E-\Delta_R-\epsilon_1^{(R)}$ as the kinetic energy of the incoming quasiparticle. 
Here Andreev indices $s_i,s_f=\pm1$ correspond to whether the incoming/outgoing quasiparticle is particle or hole like.
We plot $P_{1\rightarrow0}$ as a function of $K_i$ and conduction channel fraction $f = E_{J,\rm ch}/E_J$ in Fig.~\ref{fig:ge-error-ws}(a).
The two terms in Eq.~\eqref{eq:ge-error-probability} have direct physical interpretations.
The first term describes transmission to the high-gap lead after an odd number of tunneling events, while the second describes inelastic reflection back to the low-gap lead after an even number of tunneling events.
We mention in passing that these processes can receive corrections from quasiparticle pair creation/annihilation terms; see End matter \cite{supp}.
Notably, the odd-hop process is only energetically open for
\begin{align}
    K_i
    \geq
    K_{\rm B}
    \equiv
    \Delta_L-\Delta_R
    +\epsilon_0^{(L)}
    -\epsilon_1^{(R)} .
    \label{eq:ge-Born-threshold}
\end{align}
At first order in the tunneling Hamiltonian, only odd-hop processes occur, so leading-order Born approximation predicts no qubit relaxation for \(K_i<K_{\rm B}\).
The finite relaxation probability below the threshold in Fig.~\ref{fig:ge-error-ws}(a) is therefore entirely due to repeated scattering in the presence of a strong channel.

\begin{figure*}
    \includegraphics[width=1.0\linewidth]{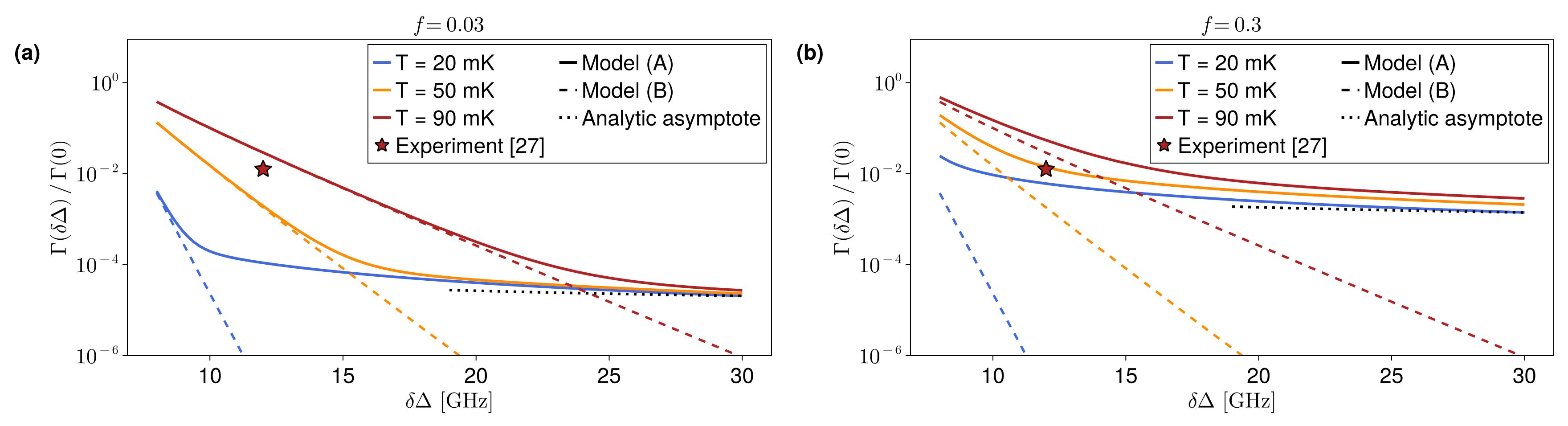}
    \caption{The degree of suppression given by gap engineering as a function of $\delta\Delta$ for several representative temperatures at a fixed (a) $f=0.03$, consistent with the results of Ref.~\cite{kim2025seriesinductance} and (b) $f = 0.3$, consistent with the results of Ref.~\cite{willsch2024josephsonharmonics}.
    The solid lines show the rate predicted for a junction with one strong channel [model (A)], while the dashed lines show the rate predicted under the Born model for a junction with no strong channels [model (B)].
    The black dotted line shows a fitted scaling with $\delta\Delta$ for the theory with a strong channel.
    The star shows an experimental point estimated from Ref.~\cite{mcewen2024resisting} at an estimated temperature of $T\sim80\!-\!100$ mK for similar qubit parameters.
    In both plots, we otherwise use the same parameters as in Fig.~\ref{fig:ge-error-ws}. }\label{fig:ge-thermal}
\end{figure*}

The most striking feature of Fig.~\ref{fig:ge-error-ws}(a) is the strong resonance below $K_i = K_{21}\equiv\epsilon_2^{(R)}-\epsilon_1^{(R)}$, where the error probability is significantly enhanced, marked by (1). 
This resonance can be understood as a metastable Andreev bound state.
To see their metastable nature, we introduce the Wigner-Smith matrix~\cite{texier2016wigner,wigner1955lower,smith1960lifetime} given by
\begin{align}
    Q(E)
    =
    -i\hbar\,
    \mathsf S^\dagger(E)
    \frac{\partial\mathsf S(E)}{\partial E}.
    \label{eq:ge-Wigner-Smith}
\end{align}
The eigenvalues of the Wigner-Smith matrix correspond to the possible \textit{proper delay time} of well-localized-in-energy, incoming wave-packets. 
In the case of single channel scattering (for which $S(E)$ is a phase), $Q$ reduces to the familiar group delay given by $\tau=\hbar\partial_E\arg S(E)=-i\hbar S^*\partial_E S$.
The Wigner-Smith matrix is thus the direct generalization of this quantity to multichannel scattering.
As the corresponding eigenvectors are not expected to be eigenstates of $H_{\rm phase}$, each incoming channel (such as $(\ket{1,R},E)$) will scatter with many different proper delay times.
In Fig.~\ref{fig:ge-error-ws}(b) we plot the maximum eigenvalue $\tau_{\rm max}$ of $Q(E)$ as a function of both $K_i$ and $f$.
We find that resonant enhancements in error probability in Fig.~\ref{fig:ge-error-ws}(a) coincide with significant increases in proper delay time, indicating the presence of metastable states at the resonances.

The origin of the metastable bound state can be understood from an adiabatic argument. 
First, we adiabatically switch off the coupling between the quasiparticles and $\ket{0,R},\ket{1,R}$ of the transmon.
Andreev scattering with $\ket{2,R}$ produces a stable Andreev bound state whose energy sits below that of $\ket{2,R}$. 
Next, we adiabatically turn on the coupling with $\ket{0,R}$ and $\ket{1,R}$, opening decay channels for the Andreev bound state. 
As a result, the state becomes metastable and its pole is shifted to the complex plane \cite{supp}. 
An incoming quasiparticle can temporarily populate this metastable state -- significantly increasing the scattering time while simultaneously enhancing the probability of a non-identity transition such as $1\rightarrow0$.
Similar resonances occur near higher thresholds $K_{a1}\equiv\epsilon_a^{(R)}-\epsilon_1^{(R)}$, although these lie above $K_B$ for the parameters considered. The next two lowest energy processes for such a gap engineered qubit are $\ket{1,R}\rightarrow\ket{2,R}$ and $\ket{0,R}\rightarrow \ket{1,R}$.
Similar features are present in both of these processes \cite{supp}.

\textit{Thermally averaged errors.-}\label{sec:thermal-errors}
To determine the importance of these decay channels for an ensemble of quasiparticles, we average the energy-dependent probabilities over an incident flux distribution.
Recent gap-engineered transmon measurements suggest that quasiparticles follow a thermal energy shape, even though their total density is out of equilibrium~\cite{connolly2024coexistence}.
With this in mind we define a normalized thermal distribution over incoherent quasiparticles with kinetic energy $K_i$ as 
\begin{align}
    w_T(K)
    =
    \frac{
        e^{-K/(k_BT)}
    }{
        \int_0^\infty dK'\,
        e^{-K'/(k_BT)}
    }
    =
    \frac{1}{k_BT}
    e^{-K/(k_BT)} .
    \label{eq:ge-thermal-weight}
\end{align}
Note that, as is standard in treatments of the Josephson effect, we assume a constant density of states $\nu$ over the relevant quasiparticle energies.

We compare two simple scenarios: (A) a single channel contributes a significant fraction of the total channel strength and the remaining channels are small, and (B) all the junction channels are comparable and thus small enough that the leading-order Born approximation is sufficient.
Let $P_{\rm B}^{\rm tot}(K,\delta\Delta)$ denote the total summed error-probability obtained by treating every channel with the Born approximation \cite{supp}, and let $P_s(K,\delta\Delta;f)$ denote the probability stemming from the Lippmann-Schwinger scattering theory for a single channel of fraction $f$.

The poisoning rate for thermally distributed quasiparticles in model (A) is then
\begin{align}
    \Gamma_{\rm A}(T,\delta\Delta;f)
    \propto& \
    \int_0^\infty dK\,w_T(K)
    \big[
        P_s(K,\delta\Delta;f)\nonumber\\
        &+(1-f)P_{\rm B}^{\rm tot}(K,\delta\Delta)
    \big].
    \label{eq:ge-full-thermal-rate}
\end{align}
While model (B) gives
\begin{align}
    \Gamma_{\rm B}(T,\delta\Delta)
    \propto
    \int_0^\infty dK\,w_T(K)
    P_{\rm B}^{\rm tot}(K,\delta\Delta).
    \label{eq:ge-Born-thermal-rate}
\end{align}
The flux of incoming quasiparticles cancels in all ratios below.
The experimentally relevant temperature ranges between $20$ mK and $90$ mK, with the former representative of cold resident quasiparticles while the latter has been inferred following quasiparticle bursts \cite{connolly2024coexistence,mcewen2024resisting,nho2026recovery}.

To analyze the effectiveness of gap engineering in the presence of a strong channel, we compare the rate of $\ket{1}\rightarrow\ket{0}$ decay between gap engineered junctions $\Gamma_{\rm A}(T,\delta\Delta;f)$ and non-gap engineered junctions $\Gamma_{\rm A}(T,0;f)$.
In each case, the junctions are taken to be otherwise identical and share the same conduction channel structures. In Fig.~\ref{fig:ge-thermal} we plot the degree of suppression $\Gamma_{\rm A}(T,\delta\Delta;f)/\Gamma_{\rm A}(T,0;f)$ as a function of the gap difference $\delta\Delta$.
In Fig.~\ref{fig:ge-thermal}(a) we plot the suppression for $f = 0.03$ which agrees with the results of Ref.~\cite{kim2025seriesinductance}, while in Fig.~\ref{fig:ge-thermal}(b) we plot the suppression for $f = 0.3$ which corresponds to the results of Ref.~\cite{willsch2024josephsonharmonics}; see \cite{supp}.
For both panels, we also plot the suppression within model (B), $\Gamma_{\rm B}(T,\delta\Delta)/\Gamma_{\rm B}(T,0)$.
While recent experimental demonstrations of gap engineered junctions have made use of $\delta\Delta/h\simeq12~{\rm GHz}$~\cite{mcewen2024resisting}, aluminium junctions have been fabricated with gap difference approaching $\delta\Delta/h\simeq 30$ GHz \cite{court2008energygap}. Under the Born approximation of model (B), relaxation requires a quasiparticle with excess energy above $K_B\sim O(\delta\Delta)$.
Thus, the thermally averaged rate falls exponentially with $\delta\Delta$ as $\Gamma_{\rm B}\sim O(e^{-\delta\Delta/(k_BT)})$ as can be seen in Fig.~\ref{fig:ge-thermal}.
In contrast, inelastic reflection has no corresponding activation threshold and can occur for a quasiparticle of any incoming energy.

In the strongly gap-engineered regime $\delta\Delta\gg\epsilon_1^{(L)}-\epsilon_0^{(R)}+k_BT$, we find that the decay rate of model (A) is well described by the approximate scaling $\Gamma_{\rm A}\propto(\Delta_R+\delta\Delta)/\delta\Delta$; see End Matter.
This falls much slower in $\delta\Delta$ than the exponential scaling of $\Gamma_B$. Thus inelastic scattering should dominate over exponentially suppressed cross side processes at low temperatures and stronger gap engineering.
We fit this scaling to our theory as the black dotted lines in Fig.~\ref{fig:ge-thermal}, finding good agreement at larger values of $\delta\Delta$.
The suppression for strong gap engineering then plateaus at around $10^{-3}$ for $f = 0.3$ and at $10^{-5}$ for $f = 0.03$.

\textit{Outlook.-}
\label{sec:outlook}
In this work, we have demonstrated that junction channel structure is an important variable in the theory of quasiparticle poisoning.
When individual channels contribute even a few percent of the total Josephson energy, as has been suggested by recent experiments~\cite{willsch2024josephsonharmonics,kim2025seriesinductance}, the effectiveness of gap engineering can be appreciably altered.
The sensitivity of inelastic reflection enables bounding the size of conduction channels via measurements of residual quasiparticle poisoning in gap engineered qubits. For instance, Ref.~\cite{mcewen2024resisting} considered a group of ``weakly" ($5$ GHz) vs. ``strongly" ($12$ GHz) gap engineered qubits and optically pumped them to increase the density of quasiparticles in the leads far above the measured equilibrium value. 
At sufficiently high optical powers, the authors were able to observe quasiparticle induced $1\rightarrow0$ decays even for their strongly gap engineered qubits.
The ratio between the observed decay between their strong and weakly gap engineered qubits at an applied optical power of $1.6\mu $W is denoted as the star in Fig.~\ref{fig:ge-thermal}.
At such optical power, the authors estimate that $T\sim80\!-\!100$ mK.
We note that their weakly gap engineered qubit is actually more susceptible to quasiparticle poisoning than a non-gap engineered qubit~\cite{mcewen2024resisting}, explaining the location of the star as slightly below the red lines at $T = 90$ mK.

At the estimated temperature of the quasiparticle population, the measured suppression cannot definitively rule out either the weaker channels inferred in Ref.~\cite{kim2025seriesinductance} or the stronger channels from Ref.~\cite{willsch2024josephsonharmonics}.
Notably, at larger gap differences, our theory predicts suppression plateaus that differ by orders of magnitude for $f = 0.03$ and $f = 0.3$, across the range of temperatures.
As a result, a similar experiment which compares even more strongly gap engineered qubits with non-gap engineered qubits may clearly distinguish between these two scenarios and provide an independent bound on channel strengths.
Unlike bounds obtained from junction spectroscopy, such a bound would avoid the ambiguity associated with stray inductances discussed in Ref.~\cite{kim2025seriesinductance}.

An interesting prediction of our theory is the existence of metastable hybridized states between the junction and quasiparticle Hilbert spaces.
Future junction spectroscopy experiments can help reveal these trapped quasiparticles at the junction.
We conclude by noting that for junctions in which inelastic quasiparticle reflection is an important error process, mitigation requires suppressing quasiparticle access to the junction from \textit{both} leads.
This can be achieved by increasing the superconducting gap on both sides of the junction relative to the surrounding superconductor, thus energetically confining low-energy quasiparticles away from the junction~\cite{kamenov2024suppression,haug2026quasiparticleprotectedsuperconductingqubit}.
The high-gap regions should extend several coherence lengths from the junction while remaining sufficiently small to limit quasiparticle generation within them, with experiments finding that lengths of a few microns are optimal for aluminum junctions~\cite{kamenov2024suppression}.

\textit{Acknowledgments.-}
This material is based partly on research sponsored by the Air Force Office of Scientific Research under agreement number FA9550-26-1-B088. 
The U.S. Government is authorized to reproduce and distribute reprints for Governmental purposes notwithstanding any copyright notation thereon. 
KL acknowledges that this material is based upon work supported by the National Science Foundation Graduate Research Fellowship under Grant No. DGE – 2139899.
We disclose the use of ChatGPT Codex (GPT 5.5 through 6.3) for coding, plotting, and preparation of the manuscript, and the results are verified by the authors.

\bibliography{refs.bib}
\clearpage

\section*{End Matter}

\textit{Scattering setup.-} 
For an incident channel $(\alpha,a,\xi_k)$ with total energy $E=E_{\alpha k}+\epsilon_a^{(\alpha)}$, we write the scattering state as $\ket{\Psi^{(+)}}=\sum_{\beta,q} \ket{\psi_{\beta,q}^{(+)}}_J\ket{q,\beta}_{\rm qp}$.
The junction/transmon amplitudes obey the Lippmann--Schwinger equation
\begin{align}
\ket{\psi_{\beta,q}^{(+)}}
=\ &
\delta_{\beta\alpha}\delta_{qk}\ket{a,\alpha}
+\bigl[E_{\beta q}+H_\beta-E-i0^+\bigr]^{-1}
\nonumber\\
&\quad\times
\frac{1}{V}\sum_{q'}W_{\beta\bar\beta}(\xi_q,\xi_{q'})
\ket{\psi_{\bar\beta,q'}^{(+)}},
\label{eq:endmatter-unreduced-LS}
\end{align}
where $\bar\beta$ denotes the lead opposite to $\beta$.
We now perform a rank-one reduction to replace the continuum of amplitudes indexed by $q$ with just one amplitude per lead \cite{supp}. Introducing coherence factors
\begin{align}
 \mathcal F_\alpha(\xi)
 &=\frac{1}{\sqrt2}
 \begin{pmatrix}u_\alpha(\xi)+v_\alpha(\xi)\\
                 u_\alpha(\xi)-v_\alpha(\xi)\end{pmatrix}
 \equiv\begin{pmatrix}p_\alpha(\xi)\\m_\alpha(\xi)\end{pmatrix},
 \label{eq:endmatter-form-factors}
\end{align}
the vertex factorizes as
\begin{align}
 W_{LR}(\xi,\xi')&=\mathcal F_L^\dagger(\xi)
                  \mathcal W_{LR}\mathcal F_R(\xi'),\nonumber\\
 \mathcal W_{LR}&=-\frac{t_0}{2}
 \begin{pmatrix}
  1-e^{-i\phi}&1+e^{-i\phi}\\
  1+e^{-i\phi}&1-e^{-i\phi}
 \end{pmatrix}.
 \label{eq:endmatter-separable}
\end{align}
This separable form of the tunneling vertex allows the coherence factors associated with the incoming and outgoing quasiparticles to be absorbed into their respective state vectors.
The remaining coherence factors, associated with intermediate quasiparticle states, can be absorbed into the propagators by summing over the intermediate energy modes.

Using this approach, the propagator between successive tunneling events becomes
\begin{align}
 \mathcal R_\alpha^{(+)}(E)
 &=\nu\int_{-\infty}^\infty d\xi\,\mathcal F_\alpha(\xi)\nonumber\\
 &\quad\times[E_\alpha(\xi)+H_\alpha-E-i0^+]^{-1}
 \mathcal F_\alpha^\dagger(\xi),
 \label{eq:endmatter-loop}
\end{align}
where we have defined $E_{\alpha}(\xi_k) = E_{\alpha k}$ and take $\nu$ to be the normal-state density of states per spin and channel with $V^{-1}\sum_k\to\nu\int d\xi$.
As $p_\alpha$ is even in $\xi$ while $m_\alpha$ is odd, the propagator is diagonal in the coherence factor index, taking the form $\mathcal R_\alpha^{(+)}=\operatorname{diag}(R_{\alpha P}^{(+)},R_{\alpha M}^{(+)})$.
We note that the integrals for both components can be performed analytically.

Multiplying Eq.~\eqref{eq:endmatter-unreduced-LS} by $\mathcal F_\beta(\xi_q)$ and summing over $q$ gives closed equations for the weighted amplitudes $\ket{\boldsymbol S_{\beta,k}^{(+)}}=\sum_q\mathcal F_\beta(\xi_q)\ket{\psi_{\beta,q}^{(+)}}$, given incident source $\ket{\boldsymbol J_{\alpha,k}}=\mathcal F_\alpha(\xi_k)\ket{a,\alpha}$ that take the form
\begin{align}
\ket{\boldsymbol{S}_{\bar\alpha,k}^{(+)}}
&=
\mathcal{R}_{\bar\alpha}^{(+)}(E)
\mathcal{W}_{\bar\alpha\alpha}
\ket{\boldsymbol{S}_{\alpha,k}^{(+)}},
\\
\ket{\boldsymbol{S}_{\alpha,k}^{(+)}}
&=
\ket{\boldsymbol{J}_{\alpha,k}}
+
\mathcal{R}_\alpha^{(+)}(E)
\mathcal{W}_{\alpha\bar\alpha}
\ket{\boldsymbol{S}_{\bar\alpha,k}^{(+)}}.
\end{align}
This reduces the continuum problem to matrix inversion in the transmon and form-factor spaces.

From these equations, we derive the $T$-matrices corresponding to inelastic transmission and reflection to be
\begin{align}
\mathcal T_{\bar\alpha\alpha}(E)
&=-\mathcal{W}_{\bar\alpha\alpha}\mathcal{A}_\alpha^{(+)}(E)\,,\\
\mathcal T_{\alpha\alpha}(E)
&=
-
\mathcal{W}_{\alpha\bar\alpha}
\mathcal{R}_{\bar\alpha}^{(+)}(E)
\mathcal{W}_{\bar\alpha\alpha}
\mathcal{A}_\alpha^{(+)}(E)\,.
\end{align}
for resummed propagator
\begin{align}
    \mathcal A_R=[1-\mathcal R_R^{(+)}\mathcal W_{RL} \mathcal R_L^{(+)}\mathcal W_{LR}]^{-1}.
\end{align}
Using matrices $\mathcal{J}_{\alpha s}(E)$ to include the appropriate density of states factors between mode label $\xi_k$ and energy $E$ \cite{supp}, we write
\begin{align}
    \mathsf T_{\beta s_f; \alpha s_i}(E)
    =\mathcal{J}^\dagger_{\beta s_f}(E)
   \mathcal{T}_{\beta\alpha}(E)\mathcal{J}_{\alpha s_i}(E)
\end{align}
from which the S-matrix is given by 
\begin{align}
    \mathsf S(E)= 1 - 2\pi i\ \mathsf T(E).
\end{align}

To understand the scaling of the second order tunneling process with $\delta\Delta$ in Fig.~\ref{fig:ge-thermal}, we note that $R_{LP}$ provides the dominant low energy contribution, as the coherence factors entering $R_{LM}$ suppresses its post-integration square-root divergence.
For an incident $\ket{1,R}$ quasiparticle, $E=\Delta_R+\epsilon_1^{(R)}+K_i$.
The $R_{LP}$ component for an intermediate $\ket{a,L}$ state is then
\begin{multline}
 \bra{a,L}R_{LP}^{(+)}(E)\ket{a,L}
 =\frac{\nu}{2}\int_{-\infty}^{\infty}d\xi\,\\
 \times\frac{[u_L(\xi)+v_L(\xi)]^2}
 {\delta\Delta+\xi^2/(2\Delta_L)
   +\epsilon_a^{(L)}-\epsilon_1^{(R)}-K_i-i0^+},
 \label{eq:endmatter-virtual-propagator}
\end{multline}
leading to the scaling in the main text for $\delta\Delta\gg|\epsilon_0^{(L)}-\epsilon_1^{(R)}-K_i|$.

\begin{figure}[tbp]
 \centering
 \includegraphics[width=0.90\linewidth]{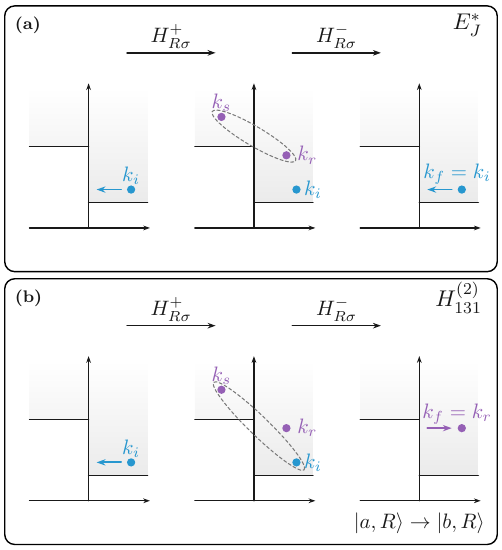}
 \caption{Virtual-pair processes.
 The operators $H_{R\sigma}^{+}$ and $H_{R\sigma}^{-}$ create and annihilate a pair of quasiparticles.
 (a) Annihilating the same pair leaves the incident quasiparticle unchanged and contributes to $E_J$.
 (b) Annihilating the incident quasiparticle with the opposite side created quasiparticle leaves the other created quasiparticle on the original side, giving
 $H_{131}^{(2)}$.}
 \label{fig:131-schematic}
\end{figure}

\textit{Virtual-pair exchange.-}
The Bogoliubov transformation splits the electron tunneling Hamiltonian into two quasiparticle terms.
The first, $H_T^{\rm (qp)}$ conserves quasiparticle number and is discussed in the main text.
The second $H_T^{\rm (cp)}$ creates or annihilates pairs of quasiparticles and is given by
\begin{align}
H_T^{({\rm cp})}
=
\frac{1}{V}
\sum_{\ell m\sigma}
s_\sigma C_{R}(\xi_\ell,\xi_m)
\gamma_{L\ell\sigma}^\dagger
\gamma_{Rm\bar\sigma}^\dagger
+{\rm H.c.},
\end{align}
where
\begin{align}
    C_{R}(\xi_\ell,\xi_m)=
    t_0
    \left[
        u_L(\xi_\ell)v_R(\xi_m)
        +
        v_L(\xi_\ell)u_R(\xi_m)e^{-i\phi}
    \right].
\end{align}
Even when on-shell pair production is energetically forbidden, the pair-changing tunneling term $H_T^{({\rm cp})}$ permits virtual excursions from one to three quasiparticles and back.
Previously, this term has been treated purely as a renormalization to $E_J$~\cite{catelani2012decoherence,houzet2023oddparity,houzet2026absqubit}, as is assumed in the main text.
However, this term can also give rise to inelastic reflection via an intermediate three-quasiparticle state as shown in Figure~\ref{fig:131-schematic}.
We have extended this analysis \cite{bacsi2026schrieffer} to allow for the presence of the finite capacitance present in a transmon \cite{supp}.

We begin by eliminating the three-quasiparticle sector using a second-order Schrieffer-Wolff transformation.
Between one-quasiparticle states $\ket{i}$ and $\ket{f}$ this gives
\begin{align}
 \bra{f}\delta H^{(2)}\ket{i}
 ={}&\frac12\sum_v
 \bra{f}H_T^{({\rm cp})}\ket{v}
 \bra{v}H_T^{({\rm cp})}\ket{i}\nonumber\\
 &\times\left(\frac{1}{E_i-E_v}+\frac{1}{E_f-E_v}\right),
 \label{eq:endmatter-SW}
\end{align}
where $\ket{v}$ is a state with three quasiparticles.
After absorbing the spectator contribution into $E_J$, the remaining exchange interaction gives an effective Hamiltonian $H_{131}^{(2)}$.
This term enters at the same order in $t_0$ as the ordinary two-hop scattering discussed in the main text and permits a similar rank one reduction of scattering as discussed above.
We find that including it preserves the qualitative scattering features discussed in the main text, while changing off-resonant relaxation by an $O(1)$ factor and shifting the energy of the resonances; see \cite{supp} for further details.

\textit{Many-body effects.-}
Previously we focused on single particle scattering, but noted that the validity of this approach requires many-body effects to be negligible.
Additional quasiparticles can disturb a collision either through the many weak channels or via one of the few strong channels.
The weak channels can be treated as a Markovian bath, so their effect scales with the rate they dephase the junction, rather than the total arrival rate of quasiparticles.
Letting $\tau_J$ be the time the scattering quasiparticle spends at the junction, their contribution is of order $\tau_J/\tau_{\rm err}$, where $\tau_{\rm err}$ is the quasiparticle dephasing time.
For strong channels, whose resonant dynamics are treated explicitly, we instead estimate the probability of a second scattering event within the collision interval.
This gives $p_{\rm ov}\simeq\Gamma_{\rm ch}\tau_J$ per channel, where $\Gamma_{\rm ch}$ is the incident quasiparticle rate.

To estimate the magnitude of these effects, we first compute the relevant scattering time of a quasiparticle in the strong channel.
For a chosen wave packet of scattering states $\ket{\Phi_i(t)}$, with asymptotic incoming junction state $\ket{1,R}$, we trace out the quasiparticle Hilbert space to give a time-dependent junction density matrix and compute its trace distance to the corresponding
asymptotic incoming/outgoing density matrix:
\begin{align}
 \rho_J(t)&=\operatorname{Tr}_{\rm qp}
                \ket{\Phi_i(t)}\bra{\Phi_i(t)},\\
 D_J^{\rm in/out}(t)&=\frac12
    \left\|\rho_J(t)-\rho_J^{\rm in/out}(t)\right\|_1.
 \label{eq:endmatter-DJ}
\end{align}
For a given tolerance parameter $\epsilon$, we then define a resolved collision time by
\begin{align}
 \tau_J(\epsilon)
 ={}&\sup\{t:D_J^{\rm out}(t)>\epsilon\}
      -\inf\{t:D_J^{\rm in}(t)>\epsilon\}.
 \label{eq:endmatter-duration}
\end{align}
Outside this interval, junction measurement probabilities can differ from their corresponding asymptotic values by at most $\epsilon$~\cite{nielsen2010quantum}.
For $f = 0.3$, $\epsilon = 10^{-4}$, and wave packet widths comparable to $k_BT$, we find that $\tau_J\sim 8$ns away from resonances and can be as large as $30$ns at the resonances.
Including the 131 correction has a negligible effect on these estimates. For weak channels, using the experimentally measured total relaxation scale $\tau_{\rm err}\simeq80\,\mu\mathrm{s}$~\cite{mcewen2024resisting} gives an absolute error in the decay probabilities of $\tau_J/\tau_{\rm err}\lesssim 10^{-4}$ away from resonance and $10^{-3}$ at resonance.
In both cases, this is orders of magnitude below the single particle decay probabilities we compute. 
Notably this relaxation estimate includes non-quasiparticle losses. We estimate the rate of incident quasiparticles per channel to be $\Gamma_{\rm ch}\sim10^5\,\mathrm{s}^{-1}$, giving an overlap probability of $p_{\rm ov}\sim10^{-3}$ away from resonance and $p_{\rm ov}\sim 10^{-2}$ at resonance.
For $N_s$ comparable strong channels, these effects remain small provided $N_s p_{\rm ov}\ll1$.
While a detailed channel distribution remains an open experimental
question, we note that by definition there can be no more than $\sim 3$ channels with $f = 0.3$ and no more than $\sim 30$ channels with $f = 0.03$.
We thus believe this condition will be satisfied in practice.

\ifdefined\MainTextOnly\else
  \clearpage

\newcommand{\SupplementTitle}{Supplementary Material for ``\PaperTitle''}
\ifSubfilesClassLoaded{%
  \title{\SupplementTitle}
  \PaperAuthors
  \maketitle
  \onecolumngrid
}{%
  \onecolumngrid
  \pdfbookmark[1]{\SupplementTitle}{supp-title}
  \begin{center}
    {\large\bfseries \SupplementTitle\par}\medskip
    \newcommand{\AuthorSeparator}{}
    \renewcommand{\author}[1]{\AuthorSeparator#1\def\AuthorSeparator{, }}
    \renewcommand{\affiliation}[1]{\par{\small\itshape #1\par}}
    \renewcommand{\date}[1]{\smallskip{\small (Dated: #1)\par}}
    \PaperAuthors
  \end{center}
}

\begingroup
  \let\SupplementContentsLine\contentsline
  \renewcommand{\contentsline}[4]{}
  \renewcommand{\texorpdfstring}[2]{#2}
  \tableofcontents
  \addtocontents{toc}{\string\let\string\contentsline\string\SupplementContentsLine}
\endgroup
\clearpage
\twocolumngrid

\setcounter{secnumdepth}{3}

\setcounter{section}{0}
\setcounter{subsection}{0}
\setcounter{subsubsection}{0}
\setcounter{equation}{0}
\setcounter{figure}{0}
\setcounter{table}{0}

\renewcommand{\thesection}{S\arabic{section}}
\renewcommand{\thesubsection}{\thesection.\arabic{subsection}}
\renewcommand{\thesubsubsection}{\thesubsection.\arabic{subsubsection}}
\renewcommand{\theequation}{S\arabic{equation}}
\renewcommand{\thefigure}{S\arabic{figure}}
\renewcommand{\thetable}{S\arabic{table}}

\makeatletter
\renewcommand{\p@subsection}{}
\renewcommand{\p@subsubsection}{}
\makeatother

\renewcommand{\theHsection}{supp.\arabic{section}}
\renewcommand{\theHsubsection}{\theHsection.\arabic{subsection}}
\renewcommand{\theHsubsubsection}{\theHsubsection.\arabic{subsubsection}}
\renewcommand{\theHequation}{supp.\arabic{equation}}
\renewcommand{\theHfigure}{supp.\arabic{figure}}
\renewcommand{\theHtable}{supp.\arabic{table}}

\section{Scattering theory}\label{app:S_mat_111}

\subsection{One quasiparticle effective Hamiltonian}\label{app:1QP_Hamiltonian}

We start by summarizing the derivation and approximations underlying the effective Hamiltonian used in the main text.
The construction follows  Refs.~\cite{catelani2011relaxationflux,catelani2012decoherence,catelani2014parity,houzet2023oddparity,houzet2026absqubit}.

We work in a gauge in which the superconducting phase difference is carried by the left island while the right electrode has phase zero.
The phase $\phi$ is conjugate to the Cooper-pair number $n$ that counts the number of Cooper pairs on the left island away from equilibrium and together satisfy $[\phi,n]=i$.
If $m_L$ participating quasiparticles occupy the left island, their electron charge shifts the charging Hamiltonian, giving the form of $H_{\rm phase,m_L}$ shown in Eq.~\eqref{eq:main-Hm}.
We remind the reader, that we define $H_R = H_{\rm phase,0}$ and $H_L = H_{\rm phase,1}$ to be the phase Hamiltonians for when the quasiparticle is on the right and left respectively.

In the short junction limit, the total electron tunneling Hamiltonian takes the form
\begin{align}
    H_T^{\rm tot}
    &=\frac1V\sum_{\ell m\sigma}\sum_{\lambda\mu}
      t_{\lambda\mu}\,
      c_{L\ell\lambda\sigma}^{\dagger}
      c_{Rm\mu\sigma}
      +{\rm H.c.},
    \label{eq:end-HT-electron-general}
\end{align}
where $c^\dagger,c$ are the electron creation and annihilation operators with $\ell,m$ labeling the energy mode, $\lambda,\mu$ labeling the channel index, and $\sigma$ labeling the spin.
Here $V$ is the channel normalization volume, and we take $V^{-1}\sum_\ell\rightarrow\nu\int d\xi$ in the continuum limit where $\nu$ the normal-state density of states at the Fermi level per spin and channel.
We take the standard approximation of $\nu$ being constant over the energy scale of interest.

As in Ref.~\cite{catelani2012decoherence} we assume channel-independent normal-state spectra and superconducting gaps, and take the tunneling $t_{\lambda\mu}$ to be independent of the energy-mode labels.
To compute the conduction channels $t_j$, we take the singular-value decomposition of the tunneling matrix $t$ given by
\begin{align}
    t=U_L D U_R^\dagger,
    \quad D_{jj'}&=t_j\delta_{jj'}\label{eq:end-channel-svd}
\end{align}
for $U_\alpha$ unitary.
Defining
\begin{align}
    d_{\alpha \ell j\sigma}
    &=\sum_\lambda (U_\alpha^\dagger)_{j\lambda}
      c_{\alpha \ell\lambda\sigma},
    \label{eq:end-channel-operators}
\end{align}
to be the electron operators transformed into the conduction channel basis, the tunneling Hamiltonian takes the form
\begin{align}
    H_T^{\rm tot}
    &=\frac1V\sum_{\ell m\sigma}\sum_{jj'}
      (U_L^\dagger tU_R)_{jj'}\,
      d_{L\ell j\sigma}^{\dagger}d_{Rmj'\sigma}
      +{\rm H.c.}
    \nonumber\\
    &=\frac1V\sum_j t_j\sum_{\ell m\sigma}
      d_{L\ell j\sigma}^{\dagger}d_{Rm j\sigma}
      +{\rm H.c.}.
    \label{eq:end-HT-electron-diagonal}
\end{align}

In the remainder of the manuscript we focus on scattering in a single selected channel $t_0\equiv t_{j_0}$.
As scattering preserves channel index, the remaining channels only contribute through their renormalization of $E_J$.
For this reason we suppress channel index below and take
$d_{\alpha \ell\sigma}\equiv d_{\alpha \ell j_0\sigma}$.
The retained electron tunneling Hamiltonian is thus
\begin{align}
H_T
=
\frac{t_0}{V}
\sum_{\ell m\sigma}
d_{L\ell\sigma}^\dagger
d_{Rm\sigma}
+{\rm H.c.}.
\label{eq:end-HT-electron}
\end{align}
As superconducting pairing remains diagonal in the conduction channel basis~\cite{catelani2012decoherence,houzet2026absqubit}, we perform a Bogoliubov transformation given by
\begin{align}
d_{\alpha k\sigma}
&=
u_\alpha(\xi_k)\gamma_{\alpha k\sigma}
+
s_\sigma v_\alpha(\xi_k)e^{-i\phi_\alpha}
\gamma_{\alpha\bar{k}\bar{\sigma}}^\dagger,
\nonumber\\
d_{\alpha k\sigma}^\dagger
&=
u_\alpha(\xi_k)\gamma_{\alpha k\sigma}^\dagger
+
s_\sigma v_\alpha(\xi_k)e^{i\phi_\alpha}
\gamma_{\alpha\bar{k}\bar{\sigma}},
\label{eq:end-bogoliubov-transformation}
\end{align}
where $\alpha\in\{L,R\}$, $\phi_L=\phi$, $\phi_R=0$, $s_\uparrow=+1$, $s_\downarrow=-1$, and $(\bar{k},\bar{\sigma})$ denotes the time-reversed partner of $(k,\sigma)$.
We use the standard convention where $\xi_k$ is the normal-state electron energy of mode $k$, measured relative to the Fermi energy.

In our gauge, $e^{i\phi}$ raises the left-island Cooper-pair number by one, ensuring that both terms in $d_{Lk\sigma}^\dagger$ change the island charge by the charge of one electron.
Substituting Eq.~\eqref{eq:end-bogoliubov-transformation} into Eq.~\eqref{eq:end-HT-electron}, normal ordering the fermionic operators, and relabeling the dummy indices gives
\begin{align}
H_T
=
\frac{t_0}{V}
&\sum_{\ell m\sigma}
\Big[
\left(
u_Lu_R-v_Lv_R e^{-i\phi}
\right)
\gamma_{L\ell\sigma}^\dagger
\gamma_{Rm\sigma}\label{eq:end-HT-bogoliubov}\\
&+
s_\sigma
\left(
u_Lv_R+v_Lu_R e^{-i\phi}
\right)
\gamma_{L\ell\sigma}^\dagger
\gamma_{Rm\bar\sigma}^\dagger
\Big]
+{\rm H.c.},\nonumber
\end{align}
where $u_L,v_L$ and $u_R,v_R$ are evaluated at $\xi_\ell$ and $\xi_m$, respectively.

We can thus separate the tunneling term into $H_T=H_T^{({\rm qp})}+H_T^{({\rm cp})}$.
The quasiparticle-conserving vertex is
$W_{LR}=-t_0(u_Lu_R-v_Lv_Re^{-i\phi})$ as appears in Eq.~\eqref{eq:main-HT-qp-W}, and the pair-creation and annihilation vertex is given by
\begin{align}
H_T^{({\rm cp})}
=
\frac{1}{V}
\sum_{\ell m\sigma}
s_\sigma C_{R}(\xi_\ell,\xi_m)
\gamma_{L\ell\sigma}^\dagger
\gamma_{Rm\bar\sigma}^\dagger
+{\rm H.c.},
\label{eq:end-pair-static-vertex}
\end{align}
where
\begin{align}
    C_{R}(\xi_\ell,\xi_m)=
    t_0
    \left[
        u_L(\xi_\ell)v_R(\xi_m)
        +
        v_L(\xi_\ell)u_R(\xi_m)e^{-i\phi}
    \right].
    \label{eq:bd-pair-changing-vertex}
\end{align} For later simplicity, we also introduce $C_L(\xi_\ell,\xi_m) \equiv C_R(\xi_m,\xi_\ell)$.

In the near-gap one-quasiparticle sector considered here, pair-changing processes are entirely off shell.
Previous works have argued that their virtual contribution renormalizes the phase potential and can thus be entirely absorbed into the full Josephson energy $E_J$~\cite{catelani2012decoherence,houzet2023oddparity,houzet2026absqubit, Lutchyn_2007}.
We start by considering such a theory here, and in Sec.~\ref{app:S_mat_131} we will extend the theory to allow for modifications to quasiparticle tunneling by the pair-changing term as discussed in Ref.~\cite{bacsi2026schrieffer}.

For $\Delta_L\simeq\Delta_R$, the leading tunnel-limit relation between the selected-channel hopping amplitude and its Josephson contribution is
\begin{align}
E_{J,\mathrm{ch}}
\simeq
(\pi\nu t_0)^2
\frac{\Delta_L+\Delta_R}{2}.
\label{eq:end-EJ-channel}
\end{align}
The total Josephson energy used in $H_{\rm phase}$ is then $E_J=\sum_j E_{J,j}$, where the sum is over all channels including the retained channel.
We use the ratio $f=E_{J,\mathrm{ch}}/E_J$ as a convenient dimensionless measure of the selected-channel strength.

The same finite-transparency physics also generates higher Josephson harmonics.
More generally one may replace the cosine potential in Eq.~\eqref{eq:main-Hm} by the experimentally measured Fourier series of a particular junction and then diagonalize the resulting $H_L$ and $H_R$ before carrying out the scattering calculation.
In the devices motivating this work, the measured second harmonic is only a few percent of the fundamental $\cos(\phi)$ harmonic and higher harmonics are smaller still~\cite{willsch2024josephsonharmonics}.
We therefore anticipate that the higher order corrections will only weakly affect scattering for the parameter regime that we consider and retain the standard cosine form in the calculations below.

After these reductions, the effective one-quasiparticle Hamiltonian is Eq.~\eqref{eq:main-H0-static}.
Due to the inclusion of $H_T^{({\rm qp})}$ as part of $H$, the eigenstates of $H$ are not generally product states of a quasiparticle wavefunction and a transmon eigenstate.
Instead, continuum quasiparticle states acquire a near-junction hybridization with the phase Hilbert space, and the Hamiltonian supports Andreev bound states below the continuum threshold~\cite{catelani2012decoherence,houzet2023oddparity,houzet2026absqubit}.
In the main text, we show that above the continuum threshold, the Hamiltonian also gives rise to resonance poles.

\subsection{Lippmann-Schwinger equation}

We now derive the scattering matrix used in the main text.
We restrict to the one-quasiparticle sector at fixed spin under the Hamiltonian in Eq.~\eqref{eq:main-H0-static}, following a construction similar to Refs.~\cite{houzet2026absqubit,houzet2023oddparity}.
As discussed later in Sec.~\ref{app:manybody-estimate}, many-body effects involving simultaneous interaction of two or more quasiparticles with the junction are expected to be small in the regime of interest.

Far from the junction, the quasiparticle no longer interacts with the junction phase and therefore approaches a product state between a bare quasiparticle and an eigenstate of the corresponding phase Hamiltonian.
An asymptotic channel is labeled by $(\alpha,a,k)$, where $\alpha\in{L,R}$ denotes the side containing the quasiparticle, $k$ labels the quasiparticle's energy level, and we have suppressed the spin label.
The corresponding on-shell energy is
\begin{align}
E
=
E_{\alpha k}
+
\epsilon_a^{(\alpha)}.
\label{eq:main-static-oneqp-energy}
\end{align}
Here $\epsilon_a^{(\alpha)}$ are transmon eigenenergies of the Hamiltonian $H_{\alpha}$.

The one-quasiparticle Hilbert space takes the form
\begin{align}
    \mathcal H_J\otimes\mathcal{H}_{\rm qp},\quad \mathcal{H}_{\rm qp} \equiv\mathcal H_{{\rm qp},L}\oplus\mathcal H_{{\rm qp},R}
\end{align}
Here $\mathcal H_J$ is the Hilbert space of the junction/transmon, while $\mathcal H_{{\rm qp},\beta}$ is Hilbert space of single quasiparticle in the retained conduction channel on side $\beta$.
We define $\ket{k,\beta}_{\rm qp}\in\mathcal H_{\rm qp}$ to denote the bare quasiparticle eigenstates of $H_{\rm{qp}}$ for a quasiparticle on side $\beta$.
These states satisfy
\begin{align}
\braket{k,\beta}{q,\gamma}
=
\delta_{\beta\gamma}\delta_{kq}.
\end{align}
Near the junction, quasiparticle tunneling hybridizes the quasiparticle with the transmon state.
A general one-quasiparticle scattering state can therefore be written as
\begin{align}
\ket{\Psi^{(\pm)}}
=
\sum_{q}\sum_\beta
\ket{\psi_{\beta,q}^{(\pm)}}\ket{q,\beta},
\label{eq:main-oneqp-wavefunction}
\end{align}
Here, we have defined the junction wavefunction coefficients by the partial projection
\begin{align}
\ket{\psi_{\beta q}^{(\pm)}}
=
\left(
\mathbf1_J\otimes{}_{\rm qp}\bra{q,\beta}
\right)
\ket{\Psi^{(\pm)}},
\end{align}
so that $\ket{\psi_{\beta q}^{(\pm)}}\in\mathcal{H}_{\rm J}$.
The $+(-)$ prescription denotes outgoing(incoming) boundary conditions on the scattered component.

Consider an incoming asymptotic channel $(\alpha,a,k)$ with incident source given by the product state $\ket{J_\alpha}\otimes\ket{k,\alpha}$ for $\ket{J_\alpha}=\ket{a,\alpha}\in\mathcal{H}_{\rm J}$.
For $\beta\in\{L,R\}$, we separate the junction wavefunction coefficients into their incident and scattered components as,
\begin{align}
\ket{\psi_{\beta,q}^{(\pm)}}
=
\delta_{\beta,\alpha}
\delta_{kq}\ket{J_\alpha}
+
\ket{\delta\psi_{\beta,q}^{(\pm)}}.
\label{eq:main-oneqp-source-cloud}
\end{align}

We are interested in solutions to
\begin{align}
    (H_{\rm qp} + H_{\rm phase} + H_T^{(\rm qp)})\ket{\Psi^{(\pm)}} = E\ket{\Psi^{(\pm)}}.
\end{align}
Using the above form of $\ket{\Psi^{(\pm)}}$ we arrive at
\begin{align}
    \sum_q\sum_\beta\Bigg[&(H_{\beta} + E_{\beta,q} - E)\ket{\delta\psi^{(\pm)}_{\beta,q}}\\
    &-\frac{1}{V}\sum_{q'}W_{\beta\bar\beta}(\xi_q,\xi_{q'})\ket{\psi^{(\pm)}_{\bar\beta,q'}}\Bigg]\ket{q,\beta} = 0,\nonumber
\end{align}
where $\bar\beta$ labels the side opposite from $\beta$.
Equivalently, for every $q$ and $\beta\in\{L,R\}$ we must have that
\begin{align}
    (H_\beta + E_{\beta,q} - E)\ket{\delta\psi^{(\pm)}_{\beta,q}}=\frac{1}{V}\sum_{q'}W_{\beta\bar\beta}(\xi_q,\xi_{q'})\ket{\psi^{(\pm)}_{\bar\beta,q'}}\label{eq:initial_psi_matching}.
\end{align}

The tunneling term $W_{\beta\bar\beta}$ is given in Eq.~\eqref{eq:bd-exact-WLR} and takes the form
\begin{align}
    W_{LR}(\xi_\ell,\xi_m)=
    -t_0
    \left[
        u_L(\xi_\ell)u_R(\xi_m)
        -
        v_L(\xi_\ell)v_R(\xi_m)e^{-i\phi}
    \right].
    \label{eq:app-bd-exact-WLR}
\end{align} permits a simple bilinear decomposition.
Let
\begin{align}
    \mathcal{F}_\beta(\xi)
    =
    \begin{pmatrix}
        p_\beta(\xi)\\
        m_\beta(\xi)
    \end{pmatrix}.
    \label{eq:bd-F-embedding}
\end{align}
where we have defined form factors
\begin{align}
    p_\beta(\xi)
    &=
    \frac{u_\beta(\xi)+v_\beta(\xi)}{\sqrt2},
    &
    m_\beta(\xi)
    &=
    \frac{u_\beta(\xi)-v_\beta(\xi)}{\sqrt2}.
    \label{eq:bd-form-factors}
\end{align}
Note that $p_\beta(\xi)$ is even in $\xi$ while $m_\beta(\xi)$ is odd in $\xi$.
Furthermore, define
\begin{align}
    \mathcal{W}_{LR}
    =
    \begin{pmatrix}
        W_-&W_+\\
        W_+&W_-
    \end{pmatrix},
    \qquad
    \mathcal{W}_{RL}=\mathcal{W}_{LR}^{\dagger},
    \label{eq:bd-matrix-W}
\end{align}
where
\begin{align}
    W_\pm
    &=
    -\frac{t_0}{2}(1\pm e^{-i\phi}).
    \label{eq:bd-Wpm}
\end{align}
Then Eq.~\eqref{eq:app-bd-exact-WLR} can be written in the form
\begin{align}
    W_{\beta\bar{\beta}}(\xi_q,\xi_{q'})
    =
    \mathcal{F}^\dagger_\beta(\xi_q)
    \mathcal{W}_{\beta\bar\beta}
    \mathcal{F}_{\bar\beta}(\xi_{q'}).
    \label{eq:bd-W-factorization}
\end{align}

Because the tunneling matrix $\mathcal{W}_{LR}$ is independent of the $\xi$ of the quasiparticle, we can rewrite the scattering equations to depend on the $\xi$-resolved wavefunction only through its sum.
Let us define the summed phase amplitude to be
\begin{align}
    \ket{\boldsymbol S_{\beta,k}^{(\pm)}}
    &=
    \delta_{\beta\alpha}\ket{\boldsymbol J_{\alpha,k}}
    + \ket{\delta\boldsymbol S_{\beta}^{(\pm)}},
    \label{eq:bd-weighted-sources}
\end{align}
for
\begin{align}
    \ket{\boldsymbol J_{\alpha,k}}&=\mathcal{F}_\alpha(\xi_k)\ket{J_\alpha}\label{eq:J_form}\\
     \ket{\delta\boldsymbol S_{\beta}^{(\pm)}}&=\sum_q\mathcal{F}_\beta(\xi_q)
    \ket{\delta\psi_{\beta,q}^{(\pm)}}.
\end{align}
Let us also define
\begin{align}
    R_\beta^{(\pm)}(\xi_q;E)=\left[E_{\beta,q}-E+H_\beta\mp i0^+\right]^{-1},
\label{eq:main-Galpha}
\end{align}
where the $-i0^+$($+i0^+$) prescription corresponds to the retarded(advanced) resolvent, imposing outgoing(incoming) boundary conditions on the scattered wave.
Then Eq.~\eqref{eq:initial_psi_matching} becomes
\begin{align}
    \ket{\delta\psi^{(\pm)}_{\beta,q}}=\frac{1}{V}R_\beta^{(\pm)}(\xi_q;E)\mathcal{F}^\dagger_\beta(\xi_q)\mathcal{W}_{\beta\bar\beta}\ket{\boldsymbol S_{\bar\beta,k}^{(\pm)}}.\label{eq:delta-psi-111}
\end{align}
Multiplying both sides by $\mathcal{F}_\beta(\xi_q)$ and summing over $q$ eliminates the $\xi_q$ dependence, giving
\begin{align}
    \ket{\delta\boldsymbol S_{\beta}^{(\pm)}} = \mathcal{R}_\beta^{(\pm)}(E)\mathcal{W}_{\beta\bar\beta}\ket{\boldsymbol S_{\bar\beta,k}^{(\pm)}}.
\end{align}
Here we have defined the operator valued resolvent corresponding to propagation on side $\beta$ by
\begin{align}
    \mathcal{R}_\beta^{(\pm)}(E) = \nu\int_{-\infty}^\infty d\xi\mathcal{F}_\beta(\xi)R_\beta^{(\pm)}(\xi;E)\mathcal{F}^\dagger_\beta(\xi)
\end{align}
where we have switched to continuum notation via $V^{-1}\sum_\ell\rightarrow\nu\int d\xi$.
Note that because the product $p_\beta m_\beta$ is odd in $\xi$ while $R_\beta^{(\pm)}(\xi;E)$ is even in $\xi$, the off diagonal elements of $\mathcal{R}_\beta^{(\pm)}$ integrate to zero.
Thus,
\begin{align}
    \mathcal{R}_\beta^{(\pm)}
    =
    \begin{pmatrix}
        R_{\beta P}^{(\pm)}&0\\
        0&R_{\beta M}^{(\pm)}
    \end{pmatrix}
    \label{eq:bd-diagonal-resolvent}
\end{align}
with
\begin{align}
    R_{\beta P}^{(\pm)}
    &=
    \nu\int d\xi\,
    \frac{p_\beta(\xi)^2}
    {E_\beta(\xi)-E+H_\beta\mp i0^+},
    \\
    R_{\beta M}^{(\pm)}
    &=
    \nu\int d\xi\,
    \frac{m_\beta(\xi)^2}
    {E_\beta(\xi)-E+H_\beta\mp i0^+}
    \label{eq:bd-PM-loops}
\end{align}
where for clarity we have defined $E_\beta(\xi_q) = E_{\beta q}$.

For a source initially on side $\alpha$ in corresponding energy level $k$, the summed amplitudes thus obey
\begin{align}
\ket{\boldsymbol{S}_{\bar\alpha,k}^{(\pm)}}
&=
\mathcal{R}_{\bar\alpha}^{(\pm)}(E)
\mathcal{W}_{\bar\alpha\alpha}
\ket{\boldsymbol{S}_\alpha^{(\pm)}},
\label{eq:main-Sbar-from-S}
\\
\ket{\boldsymbol{S}_{\alpha,k}^{(\pm)}}
&=
\ket{\boldsymbol{J}_{\alpha,k}}
+
\mathcal{R}_\alpha^{(\pm)}(E)
\mathcal{W}_{\alpha\bar\alpha}
\ket{\boldsymbol{S}_{\bar\alpha,k}^{(\pm)}}.
\label{eq:main-S-source}
\end{align}
Eliminating $\ket{\boldsymbol{S}_{\bar\alpha,k}^{(\pm)}}$ gives the reduced Lippmann--Schwinger equation
\begin{align}
\left[
1-\mathcal{K}_{\alpha}^{(\pm)}(E)
\right]
\ket{\boldsymbol{S}_{\alpha,k}^{(\pm)}}
=
\ket{\boldsymbol{J}_{\alpha,k}}.
\label{eq:main-oneqp-LS-general}
\end{align}
Here
\begin{align}
\mathcal{K}_{\alpha}^{(\pm)}(E)
=
\mathcal{R}_\alpha^{(\pm)}(E)
\mathcal{W}_{\alpha\bar\alpha}
\mathcal{R}_{\bar\alpha}^{(\pm)}(E)
\mathcal{W}_{\bar\alpha\alpha}
\label{eq:main-K-general}
\end{align}
is the reduced Lippmann--Schwinger kernel and corresponds to one round trip of the quasiparticle across the junction.
The summed phase amplitude is therefore given by
\begin{align}
\ket{\boldsymbol{S}_{\alpha,k}^{(\pm)}}
=
\mathcal{A}_\alpha^{(\pm)}(E)
\ket{\boldsymbol{J}_{\alpha,k}}
\label{eq:main-S-dressed-source}
\end{align}
for
\begin{align}
\mathcal{A}_\alpha^{(\pm)}(E)
\equiv
\left[
1-\mathcal{K}_\alpha^{(\pm)}(E)
\right]^{-1}.
\label{eq:main-A-def}
\end{align}
The operator $\mathcal{A}_\alpha$ is the dressed resolvent of the kernel $\mathcal{K}_\alpha$ and resums arbitrarily many coherent quasiparticle round trips: $\mathcal{A}_\alpha = 1 + \mathcal{K}_\alpha + \mathcal{K}_\alpha^2 +\cdots$.

\subsection{S-matrix}

We now construct the full scattering matrix from these quantities acting on the junction phase Hilbert space.
The transition amplitude into a particular outgoing channel is obtained by generating the outgoing scattered component cloud from the dressed source in Eq.~\eqref{eq:main-S-dressed-source} and projecting to the on-shell energy.
For an incoming quasiparticle on side $\alpha$, transmission to the opposite side requires one final tunneling event and is thus generated by
\begin{align}
\mathcal T_{\bar\alpha\alpha}(E)
=
-
\mathcal{W}_{\bar\alpha\alpha}
\mathcal{A}_\alpha^{(+)}(E).
\label{eq:main-phase-T-cross}
\end{align}
Scattering that ends on the same side requires at least one complete excursion through the opposite electrode and is thus generated by
\begin{align}
\mathcal T_{\alpha\alpha}(E)
=
-
\mathcal{W}_{\alpha\bar\alpha}
\mathcal{R}_{\bar\alpha}^{(+)}(E)
\mathcal{W}_{\bar\alpha\alpha}
\mathcal{A}_\alpha^{(+)}(E).
\label{eq:main-phase-T-same}
\end{align}
These transition operators act on the two-component form-factor space $\mathbb{C}^2\otimes\mathcal{H}_J$, introduced through the bilinear factorization of the tunneling vertex.
To obtain physical transition amplitudes, we contract these operators with the incoming and outgoing coherence-factor vectors, and include the appropriate density-of-states factors to convert to energy-normalized asymptotic channels.

An asymptotic channel with transmon state $\ket{a,\alpha}$ is open at energy $E$ when $E>\Delta_\alpha+\epsilon_a^{(\alpha)}$.
Let
\begin{align}
    \mathcal{O}_\alpha(E)=\{a: E>\Delta_\alpha+\epsilon_a^{(\alpha)}\}
\end{align} be the set of transmon states $a$ that give rise to an open channel for a given $\alpha$ and $E$.
For each such channel, we define $\xi_{\alpha, a}(E)>0$
to be the magnitude of its on-shell normal-state energy.
As $E_\alpha$ is even in $\xi$, there are two possible on-shell values of $\xi$ given by $s\xi_{\alpha a}(E)$, with $s=\pm1$.
Both of these roots satisfy the on-shell condition
\begin{align}
    E_\alpha(s\xi_{\alpha,a}(E)) = E - \epsilon_a^{(\alpha)}.
\end{align}
The quasiparticle density of states including both roots is \begin{align}
    \rho_{\alpha a}(E)
    &=
    \nu\int_{-\infty}^{\infty}d\xi\,
    \delta\!\left(
        E-E_\alpha(\xi)-\epsilon_a^{(\alpha)}
    \right)
\end{align}
Let $\rho_\alpha(E)$ be the diagonal matrix containing these factors for the open channels and let $P_\alpha(E)$ be the rectangular matrix whose columns are the corresponding open transmon eigenstates $\ket{a,\alpha}$.
The matrices $P_\alpha$ project the junction Hilbert space operators onto energetically open asymptotic channels, while the factors $\rho_\alpha^{1/2}$ convert the $\xi$-normalized amplitudes above to energy-normalized amplitudes.

Applying the relationship between $\ket{\boldsymbol{J}_{\alpha,k}}$ to $\ket{a,\alpha}$, an incoming, energy-normalized state is given by 
\begin{align}
    \sqrt{\frac{\rho_{\alpha a}(E)}{2}}\mathcal{F}_\alpha(s_i \xi_{\alpha,a}(E))\ket{a,\alpha}
\end{align}
where $s_i = \pm 1$ selects the sign of the incoming on-shell $\xi$.
Note the factor of $2$ corresponds to the fact that we are only considering one root at the fixed energy $E$.
With this in mind, let $D^{(P)}_{\alpha,s}(E)$ and $D^{(M)}_{\alpha,s}(E)$ be diagonal matrices so that
\begin{align}
    [D^{(P)}_{\alpha,s}(E)]_{aa} &= p_\alpha(s \xi_{\alpha,a}(E)),\\
    [D^{(M)}_{\alpha,s}(E)]_{aa} &= m_\alpha(s \xi_{\alpha,a}(E)).
\end{align}
We can thus define
\begin{align}
    \mathcal{J}_{\alpha s}(E) =
    \frac{1}{\sqrt{2}}\begin{pmatrix}
         P_\alpha(E)\rho^{1/2}_\alpha(E)D^{(P)}_{\alpha,s}(E)\\
        P_\alpha(E)\rho^{1/2}_\alpha(E)D^{(M)}_{\alpha,s}(E)
    \end{pmatrix}.\label{eq:J_matrix_def}
\end{align}
The on-shell transfer matrices acting on the transmon states are thus
\begin{align}
    \mathsf T_{\beta s_f; \alpha s_i}(E)
    =\mathcal{J}^\dagger_{\beta s_f}(E)
   \mathcal{T}_{\beta\alpha}(E)\mathcal{J}_{\alpha s_i}(E).\label{eq:transformed-T-111}
\end{align}
Combining these transfer matrices into a single four-index tensor $\mathsf T(E)$, the scattering matrix is given by
\begin{align}
\mathsf S(E)
= 1 - 2\pi i\ \mathsf T(E).
\label{eq:ws-S-from-T}
\end{align}
The incoming and outgoing channels are thus specified by $(\alpha, a ,s)$ with $\alpha\in\{L,R\}$, $a\in \mathcal{O}_\alpha(E)$, and $s\in\{1,-1\}$.

It is important to note that if we take $E_\alpha(\xi) = \sqrt{\Delta_\alpha^2 + \xi^2}$ for all $\xi$, the theory above is UV-divergent.
This stems from the propagator given in Eq.~\eqref{eq:bd-PM-loops} which is logarithmically divergent for large $\xi$.
This divergence comes from the earlier approximation that the pair creation and annihilation term Eq.~\eqref{eq:end-pair-static-vertex} acts only as a renormalization to the Josephson energy.
In reality, at high energies, higher order diagrams involving this term cancel this divergent parts of the theory.

To address this issue, we follow the approach used in Refs.~\cite{catelani2012decoherence,houzet2023oddparity,houzet2026absqubit} and work in the near-gap limit, approximating $E_\alpha(\xi) = \Delta_\alpha + \xi^2/(2\Delta_\alpha)$.
Under this approximation, the logarithmic divergence of the propagators is lifted, and the results are finite.
Physically, this corresponds to assumption that comparatively low energy quasiparticles dominate quasiparticle poisoning and the formation of poles in the theory such as bound states.
We discuss the accuracy of this approximation as well as how the pair creation and annihilation term can cancel this divergence at second order in Sec.~\ref{app:near-gap-accuracy}.

\subsection{Limit at $u=v=1/\sqrt{2}$}\label{app:uv-approximation}

It is worth addressing the fate of our scattering matrix in the limit of $u_\alpha=v_\alpha=1/\sqrt{2}$, and with the near gap approximation~\cite{catelani2012decoherence,houzet2023oddparity,houzet2026absqubit}.
We will find that under this approximation, decay from $1\rightarrow 0$ via inelastic quasiparticle reflection is exactly zero by symmetry.
For this reason, to study the scattering of interest, it is essential to keep the full forms of $u_\alpha(\xi)$ and $v_\alpha(\xi)$ as we do above.

To see this, we first note that under the near-gap limit
\begin{align}
    \mathcal{F}_\alpha(\xi) = \begin{pmatrix}
        1\\
        0
    \end{pmatrix},
\end{align}
independent of $\xi$.
As a result, scattering only depends on the $W_-$ component of $\mathcal{W}_{LR}$, and $\mathcal{R}_\beta$ depends only on $\mathcal{R}_{\beta P}$.

Let us define parity operators $P^R,P^L$ so that  $P^R\psi(n)=\psi(-n)$ and $P^L\psi(n)=\psi(-n-1)$.
For charge eigenstates $\ket{n}$
\begin{align}
    e^{-i\phi}\ket{n} = \ket{n-1},
\end{align}
so $P^L = e^{-i\phi} P^R$.
These parity operators are chosen so that $[P^R, H_R] = 0$ and $[P^L, H_L] = 0$.
The latter relies on the fact that
\begin{align}
    P^L(2n+1)^2P^L = (2(-n-1)+1)^2 = (2n+1)^2.
\end{align}
Thus, $[P^\alpha, R_{\alpha P}] = 0$.

Note that the tunneling vertex under these parity operators satisfies $P^LW_-P^R=-W_-$ and $P^RW^\dagger_-P^L=-W^\dagger_-$.
As a result, in the $u_\alpha=v_\alpha$ limit,
\begin{align}
    [P^R, {W}_{-}^\dagger R_{L P}W_-]=0,
\end{align}
with a similar expression for $P^L$.
Expanding $\mathcal{A}_\alpha$ into powers of $\mathcal{K}_\alpha$ and repeatedly applying the above gives that
\begin{align}
     [P^\alpha,\mathcal{T}_{\alpha\alpha}]=0.
\end{align}
However, the transmon eigenstates $\ket{0,R}$ and $\ket{1,R}$ have opposite parities.
Therefore, we must have
\begin{align}
    \mathsf T_{0Rs_f;1Rs_i}(E) = 0
\end{align} for any combination of Andreev indices $s_f,s_i$, resulting in no quasiparticle poisoning occurring via inelastic reflection.
Importantly, the parity argument above fails for any $\xi > 0$, for which $u_\alpha(\xi)\ne v_\alpha(\xi)$.
To accurately predict inelastic reflection it is thus essential that we keep the exact forms of $u_\alpha,v_\alpha$ throughout as is done in Eq.~\eqref{eq:ws-S-from-T}.

\subsection{Numerical implementation}\label{sec:numerics-S-111}

We now discuss how the above scattering theory is implemented numerically to compute the quantities shown in Fig.~\ref{fig:ge-error-ws} in the main text.
The key quantity to be computed is the scattering matrix given in Eq.~\eqref{eq:ws-S-from-T}.
To represent the $\phi$ and $n$ operators, we work throughout in the charge basis $\{\ket{n}\}$, truncated to keep $n\in\{-n_{\max},\dots,n_{\max}\}$ with $n_{\max}=30$ for a total of $61$ charge states.
We confirm that the features of values plotted throughout converge to within $10^{-7}$ for these values.
In this basis $e^{\pm i\phi}$ is taken as the corresponding truncated shift operator satisfying $e^{\pm i\phi}\ket{n} = \ket{n\pm1}$.

We begin by writing the tunneling vertices $\mathcal{W_{\alpha\beta}}$ as well as the phase Hamiltonians $H_L$ and $H_R$ using this basis.
To compute $\mathsf{S}(E)$, we must then compute $\mathcal{R}^{(+)}_\alpha(E)$.
To do this, we first diagonalize the matrices $H_L$ and $H_R$ to give the transmon eigenstates and eigenenergies.
We then decompose the components of $\mathcal{R}^{(+)}_\alpha(E)$ given in Eq.~\ref{eq:bd-PM-loops} as
\begin{align}
    R_{\beta P}^{(\pm)}
    &=
    \nu\sum_{a}\ket{a,\beta}\bra{a,\beta}\int d\xi\,
    \frac{p_\beta(\xi)^2}
    {E_\beta(\xi)-E+\epsilon_a^{(\beta)}\mp i0^+},
    \\
    R_{\beta M}^{(\pm)}
    &=
    \nu\sum_{a}\ket{a,\beta}\bra{a,\beta}\int d\xi\,
    \frac{m_\beta(\xi)^2}
    {E_\beta(\xi)-E+\epsilon_a^{(\beta)}\mp i0^+}.
    \label{eq:R_opertors_decomposed}
\end{align}
The integrals in Eq.~\ref{eq:R_opertors_decomposed} are purely scalar and can be computed analytically (see Sec.~\ref{app:resonance_poles} for the exact forms and their analytical continuations).
As we compute dimensionless values throughout, the value of $\nu$ will always cancel and we can set $\nu = 1$ in the numerics.

Using the same eigenvectors of $H_L,H_R$, we can write down the external leg factors $\mathcal{J}_{\alpha s}$.
Composing all of the above, we arrive at a numerical form for $\mathsf{S}(E)$ that acts on incoming and outgoing channels $(\alpha, a, s)$.
We confirm that $\mathsf{S}(E)$ is unitary to under $10^{-6}$ throughout the region plotted in Fig.~\ref{fig:ge-error-ws}.
The values in Fig.~\ref{fig:ge-error-ws} can be read off directly from the computed $\mathsf{S}(E)$ matrix using Eq.~\eqref{eq:ge-error-probability} in the main text.

\section{Pair correction to one-quasiparticle scattering}\label{app:S_mat_131}

We now revisit the derivation of the Josephson energy from second order perturbation theory, but this time in the presence of a single quasiparticle.
A common assumption in past works that discuss inelastic quasiparticle reflection or the formation of bound states is that the pair creation and annihilation term (Eq.~\eqref{eq:end-pair-static-vertex}) can be entirely absorbed into the Josephson energy~\cite{catelani2012decoherence,houzet2023oddparity,houzet2026absqubit,Lutchyn_2007}.
In the absence of a quasiparticle near the junction, this is the case.
However, it has been recently proposed that this term can in fact provide a second order correction to reflective processes in a one-quasiparticle theory~\cite{bacsi2026schrieffer}.
In Fig.~\ref{fig:131-schematic} we show a schematic diagram for the two possible second order processes that involve the pair creation and annihilation vertices.
The process in Fig.~\ref{fig:131-schematic}(a) acts entirely as a renormalization of the Josephson energy.
However, the process in Fig.~\ref{fig:131-schematic}(b) allows for the initial quasiparticle to exchange energy with the junction.
It thus acts as a second order correction to quasiparticle tunneling.

To distinguish between second-order, inelastic quasiparticle reflection via the creation and annihilation term and second-order, and inelastic reflection involving the number conserving term, we refer to first as the ``131" term (referring to the fact that it requires an intermediate state where there are three quasiparticles) and the second as the ``111" term.
In this section we derive the form of the 131 correction using a second order Schrieffer-Wolff transformation.
The derivation is similar to Ref.~\cite{bacsi2026schrieffer}, but incorporates the finite capacitive shunt not considered previously.

\subsection{Derivation of the virtual-pair exchange vertex}
\label{subsec:131-direct-derivation}

In this section we derive the 131 correction, $H_{131}^{(2)}$, to the full one-quasiparticle Hamiltonian using second order Schrieffer-Wolff transformation~\cite{bacsi2026schrieffer}.
Let the initial one-quasiparticle state be given by
\begin{align}
    \ket{i}
    =
    \gamma_{\alpha k_i \sigma}^\dagger
    \ket{0_{\rm qp}}\ket{a,\alpha}.
\end{align}
As the 131 term does not change the side of the quasiparticle, the final state takes the general form
\begin{align}
    \ket{f}
    =
    \gamma_{\alpha k_f \sigma}^\dagger
    \ket{0_{\rm qp}}\ket{b,\alpha}.
\end{align}
The respective incoming and outgoing energies are then
\begin{align}
    E_i &= E_\alpha(\xi_i)+\epsilon_a^{(\alpha)},&
    E_f &= E_\alpha(\xi_f)+\epsilon_b^{(\alpha)}
    \label{eq:131-external-energies}
\end{align}
where we do not restrict to on-shell processes and allow $E_i\ne E_f$.
For now, we leave the quasiparticle dispersion $E_\alpha(\xi)$ general.

Plugging $H_T^{\rm(cp)}$ into the standard second-order Schrieffer-Wolff transformed Hamiltonian~\cite{bacsi2026schrieffer} gives the effective Hamiltonian
\begin{align}
    H^{(2)}_{fi} = \frac{1}{2} \sum_v &\bra{f}H_T^{\rm(cp)}\ket{v}\bra{v}H_T^{\rm(cp)}\ket{i}\nonumber\\
    &\times\left(\frac{1}{E_f - E_v} + \frac{1}{E_i - E_v}\right)\label{eq:standard-SW},
\end{align}
where $\ket{v}$ runs over three virtual quasiparticle intermediate states.
There are two possible forms of $\ket{v}$.
The first is
\begin{align}
    \ket{v_1} = \gamma^\dagger_{\bar\alpha k_s{\sigma}}\gamma_{\alpha k_r\bar\sigma}^\dagger\gamma_{\alpha k_i \sigma}^\dagger
    \ket{0_{\rm qp}}\ket{c,m_\alpha+1},
\end{align}
so the two quasiparticles on side $\alpha$ have opposite spin.
This form always results in processes where the initial quasiparticle remains unaltered and thus gives rise to a pure renormalization of the Josephson energy.
As we are interested in the 131-correction, we ignore this form going forwards.

The second form of $\ket{v}$ is
\begin{align}
    \ket{v_2} = \ket{v;s,r,i} = \gamma^\dagger_{\bar\alpha k_s\bar{\sigma}}\gamma_{\alpha k_r\sigma}^\dagger\gamma_{\alpha k_i \sigma}^\dagger
    \ket{0_{\rm qp}}\ket{c,m_\alpha+1},\label{eq:v3-form}
\end{align}
so the quasiparticles on side $\alpha$ have the same spin.
This allows for 131-type corrections and thus is the form that we focus on below.
Note that here and above we have taken $\ket{c,m_\alpha+1}$ to be an eigenstate of $H_\alpha^{[3]} = H_{\rm phase, m_\alpha + 1}$ with energy $\epsilon_c^{(m_\alpha + 1)}$, where $m_L = 1$ and $m_R = 0$.
The $+1$ here corresponds to the fact that the intermediate three quasiparticle state always has an additional quasiparticle on the left side of the junction relative to the initial state.

We now analyze the matrix elements in Eq.~\eqref{eq:standard-SW}.
Note that from the form of $H_T^{\rm (cp)}$ in Eq.~\eqref{eq:bd-pair-changing-vertex}, we can write
\begin{align}
    H_T^{\rm (cp)} = \sum_\sigma (H_{\alpha\sigma}^+ + H_{\alpha\sigma}^-)
\end{align}
where
\begin{align}
    H_{\alpha\sigma}^+
    =-\frac{s_\sigma}{V}\sum_{s,r}
    C_\alpha(\xi_s,\xi_r)
    \gamma_{\bar\alpha k_s\bar\sigma}^\dagger
    \gamma_{\alpha k_r\sigma}^\dagger
    \label{eq:131-exchange-pair-creation}
\end{align}
and $H_{\alpha\sigma}^- = (H_{\alpha\sigma}^+)^\dagger$.
Note that the sign in Eq.~\eqref{eq:131-exchange-pair-creation} is the same for both $\alpha=L,R$, stemming from commutation of the quasiparticle operators and the replacement $s_\sigma = - s_{\bar\sigma}$ respectively.
Thus, plugging in Eq.~\eqref{eq:v3-form}, the right matrix element is given by for $k_r\neq k_i$,
\begin{align}
    \bra{v;s,r,i}H_T^{({\rm cp})}\ket{i} =\ &\bra{v;s,r,i}H_{\alpha\sigma}^+\ket{i}\\
    =\ &-(1-\delta_{k_r k_i})\nonumber\\
    &\times\frac{s_\sigma}{V}
    \bra{c,m_\alpha+1}
    C_\alpha(\xi_s,\xi_r)
    \ket{a,\alpha}.
    \label{eq:131-creation-matrix-element}
\end{align}

The left matrix element is similarly given by
\begin{align}
    \bra{f}H_T^{({\rm cp})}\ket{v;s,r,i} = \bra{f}H_{\alpha\sigma}^-\ket{v;s,r,i}.
\end{align}
Each element in the quasiparticle sector thus takes the form
\begin{align}
    &\bra{0_{\rm qp}}\gamma_{\alpha k_f \sigma} \gamma_{\alpha k_{r'}\sigma} \gamma_{\bar\alpha k_{s'}\bar\sigma}\gamma^\dagger_{\bar\alpha k_s\bar{\sigma}}\gamma_{\alpha k_r\sigma}^\dagger\gamma_{\alpha k_i \sigma}^\dagger
    \ket{0_{\rm qp}}\nonumber\\
    &=\delta_{k_{s'}k_s}
    \left[
        \delta_{k_{r'}k_r}\delta_{k_fk_i}
        -
        \delta_{k_{r'}k_i}\delta_{k_fk_r}
    \right].
\end{align}

The matrix element of interest is thus given by
\begin{align}
    \bra{f}H_{\alpha\sigma}^-&\ket{v;s,r,i}\nonumber\\ =\ &-\frac{s_\sigma}{V}\sum_{r's'}\delta_{k_{s'}k_s}
    \left[
        \delta_{k_{r'}k_r}\delta_{k_fk_i}
        -
        \delta_{k_{r'}k_i}\delta_{k_fk_r}
    \right]\nonumber\\
    &\times\bra{b,\alpha}C^\dagger_\alpha(\xi_{s'},\xi_{r'})\ket{c,m_\alpha + 1}\\
    =\ &\frac{s_\sigma}{V}\bigg[\delta_{k_fk_r}\bra{b,\alpha}C^\dagger_\alpha(\xi_{s},\xi_{i})\ket{c,m_\alpha + 1}\nonumber\\
    &-\delta_{k_fk_i}\bra{b,\alpha}C^\dagger_\alpha(\xi_{s},\xi_{r})\ket{c,m_\alpha + 1}\bigg].
\end{align}
For simplicity of notation let
\begin{align}
    A_{sr;ac} = \bra{c,m_\alpha+1}
    C_\alpha(\xi_s,\xi_r)
    \ket{a,\alpha}
\end{align}
Then,
\begin{align}
     \bra{f}&H_T^{({\rm cp})}\ket{v_2}\bra{v_2}H_T^{({\rm cp})}\ket{i}\\
     &= -\frac{1}{V^2}(\delta_{k_fk_r}A^\ast_{si;bc}- \delta_{k_fk_i}A^\ast_{sr;bc})(1-\delta_{k_r k_i})A_{sr;ac}\nonumber\\
     &= - \frac{1}{V^2}(\delta_{k_fk_r}A^\ast_{si;bc}A_{sr;ac}- \delta_{k_fk_i}A^\ast_{sr;bc}A_{sr;ac}).
\end{align}
Note that the second term again corresponds to the initial quasiparticle remaining unaltered and thus contributes the second half of the Josephson energy.
We thus drop in going forwards.
The first component, however, allows for non-trivial, inelastic reflection.

We thus define
\begin{align}
    H_{131}^{(2)}&=\frac1V
    \sum_{\alpha,k_f,k_i,\sigma}
    \gamma_{\alpha k_f\sigma}^\dagger
    U_\alpha^{(2)}(\xi_f,\xi_i)
    \gamma_{\alpha k_i\sigma}
\end{align} to be component of the Schrieffer-Wolff Hamiltonian that does \textit{not} act as a renormalization to the Josephson energy, where using the form of Eq.~\eqref{eq:standard-SW}
\begin{align}
    [U_\alpha^{(2)}(\xi_f,\xi_i)]_{ba} =\ &-\frac{1}{2V}\sum_{r,s,c} \delta_{k_fk_r}A^\ast_{si;bc}A_{sr;ac}\nonumber\\
    &\times\left(\frac{1}{E_f - E_v} + \frac{1}{E_i - E_v}\right).
\end{align}
The intermediate state $\ket{v}$ is selected by $k_r=k_f$, so
\begin{align}
    E_v-E_i=\ &E_{\bar\alpha}(\xi_s)+E_\alpha(\xi_f)
    +\epsilon_c^{(m_\alpha+1)}
    -\epsilon_a^{(\alpha)},
    \nonumber\\
    E_v-E_f=\ &E_{\bar\alpha}(\xi_s)+E_\alpha(\xi_i)
    +\epsilon_c^{(m_\alpha+1)}
    -\epsilon_b^{(\alpha)}.
    \label{eq:131-exchange-denominators}
\end{align}
Using that for any scalar $D$
\begin{align}
    \sum_c
    \frac{
        \ket{c,m_\alpha+1}
        \bra{c,m_\alpha+1}
    }{
        D+\epsilon_c^{(m_\alpha+1)}
    }
    =
    \left[
        D+H_\alpha^{[3]}
    \right]^{-1},
\end{align}
and converting to continuum notation, the vertex is thus given by
\begin{align}
    [U_\alpha^{(2)}(\xi_f,\xi_i)]_{ba}&
    =
    \frac{\nu}{2}
    \int_{-\infty}^{\infty}d\zeta\,
    \bra{b,\alpha}
    C_\alpha(\zeta,\xi_i)^\dagger\nonumber
    \\
    &\times
    \Bigg[
        \frac{1}{
            E_{\bar\alpha}(\zeta)+E_\alpha(\xi_f)+
            H_\alpha^{[3]}-\epsilon_a^{(\alpha)}
        }\nonumber\\
        &+
        \frac{1}{
            E_{\bar\alpha}(\zeta)+E_\alpha(\xi_i)+
            H_\alpha^{[3]}-\epsilon_b^{(\alpha)}
        }
    \Bigg]\nonumber\\
    &\times
    C_\alpha(\zeta,\xi_f)
    \ket{a,\alpha}.
    \label{eq:131-full-SW-kernel}
\end{align}

The full Hamiltonian we must consider, including this correction, is thus given by
\begin{align}
    H
    =
    H_{\rm qp}
    +
    H_{\rm phase}
    +
    H_T^{({\rm qp})}
    +
    H_{131}^{(2)}.
\end{align}

We note that at higher orders in $t_0$, $H_T^{\rm (qp)}$ and $H_T^{\rm (cp)}$ generate additional corrections to the effective one quasiparticle Hamiltonian.
We leave an analysis of such higher order corrections to future work.

\subsection{Scattering including the $131$ correction}
\label{subsec:131-factorized-scattering}

We now generalize the scattering theory in Sec.~\ref{app:S_mat_111} to include the virtual-pair exchange correction derived above.
The pair creation phase-vertex can be expanded using the same $p_\alpha(\xi)$ and $m_\alpha(\xi)$ introduced in Eq.~\eqref{eq:bd-form-factors}.
In particular,
\begin{align}
    C_\alpha(\zeta,\xi)
    =
    p_{\alpha}(\xi)B_{\alpha P}(\zeta) + m_{\alpha}(\xi)B_{\alpha M}(\zeta),
    \label{eq:131-C-factorized}
\end{align}
where
\begin{align}
    B_{RP}(\zeta)
    &=
    \frac{t_0}{\sqrt{2}}
    \left[u_L(\zeta)+v_L(\zeta)e^{-i\phi}\right],
    \nonumber\\
    B_{RM}(\zeta)
    &=
    \frac{t_0}{\sqrt{2}}
    \left[-u_L(\zeta)+v_L(\zeta)e^{-i\phi}\right],
    \nonumber\\
    B_{LP}(\zeta)
    &=
    \frac{t_0}{\sqrt{2}}
    \left[v_R(\zeta)+u_R(\zeta)e^{-i\phi}\right],
    \nonumber\\
    B_{LM}(\zeta)
    &=
    \frac{t_0}{\sqrt{2}}
    \left[v_R(\zeta)-u_R(\zeta)e^{-i\phi}\right].
    \label{eq:131-D-components}
\end{align}
We incorporate the $B_{\alpha r}(\zeta)$ factors into the intermediate three-quasiparticle propagator via the matrix $\mathcal X_\alpha(\mathcal{E})$ defined as
\begin{align}
    [\mathcal X_\alpha(\mathcal{E})]_{rs}
    ={}&
    \nu\int d\zeta\sum_a
    B_{\alpha s}^\dagger(\zeta)
    \mathcal Q_{\alpha a}(\zeta,\mathcal{E})
    \nonumber\\
    &\times
    B_{\alpha r}(\zeta)
    \ket{a,\alpha}\bra{a,\alpha},
    \label{eq:131-X-defined}
\end{align}
where
\begin{align}
    \mathcal Q_{\alpha a}(\zeta,\mathcal{E})
    =
    \big[
    E_{\bar\alpha}(\zeta)+\mathcal{E}
    +H_\alpha^{[3]}
    -\epsilon_a^{(\alpha)}
    \big]^{-1}.
    \label{eq:131-Q-defined}
\end{align}
Note that the projector $\ket{a,\alpha}\bra{a,\alpha}$ will ensure that the denominator contains the energy of the incoming phase state.
This allows us to rewrite Eq.~\eqref{eq:131-full-SW-kernel} as
\begin{align}
    U_\alpha^{(2)}(\xi_f,\xi_i)
    =
    \frac12
    \mathcal F_\alpha^\dagger(\xi_f)
    \left[
        \mathcal X_\alpha(E_\alpha(\xi_f))
        +
        \mathcal X_\alpha^\dagger(E_\alpha(\xi_i))
    \right]
    \mathcal F_\alpha(\xi_i).
    \label{eq:131-U-factorized-PM}
\end{align}
where we note that the Hermitian conjugate in the second term is needed to move the projector to the left and thus select the outgoing phase-state for the denominator.

Unlike $\mathcal W_{\beta\alpha}$ in the expansion for the tunneling term in Eq.~\eqref{eq:bd-W-factorization}, the matrix $\mathcal X_\alpha(\mathcal{E})$ depends on the external quasiparticle energy.
To get around this, we can absorb this dependence into a further enlarged form-factor vector given by
\begin{align}
    \widetilde{\mathcal F}_\alpha(\xi)
    =
    \begin{pmatrix}
        \mathcal F_\alpha(\xi)\\
        \mathcal X_\alpha^\dagger(E_\alpha(\xi))
        \mathcal F_\alpha(\xi)
    \end{pmatrix}.
    \label{eq:131-extended-F}
\end{align}
This enlarged vector now has a total of four components, each acting on the junction phase Hilbert-space.

Let us define $\xi$-independent vertex
\begin{align}
    \widetilde{\mathcal W}_{\beta\alpha}
    &=
    -\frac12
    \begin{pmatrix}
        0&\mathbf1_2\\
        \mathbf1_2&0
    \end{pmatrix}\delta_{\beta\alpha} + (1-\delta_{\beta\alpha})\begin{pmatrix}
        \mathcal W_{\beta\alpha}&0\\
        0&0
    \end{pmatrix}.
    \label{eq:131-extended-W}
\end{align}
The complete interaction, including both quasiparticle-conserving tunneling and the 131 term is then given by
\begin{align}
    V_{\beta\alpha}(\xi_f,\xi_i)
    =
    -\widetilde{\mathcal F}_\beta^\dagger(\xi_f)
    \widetilde{\mathcal W}_{\beta\alpha}
    \widetilde{\mathcal F}_\alpha(\xi_i).
    \label{eq:131-physical-factorization}
\end{align}
When $\beta\neq\alpha$, this evidently reproduces the direct tunneling interaction $-W_{\beta\alpha}$.
While for $\beta=\alpha$, direct multiplication of Eqs.~\eqref{eq:131-extended-F} and \eqref{eq:131-extended-W} reproduces $+U_\alpha^{(2)}(\xi_f,\xi_i)$.

\begin{figure*}
     \includegraphics[width=\linewidth]{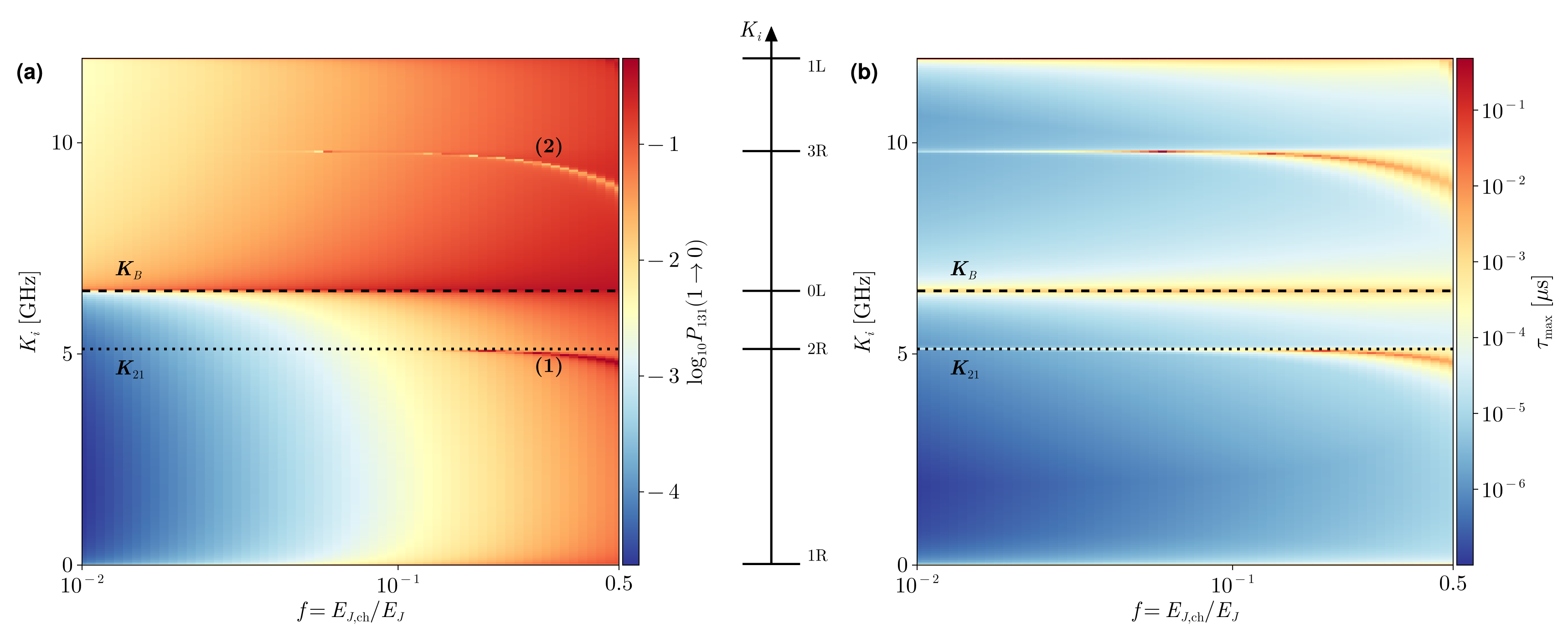}
     \caption{(a) Error probability from $\ket{1}\rightarrow\ket{0}$ including the 131 correction in a gap engineered qubit for quasiparticles, plotted as a function of channel strength and above-gap energy.
     The parameters and labels are the same as in Fig.~\ref{fig:ge-error-ws}.
     Note that the resonances (1) and (2) remain but are sharpened and moved closer to their associated thresholds.
     (b) Maximum proper delay time $\tau_{\rm max}$ including the 131 correction plotted on the same axes.
     At resonances, the time scattering quasiparticles spend at the junction increases by many orders of magnitude.
     In between the two plots we show an energy schematic showing the thresholds above which each channel becomes energetically open as a function of $K_i$. }\label{fig:ge-error-ws-131}
\end{figure*}

We can now closely follow the derivation Sec.~\ref{app:S_mat_111}, but working with the further enlarged form factor space and the complete interaction.
Similar to before, for an incoming channel $(\alpha,a,k)$, define
\begin{align}
    \ket{\widetilde{\boldsymbol J}_{\alpha,k}}
    &=
    \widetilde{\mathcal F}_\alpha(\xi_k)
    \ket{a,\alpha},
    \nonumber\\
    \ket{\widetilde{\boldsymbol S}_{\beta,k}^{(\pm)}}
    &=
    \delta_{\beta\alpha}
    \ket{\widetilde{\boldsymbol J}_{\alpha,k}}+
    \sum_q
    \widetilde{\mathcal F}_\beta(\xi_q)
    \ket{\delta\psi_{\beta,q}^{(\pm)}}.
    \label{eq:131-extended-sources}
\end{align}
We also define the enlarged integrated resolvent
\begin{align}
    \widetilde{\mathcal R}_\beta^{(\pm)}(E)
    =
    \nu\int d\xi\,
    \widetilde{\mathcal F}_\beta(\xi)
    R_\beta^{(\pm)}(\xi;E)
    \widetilde{\mathcal F}_\beta^\dagger(\xi).
    \label{eq:131-extended-R}
\end{align}
Note that its upper-left block is the original $\mathcal R_\beta^{(\pm)}$ while the remaining blocks contain the additional energy-dependent weights from $\mathcal X_\beta(E_\beta(\xi))$.
Notably, unlike before, $\widetilde{\mathcal R}_\beta^{(\pm)}(E)$ is not necessarily diagonal across all four components of the enlarged form factor representation.

Similarly to Eq.~\eqref{eq:main-S-source}, the summed amplitudes obey
\begin{align}
    \ket{\widetilde{\boldsymbol S}_{\beta,k}^{(\pm)}}
    ={}&
    \delta_{\beta\alpha}
    \ket{\widetilde{\boldsymbol J}_{\alpha,k}}
    +
    \widetilde{\mathcal R}_\beta^{(\pm)}(E)
    \sum_{\gamma=L,R}
    \widetilde{\mathcal W}_{\beta\gamma}
    \ket{\widetilde{\boldsymbol S}_{\gamma,k}^{(\pm)}}.
    \label{eq:131-extended-LS}
\end{align}
Note that the sum over $\gamma\in\{L,R\}$ present here is due to the 131 term allowing for inelastic reflection.
For simplicity, we can combine the two sides using
\begin{align}
    \widetilde{\mathcal R}^{(\pm)}(E)
    &=
    \begin{pmatrix}
        \widetilde{\mathcal R}_L^{(\pm)}(E)&0\\
        0&\widetilde{\mathcal R}_R^{(\pm)}(E)
    \end{pmatrix},
    \nonumber\\
    \widetilde{\mathcal W}
    &=
    \begin{pmatrix}
        \widetilde{\mathcal W}_{LL}&
        \widetilde{\mathcal W}_{LR}\\
        \widetilde{\mathcal W}_{RL}&
        \widetilde{\mathcal W}_{RR}
    \end{pmatrix}.
    \label{eq:131-full-matrices}
\end{align}
We similarly define,
\begin{align}
    \ket{\widetilde{\boldsymbol J}_k} = \begin{pmatrix}
        \ket{\widetilde{\boldsymbol J}_{L,k}}\\
        \ket{\widetilde{\boldsymbol J}_{R,k}}
    \end{pmatrix},\quad
    \ket{\widetilde{\boldsymbol S}^{(\pm)}_k} = \begin{pmatrix}
        \ket{\widetilde{\boldsymbol S}^{(\pm)}_{L,k}}\\
        \ket{\widetilde{\boldsymbol S}^{(\pm)}_{R,k}}
    \end{pmatrix}.
\end{align}
Then Eq.~\eqref{eq:131-extended-LS} can be written in the unified form
\begin{align}
    \ket{\widetilde{\boldsymbol S}^{(\pm)}_k}
    =
    \left[
        \mathbf1-
        \widetilde{\mathcal R}^{(\pm)}(E)
        \widetilde{\mathcal W}
    \right]^{-1}
    \ket{\widetilde{\boldsymbol J}_k}.
    \label{eq:131-full-LS}
\end{align}

The reduced $\xi$-normalized transition matrix is thus given by
\begin{align}
    \widetilde{\mathcal T}(E)
    =
    -\widetilde{\mathcal W}
    \left[
        \mathbf1-
        \widetilde{\mathcal R}^{(+)}(E)
        \widetilde{\mathcal W}
    \right]^{-1}.
    \label{eq:131-full-T}
\end{align}
One can confirm that this form is equivalent to the full matrix form of $\mathcal{T}_{\beta\alpha}$ in Eqs.~\eqref{eq:main-phase-T-cross},\eqref{eq:main-phase-T-same}.
Note that unlike the original hopping-only theory, the final scattering event can now occur on either side of the junction via the $131$ interaction.

While, we have enlarged the form factor space here, the physical asymptotic channels remain the same as in the earlier theory and are thus labeled only by $(\alpha,a,s)$, where $s=\pm1$ selects the sign of the quasiparticle coordinate $\xi$.
We thus define vector $\widetilde{\mathcal J}_{\alpha,s}(E)$ via
\begin{align}
    &[\widetilde{\mathcal J}_{\alpha,s}(E)]_a = \begin{pmatrix}
        [\mathcal J_{\alpha,s}(E)]_a\\
        \mathcal X_\alpha^\dagger(E - \epsilon_a^{(\alpha)})
        [\mathcal J_{\alpha,s}(E)]_a
    \end{pmatrix}.
    \label{eq:131-extended-J}
\end{align}
The physical transition matrices are thus given by
\begin{align}
    \mathsf T^{131}_{\beta s_f;\alpha s_i}(E)
    &=
    \widetilde{\mathcal J}_{\beta,s_f}^\dagger(E)
    \widetilde{\mathcal T}_{\beta\alpha}(E)
    \widetilde{\mathcal J}_{\alpha,s_i}(E).
\end{align}
Collecting the transition matrix into a four index tensor $\mathsf T^{131}(E)$, the final scattering matrix is thus given by
\begin{align}
    \mathsf S^{131}(E)
    =
    1
    -
    2\pi i\,\mathsf T^{131}(E).
    \label{eq:131-full-S}
\end{align}
The incoming and outgoing channels are again specified by $(\alpha, a ,s)$ with $\alpha\in\{L,R\}$, $a\in \mathcal{O}_\alpha(E)$, and $s\in\{1,-1\}$.

Note that as before, this theory is UV divergent for exact $E_\alpha(\xi)$.
This theory again becomes finite once we work in the near gap limit of $E_\alpha(\xi) = \Delta_\alpha + \xi^2/(2\Delta_\alpha)$.
However, this theory is in some sense ``less divergent" than the earlier theory lacking the 131 term.
In particular, as we will see in Sec.~\ref{app:near-gap-accuracy}, away from the near gap limit, the UV divergence cancels exactly at second order in $t_0$ pushing the divergence to higher order processes.
Including higher order terms beyond $H_{131}^{(2)}$ in the effective Hamiltonian will cancel these divergences order by order.
As we only work at second order here, divergences are only canceled at that order.

\subsection{Results}

We now reproduce the results in the main text but including the 131 correction discussed above.
We find good numerical convergence for the same truncated Hilbert space described in Sec.~\ref{sec:numerics-S-111}. 
In Fig.~\ref{fig:ge-error-ws-131}(a) we plot $P_{131}(1\rightarrow0)$ as a function of initial quasiparticle energy $K_i$ where $P_{131}(1\rightarrow0)$ takes the same definition as Eq.~\eqref{eq:ge-error-probability}, but with respect to $\mathsf S^{131}(E)$ rather than $\mathsf S(E)$.
This plot shows exactly the same qualitative features as Fig.~\ref{fig:ge-error-ws}.
In particular, the same resonances form and are associated with the same thresholds.
However, the resonances are somewhat narrower than the resonances observed in Fig.~\ref{fig:ge-error-ws} and closer to the thresholds.
They are also stronger as the 131 correction shifts the imaginary component of the poles closer to the real axis.

The probability of the $1\rightarrow 0$ decay away from resonances differs by only an $O(1)$ for the theories with and without the 131 correction.
In some regions, we even find that the 131 correction actually strengthens the decay rate relative to purely tunneling theory.

In Fig.~\ref{fig:ge-error-ws-131}(b) we plot the largest Wigner-smith proper delay time for the 131 theory over the same axes in an identical manner to Fig.~\ref{fig:ge-error-ws}(b).
Similarly to before, the resonances are associated with a significantly increased quasiparticle scattering time at the junction.

\begin{figure*}
     \includegraphics[width=\linewidth]{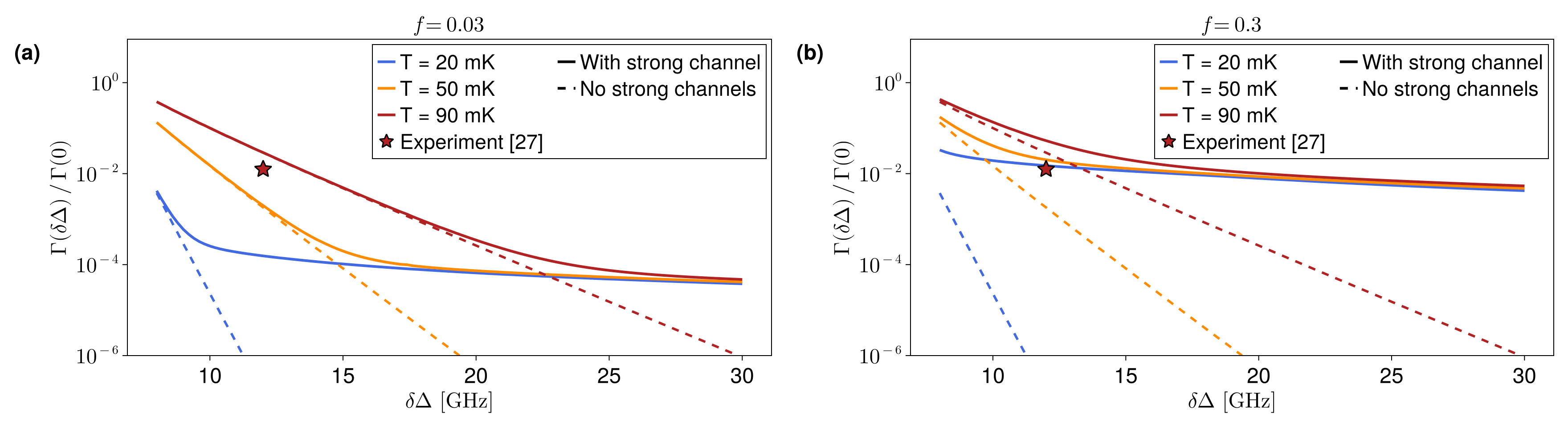}
     \caption{The degree of suppression including the 131 correction given by gap engineering as a function of $\delta\Delta$ for several representative temperatures.
     The solid lines show the rate predicted by the full scattering theory, while the dashed lines show the rate predicted under the Born model. Panel (a) shows the results for a model with a single channel of strength $f = 0.03$ with the rest perturbative while (b) shows the same results but for a channel of strength $f = 0.3$.
     The addition of the 131 term reduces the degree of suppression given by gap engineering relative to Fig.~\ref{fig:ge-thermal}.
     All other parameters are the same as in Fig.~\ref{fig:ge-thermal}.}\label{fig:ge-thermal-131}
\end{figure*}

In Fig.~\ref{fig:ge-thermal-131} we plot the suppression, including the 131 correction, given by gap engineering in an identical manner to Fig.~\ref{fig:ge-thermal} in the main text.
We report the results for several representative temperatures for $f = 0.03$ and $f = 0.3$.
Notably, the degree of suppression is further reduced once we include the 131 correction.

\subsection{Cancellation of UV divergence at second order in tunneling}\label{app:near-gap-accuracy}

Using our full theory including the 131 correction, we now discuss single quasiparticle scattering at second order in $t_0$.
This gives the leading order terms for the inelastic quasiparticle reflection we discuss in the main text.
We will find that after including the effects of the 131 correction, second order scattering is UV finite without having to work in the near gap limit.
By comparing the exact expression for $E_\alpha(\xi)$ with the near gap form, we can thus probe the accuracy of the near gap limit we take throughout the remainder of the text.

We note that Ref.~\cite{Lutchyn_2007} also considers second-order quasiparticle-induced relaxation, focusing on a charge qubit whose computational states are superpositions of two charge states.
Our treatment is markedly different in two ways.
First we keep the full phase Hilbert space appropriate to a transmon rather than truncating it to include only the computational states.
Furthermore, we include the virtual-pair exchange interaction generated by second-order Schrieffer-Wolff theory.
As shown below, the latter cancels the UV divergence that appears in the full second-order scattering operator.
While this divergence is absent from inelastic matrix elements that transition between orthogonal qubit states, the cancellation is necessary to obtain a UV-finite scattering operator that also describes elastic scattering.

Two processes contribute at second order in $t_0$ -- the standard 111 process and the 131 process.
Furthermore, all scattering at second order must start and end on the same side of the junction.
Using Eq.~\ref{eq:131-U-factorized-PM} for the 131 process, we can thus construct the second order T-matrix as
\begin{align}
    \mathcal{T}^{(2)}_{\alpha\alpha}(\xi_f,\xi_i;E) =\ &\frac{1}{2}(\mathcal{X}_\alpha(E_\alpha(\xi_f)) + \mathcal{X}^\dagger_\alpha(E_\alpha(\xi_i)))\nonumber\\
    &- \mathcal{W}_{\alpha\bar\alpha}\mathcal{R}_{\bar\alpha}^{(+)}(E)\mathcal{W}_{\bar\alpha\alpha}.
\end{align}
Note that as we are effectively performing a leading-order Born approximation, we do not have to make use of the further enlarged form-factor space here.

Let us now consider the exact BCS dispersion, $E_\alpha(\xi)=\sqrt{\Delta_\alpha^2+\xi^2}$.
Let us also impose a symmetric UV cutoff $\Lambda$ on $|\xi|<\Lambda$.
We will take the limit $\Lambda\rightarrow \infty$ later.
As noted before, the divergence in the 111 term stems from the propagator given by Eq.~\eqref{eq:bd-PM-loops}.
In the limit of large $\xi$, the integrand of ${R}_{\alpha}^{(+)}(\xi,E)$ satisfies
\begin{align}
    \frac{1}{E_\alpha(\xi)-E+H_\alpha-i0^+}
    =\ &\frac{\mathbf{1}_\phi}{E_\alpha(\xi)}
    - \frac{H_\alpha-E-i0^+}{E_\alpha(\xi)^2}\nonumber\\
    &+ O(E_\alpha(\xi)^{-3}).
\end{align}
Note that in writing the big $O$ notation here, we are implicitly restricting ourselves to considering scattering between only finite level states.
As these are the only asymptotically open channels, this restriction is appropriate.
We have that
\begin{align}
    p_\alpha(\xi)^2 &= \frac{1}{2}\left(1+ \frac{\Delta_\alpha}{E_\alpha(\xi)}\right),\
    m_\alpha(\xi)^2 = \frac{1}{2}\left(1- \frac{\Delta_\alpha}{E_\alpha(\xi)}\right).
\end{align}
Therefore, as $E_\alpha(\xi) = O(|\xi|)$, the integrand of $\mathcal{R}_{\alpha P}^{(+)}(E
)$ and $\mathcal{R}_{\alpha M}^{(+)}(E)$ both take the form
\begin{align}
    \frac{\mathbf{1}_\phi}{2E_\alpha(\xi)} + O(|\xi|^{-2}).
\end{align}
While the first term gives rise to a UV-divergence, the second term is UV-finite.

Let us define
\begin{align}
    c_{\alpha,\Lambda}
    &\equiv \nu\int_{-\Lambda}^{\Lambda}
       \frac{d\zeta}{2E_\alpha(\zeta)}
     =\nu\operatorname{arsinh}\frac{\Lambda}{\Delta_\alpha}
     =\nu\ln\frac{2\Lambda}{\Delta_\alpha}+o(1).
    \label{eq:uv-common-log}
\end{align}
Then the full integrated resolvent can be written in the form
\begin{align}
    \mathcal R_{\alpha,\Lambda}^{(+)}(E)
    =c_{\alpha,\Lambda}\mathbf1_2
     +\overline{\mathcal R}_\alpha^{(+)}(E)+o(1).
    \label{eq:uv-R-asymptotic}
\end{align}
Here $\mathbf1_2$ includes the identity on the junction phase Hilbert space as well as the identity on the form factor space, and $\overline{\mathcal R}_\beta^{(+)}(E)$ is the UV finite component of the the resolvent taken in the $\Lambda\rightarrow\infty$ limit.

\begin{figure*}[t]
     \includegraphics[width=\linewidth]{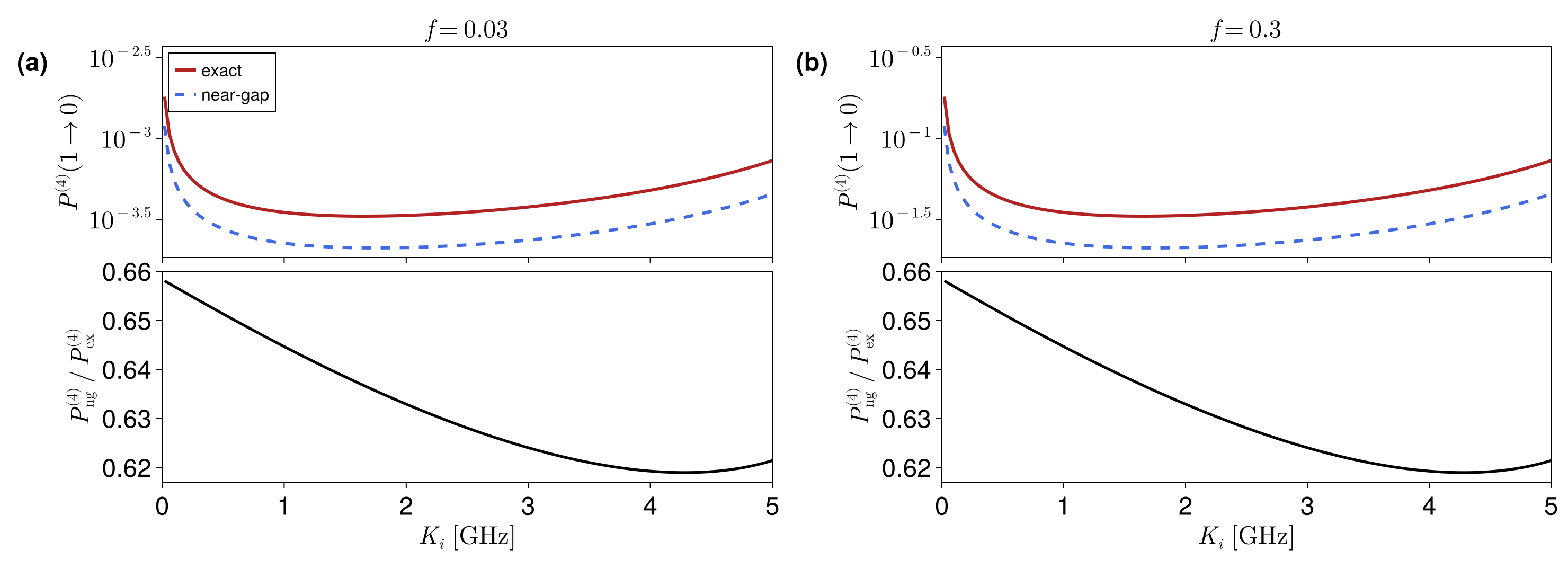}
     \caption{(a) The second order decay probability for $f = 0.03$ from $\ket{1,R}\rightarrow\ket{0,R}$ for the exact energy dispersion and in the near-gap limit.
     The bottom panel plots their ratio also as a function of quasiparticle energy $K_i$.
     Note that the $K_i$ considered lie away from relevant thresholds and resonances.
     (b) The same plots but for $f = 0.3$.
     Note that the ratio between the exact energy dispersion and the near gap limit remain relatively $f$ and $K_i$ independent and are $O(1)$ throughout.
     This indicates that while the near-gap limit does provide roughly accurate results, it is likely to consistently slightly underestimate the probability of decay.
     All other parameters are the same as in Fig.~\ref{fig:ge-error-ws}.}\label{fig:second-order-near-gap}
\end{figure*}

We can apply identical logic to the divergence in the 131 term.
Let $A_{\alpha a}(\mathcal{E}) = \mathcal{E} + H_\alpha^{\rm [3]} - \epsilon_a^{(\alpha)}$.
Then
\begin{align}
    \mathcal Q_{\alpha a} = \frac{\mathbf1_\phi}{E_{\bar\alpha}} - \frac{1}{E_{\bar\alpha}^2}\left(\mathbf1_\phi+\frac{A_{\alpha a}}{E_{\bar\alpha}}\right)^{-1} A_{\alpha a}.
\end{align}
Thus, the integrand of $\mathcal{X}_\alpha$ for a given transmon states takes the form
\begin{align}
    B_{\alpha s}^\dagger\mathcal Q_{\alpha a}B_{\alpha r}
    =\ &\frac{B_{\alpha s}^\dagger B_{\alpha r}}
    {E_{\bar\alpha}}\nonumber\\
    &-\frac{1}{E_{\bar\alpha}^2}
    B_{\alpha s}^\dagger
    \left(\mathbf1_\phi+\frac{A_{\alpha a}}{E_{\bar\alpha}}\right)^{-1}
    A_{\alpha a}B_{\alpha r}.
\end{align}
In the limit $\zeta\rightarrow\infty$, both $B_{\alpha r}$ and $B_{\alpha s}$ remain $O(1)$.
Furthermore, for fixed finite-energy transmon states, $(\mathbf1_\phi+A_{\alpha a}/E_{\bar\alpha})^{-1}A_{\alpha a}$ remains $O(1)$.
Thus, the second term is $O(|\zeta|^{-2})$ and contributes a UV-convergent term to $\mathcal X_\alpha$.
The first term, however, is $O(|\zeta|^{-1})$ and gives rise to a logarithmic UV divergence.

The UV divergent component is thus given by
\begin{align}
    [\mathcal{X}_{\alpha,\Lambda}(\mathcal E)]_{rs}
    =\ &\nu\int_{-\Lambda}^{\Lambda}d\zeta\,
    \frac{B_{\alpha s}^\dagger(\zeta)B_{\alpha r}(\zeta)}
    {E_{\bar\alpha}(\zeta)}+O(1)\nonumber\\
    =\ &\nu\int_{-\Lambda}^{\Lambda}d\zeta\,
    \frac{1}{2E_{\bar\alpha}(\zeta)}
    \Big(
    B_{\alpha s}^\dagger(\zeta)B_{\alpha r}(\zeta)
    \nonumber\\
    &\qquad
    +B_{\alpha s}^\dagger(-\zeta)B_{\alpha r}(-\zeta)
    \Big)+O(1)\nonumber\\
    =\ &\nu\int_{-\Lambda}^{\Lambda}d\zeta\,
    \frac{t_0^2\mathbf1_\phi\delta_{sr}}
    {2E_{\bar\alpha}(\zeta)}+O(1)\nonumber\\
    =\ &t_0^2c_{\bar\alpha,\Lambda}
    \mathbf1_\phi\delta_{sr}+O(1).
\end{align}
where $O(1)$ is with respect to $\Lambda$.
As a result, we have that
\begin{align}
    \mathcal X_{\alpha,\Lambda}(\mathcal{E})
    =t_0^2c_{\bar\alpha,\Lambda}\mathbf1_2
     +\overline{\mathcal X}_\alpha(\mathcal{E})+o(1)
    \label{eq:uv-X-asymptotic}
\end{align}
where $\overline{\mathcal X}_\alpha$ is the UV finite component taken in the $\Lambda\rightarrow \infty$ limit.

Finally, we must include the action of the two vertices in the 111 process on the UV divergent diagonal component.
We have that
\begin{align}
    \mathcal W_{\alpha\bar\alpha}
    \mathcal W_{\bar\alpha\alpha}
    =t_0^2\mathbf1_2.
    \label{eq:uv-W-unitarity}
\end{align}
Hence, the UV-divergent components satisfy
\begin{align}
    \frac{1}{2}(t_0^2c_{\bar\alpha,\Lambda}\mathbf1_2 + (t_0^2c_{\bar\alpha,\Lambda}\mathbf1_2)^\dagger)
    -c_{\bar\alpha,\Lambda}
      \mathcal W_{\alpha\bar\alpha}
      \mathcal W_{\bar\alpha\alpha}
    =0.
    \label{eq:uv-log-cancellation}
\end{align}
Therefore, taking the limit $\Lambda\rightarrow\infty$ gives that
\begin{align}
    \mathcal T_{\alpha\alpha}^{(2)}
        (\xi_f,\xi_i;E)
    ={}&\frac12\left[
        \overline{\mathcal X}_\alpha(E_\alpha(\xi_f))
       +\overline{\mathcal X}_\alpha(E_\alpha(\xi_i))^\dagger
        \right]\nonumber\\
    &-\mathcal W_{\alpha\bar\alpha}
       \overline{\mathcal R}_{\bar\alpha}^{(+)}(E)
       \mathcal W_{\bar\alpha\alpha},
    \label{eq:uv-finite-exact-T}
\end{align}
so the second-order T-matrix is finite with $\Lambda\to\infty$.

Note that we do not attempt to compute the analytic form of $\overline{\mathcal R}_\alpha^{(+)}(E)$ here.
For the purposes of numerics, it is sufficient to simulate a large UV cut off $\Lambda$ and check convergence of the results as $\Lambda$ is increased.
The fact that the quantities of interest numerically converge in the $\Lambda\rightarrow\infty$ limit provides an additional confirmation of the cancellation of the divergent component.

It is worth pausing to note that the second order term is only finite due to the precise cancellation between the 111 and 131 term.
Not including the 131 correction as in many past works~\cite{catelani2012decoherence,houzet2023oddparity,houzet2026absqubit, Lutchyn_2007} will result in a UV-divergent second order correction to elastic scattering.
However, while the cancellation holds exactly at second order, it does not hold at higher order.
Thus, our self-consistently resummed scattering theory remains UV-divergent.
To cancel higher order divergences requires including the higher order terms equivalent to the $H_{131}^{(2)}$ in the effective Hamiltonian.
Working in the near-gap limit, as we do elsewhere, lifts the divergence.

\subsection{Accuracy of the near-gap limit at second order}
 
We now compare leading-order, inelastic reflection in and away from the near-gap limit and find that they agree up to a $O(1)$ factor.

At second order for energies below the gap difference, the S-matrix including the 131 term is given by
\begin{align}
    \mathsf S^{(2)}(E) = 1 - 2\pi i\mathsf T^{(2)}(E)
\end{align} where
\begin{align}
    \mathsf T^{(2)}_{\beta s_f; \alpha s_i}(E)
    =\mathcal{J}^\dagger_{\beta s_f}(E)
   \mathcal{T}^{(2)}_{\beta\alpha}(E)\mathcal{J}_{\alpha s_i}(E).
\end{align}
Note that this ignores first order processes as the corresponding channels are closed for $K_i<K_B$.
Let $S^{(2)}_{\rm ex}(E)$ be the second order scattering matrix evaluated for $E_\alpha(\xi) = \sqrt{\Delta_\alpha^2 + \xi^2}$ while $S^{(2)}_{\rm ng}(E)$ is the second order scattering matrix evaluated in the near-gap limit with $E_\alpha(\xi) = \Delta_\alpha + \xi^2/(2\Delta_\alpha)$.

Using these second order S-matrices, we can define corresponding decay probabilities $P_{\rm ex}^{(4)}(1\rightarrow 0)$ and $P_{\rm ng}^{(4)}(1\rightarrow 0)$ via Eq.~\eqref{eq:ge-error-probability}.
Note that while $\mathsf S^{(2)}(E)$ is second order in $t_0$, the probability $P^{(4)}$ is fourth order in $t_0$.

In Fig.~\ref{fig:second-order-near-gap} we plot $P^{(4)}_{\rm ex}$ and $P^{(4)}_{\rm ng}$ as a function of quasiparticle $K_i$ as well as their ratio $P^{(4)}_{\rm ng}/P^{(4)}_{\rm ex}$.
In panel (a) we show the results for $f = 0.03$ while in panel (b) we show $f = 0.3$.
Other parameters are the same as in Fig.~\ref{fig:ge-error-ws}.
Notably, the ratio of the the two theories hovers around $0.64$ throughout the regime considered.
This holds across the values of $f$ as well.
This suggests that the near-gap approximation is reasonable, though it consistently underestimates the exact result at leading order by an $O(1)$ factor.

\section{Many-body effects and scattering time}
\label{app:manybody-and-scattering-time}

\subsection{Relative importance of many-body effects on scattering}
\label{app:manybody-estimate}

The resonant enhancement of quasiparticle proper-delay time raises the possibility that additional quasiparticles perturb the junction before the initial scattering event has completed.
Such additional interactions would give rise to many-body corrections to the single quasiparticle scattering theory that we describe.
Here we estimate the relative importance of such many-body corrections by treating the retained channel explicitly while assuming that the remaining weak channels act as a
Markovian quasiparticle bath.
There are two classes of multi-quasiparticle effects -- additional quasiparticles perturbing the junctions through the weak channels, and additional quasiparticles perturbing the junctions in one of the few strong channels.
We estimate each effect in turn, and find that both are weak in the parameter regime of interest. 

Our argument works by comparing $\tau_J$, the characteristic time scale of single-quasiparticle scattering near the junction, versus $\tau_\text{err}$, and $\tau_\text{qp}$, which are the characteristic time scales for the two many-body effects mentioned above, respectively. We will find that $\tau_J\ll \tau_\text{err},\tau_\text{qp}$ and therefore the many-body effects are unimportant during the scattering event.

In Sec.~\ref{subsec:Manybody-weak-channels} and Sec.~\ref{subsec:Manybody-strong-channels} we estimate $\tau_{\rm err}$ and $\tau_{\rm qp}$ respectively.
In Sec.~\ref{subsec:DJ-density-matrix} we define and compute $\tau_J$, finding it to be $\tau_J\sim 8$ns for $f = 0.3$ away from resonances but as large as $30$ns near resonances.
As resonances effects are subdominant for thermally distributed quasiparticles, we use the smaller scattering time of $\sim 8$ns in our estimates below.
For rare incident quasiparticles near resonance points, the magnitude of many-body effects is expected to increase by roughly an order of magnitude.

\subsubsection{Many-body effects from weak channels}\label{subsec:Manybody-weak-channels}

We start by estimating the many-body effects of quasiparticles in the many weak channels.
Standard Born--Markov treatments of quasiparticle-induced decoherence allow for the effect of those channels on a retained system to be governed by a Lindbladian equation with characteristic time-scale $\tau_{\rm err}$~\cite{catelani2012decoherence}.
Applying this Lindbladian to a system composed of the junction and the retained channel, the effects of the weak channels during the scattering event are parametrically of the order $\tau_J/\tau_{\rm err}$.
Importantly, this estimate is controlled by the rate at which the remaining quasiparticles dynamically disturb the junction, rather than by the total rate of incident quasiparticles at the junction.

Experimentally, during quasiparticle bursts gap engineered qubits in the regimes we consider have been measured to have relaxation time scales on the order of $\tau_{\rm err}\simeq80\mu$s~\cite{mcewen2024resisting}. Combining with estimates of $\tau_J$ in Fig.~\ref{fig:DJ_time_tau_J}, this upper bounds the many-body effects of the weak channels on the error probabilities we present in Fig.~\ref{fig:ge-error-ws} by $\tau_J/\tau_{\rm err}\lesssim 10^{-4}$.
This is small relative to the error probabilities that we predict for larger channel fractions like $f = 0.3$ (which tend to be near $O(10^{-2})$), but not insignificant for smaller channel fractions such as $f = 0.03$ (which hover around $O(10^{-4})$).

Nonetheless, we note that the measured relaxation time of $\tau_{\rm err}\simeq80\mu$s counts all relaxation processes, not just quasiparticle induced relaxation.
Indeed Ref.~\cite{mcewen2024resisting} explicitly notes that this time is likely not be dominated by quasiparticle poisoning.
In practice, the relaxation time scale due to weak channels in a gap engineered transmon is likely to be significantly larger than $80\mu$s, resulting in many-body effects from weak channels contributing significantly less than the above $O(10^{-4})$ bound.
However, further experiments that separately resolve the quasiparticle-induced contribution to the relaxation rate would be needed to more accurately estimate the correction's magnitude.

\subsubsection{Many-body effects from the retained channel}\label{subsec:Manybody-strong-channels}

We now turn to many-body effects from quasiparticles in the retained channel.
Because the retained channel is treated beyond a Born-approximation and supports long-lived resonant states, we do not assume that its dynamics can be reduced to the weak-coupling Lindbladian description used for the remaining channels.
As a result, estimating the many-body effects of quasiparticles in the retained channel requires estimating the incoming flux of quasiparticles in that channel.

Let us assume a quasiparticle density $n_{\rm qp}$ and conservatively take the quasiparticle velocity to be given by the Fermi velocity $v_F$.
Given a junction of area $A$, the total incoming rate of quasiparticles incident on the junction is thus $\Gamma_{\rm qp}\sim n_{\rm qp}v_FA$.
The number of channels in a junction is given by $N_{\rm ch}/A\sim k_F^2$ for $k_F$ the Fermi-wave vector~\cite{willsch2024josephsonharmonics}.
Thus, the incident quasiparticle rate per channel is given by
\begin{align}
    \frac{1}{\tau_\text{qp}}\equiv\Gamma_{\rm ch} \sim \frac{n_{\rm qp}v_F}{k_F^2}.
\end{align}
Large quasiparticle bursts have been estimated to produce quasiparticle relative densities of order $x_{\rm qp}=n_{\rm qp}/n_{\rm cp}\sim10^{-5}$~\cite{mcewen2024resisting}.
Taking the Cooper-pair density of aluminum to be $n_{\rm cp}\simeq2.8\times10^6\mu{\rm m}^{-3}$~\cite{martinis2021saving}, $v_F\sim 10^6ms^{-1}$ and $k_F\sim 10^{10}m^{-1}$ gives that
$\Gamma_{\rm ch}\sim 10^5 s^{-1}$.

The probability of second quasiparticle striking the junction in the retained channel before the first quasiparticle leaves, is thus on the order of
\begin{align}
    p_{\rm ov}= \frac{\tau_J}{\tau_\text{qp}}\sim 10^{-3}.
\end{align}
This results in a small correction to probabilities presented in Fig.~\ref{fig:ge-error-ws},
and we anticipate that many-body effects in the same retained channel are also sub-dominant.

In practice, there is likely to be more than one comparatively large channels than give rise to non-Markovian dynamics.
The above probability indicates that as long as the number of such channels is $\ll O(10^3)$, many-body effects likely remain negligible.
We leave a detailed evaluation of regimes where this does not hold to future work.

\subsection{Finite-time convergence of the reduced junction density matrix}
\label{subsec:DJ-density-matrix}

In this subsection we estimate the single-particle scattering time $\tau_J$. In the main-text we used the maximum Wigner-Smith proper delay time as a proxy for this. 
However, this time is independent of the incoming scattering state and can even be negative.
For these reasons, it would be inaccurate to use the maximum Wigner-Smith proper-delay time to estimate the magnitude of many-body corrections.
As a proxy of the relevant scattering time we instead consider the time it takes for the junction density matrix to converge to its asymptotic value, after tracing out the incoming quasiparticle in the retained channel.

\subsubsection{Incoming wave packet}

Consider an incoming state $i=(\alpha_i,a_i,s_i)$ in the retained conduction channel, where $s_i=\pm1$ selects whether the incoming quasiparticle is electron like or hole like respectively.
Here we assume the transmon is initialized at time t= $-\infty$ to the eigenstate $a_i$ of $H_{\rm phase}$ with the quasiparticle starting on side $\alpha_i$.
We now construct a wave packet formed from scattering states whose boundary conditions (at $t = -\infty$) all share the incoming state $i$.
This means that at $t = -\infty$, the transmon density matrix, after tracing out the quasiparticle Hilbert space, will be given by
\begin{align}
    \rho_J^{\rm in}(t) = \ket{a_i,\alpha_i}\bra{a_i,\alpha_i}.
\end{align}
Note that the phase factors due to time evolution under $e^{-i H_{\alpha_i} t/\hbar}$ cancel leaving the density matrix time independent.

The initial transmon density matrix does not fix the scattering process -- we must introduce a wave packet formed over incoming quasiparticle energy modes $k$.
For a given energy mode $k$ in the conduction channel, let the total energy of the corresponding incoming state be $E_i(k)$ for
\begin{align}
    E_i(k)=E_{\alpha_i a_i}(k),\quad
    E_{\beta b}(q)=E_\beta(\xi_q)+\epsilon_b^{(\beta)},
    \label{eq:DJ-channel-energy}
\end{align}
We similarly abbreviate the density of states at total energy $E$ as $\rho_i(E)\equiv\rho_{\alpha_i a_i}(E)$.
Let
\begin{align}
    \ket{\Psi_{i,k}^{(+)}}
    =
    \sum_{\beta,q}
    \ket{\psi_{\beta,q;i,k}^{(+)}}_{\rm J}
    \ket{q,\beta}_{\rm qp}.
\end{align}
denote the outgoing Lippmann--Schwinger state constructed in Sec.~\ref{app:S_mat_111} (or Sec.~\ref{app:S_mat_131} if one includes the 131 correction) from the bare incident state $\ket{a_i,\alpha_i}\ket{k,\alpha_i}_{\rm qp}$.

To construct a wave packet from such states, we choose a complex energy envelope $g(E)$ to represent the eigenstate distribution at time $t = 0$, that satisfies
\begin{align}
    \int dE\,|g(E)|^2=1.
    \label{eq:DJ-packet-normalization}
\end{align}
For simplicity, we will assume that no outgoing transmon state thresholds lie in the energies over which the wave packet has support.
The energy normalized scattering wave-packet is then given by
\begin{align}
    \ket{\Phi_i(t)}
    ={}&\sum_{k}\Theta(s_i\xi_k)\sqrt{\frac{2}{V\rho_i(E_i(k))}}\,
      g(E_i(k))
      \nonumber\\
    &\times e^{-iE_i(k)t/\hbar}\ket{\Psi_{i,k}^{(+)}},\\
    ={}&\sum_{\beta,q}\ket{\psi_{\beta,q;i}(t)}
      \ket{q,\beta}_{\rm qp}\label{eq:DJ-exact-packet-in}
\end{align}
where we have defined
\begin{align}
    \ket{\psi_{\beta,q;i}(t)}
    ={}&\sum_{k}\Theta(s_i\xi_k)
    \sqrt{\frac{2}{V\rho_i(E_i(k))}}\,
    g(E_i(k))e^{-iE_i(k)t/\hbar}
    \nonumber\\
    &\times\ket{\psi_{\beta,q;i,k}^{(+)}}.
    \label{eq:DJ-packet-coefficients}
\end{align}
In both cases the $\Theta$ function ensures we select the appropriate electron like or hole like quasiparticles.
The normalization factor $\sqrt{2/[V\rho_i(E_i(k))]}$ is chosen so that the wave packet is normalized to $1$ in the continuum limit $\frac{1}{V}\sum_k\rightarrow \int \rho_i(E)dE$.
It is worth reiterating that the sum in Eq.~\eqref{eq:DJ-exact-packet-in} is over quasiparticle energies $\xi_k$ and not over initial transmon states.

To arrive at the transmon density matrix for such an incoming wave packet, we trace over the quasiparticle Hilbert space giving
\begin{align}
    \rho_J(t)
    &=\sum_{\beta,q}
      \ket{\psi_{\beta,q;i}(t)}
      \bra{\psi_{\beta,q;i}(t)}.
    \label{eq:DJ-rho-exact}
\end{align}
At times far from the scattering time, we expect this density matrix to converge to its asymptotic form.
At $t = -\infty$, the incoming asymptotic form is simply given by $\rho_J^{\rm in}$ -- independent of the form of $g(E)$.
At $t = \infty$ the outgoing asymptotic form must be computed using the scattering matrix and becomes $g(E)$ dependent.
The scattering time can thus be understood as the time it takes the transmon density matrix to move between these two asymptotic values.

\subsubsection{Outgoing asymptotic density matrix}

To compute the outgoing asymptotic packet we replace the outgoing Lippmann--Schwinger states by their bare channels.
In the energy-normalized representation, the outgoing amplitude in channel $f = (\beta,b,s_f)$ is $g(E)\mathsf S_{f;i}(E)$, where $\mathsf S(E)$ is the scattering matrix defined in Eq.~\eqref{eq:ws-S-from-T} in Sec.~\ref{app:S_mat_111} (or if one includes the 131 correction given by $S^{131}$ in Eq.~\eqref{eq:131-full-S}).
Using the same normalization as Eq.~\eqref{eq:DJ-exact-packet-in}, the asymptotic wave packet takes the form
\begin{align}
    \ket{\Phi_i^{\rm out}(t)}
    &=\sum_{\beta,q}
      \ket{\psi_{\beta,q;i}^{\rm out}(t)}
      \ket{q,\beta}_{\rm qp},
    \label{eq:DJ-asymptotic-packet}
\end{align}
where we have defined
\begin{align}
    \ket{\psi_{\beta,q;i}^{\rm out}(t)}
    ={}&\sum_b
      \sqrt{\frac{2}{V\rho_{\beta b}(E_{\beta b}(q))}}\,
      g(E_{\beta b}(q))\label{eq:DJ-asymptotic-time-component}\\
    &\times e^{-iE_{\beta b}(q)t/\hbar}
      \mathsf S_{b\beta\operatorname{sgn}(\xi_q);i}
        (E_{\beta b}(q))\ket{b,\beta} \nonumber.
\end{align}
Note that due to its asymptotic nature, Eq.~\eqref{eq:DJ-asymptotic-time-component} sums only over outgoing transmon states $b$ rather than summing over all quasiparticle energy modes $k$ as in Eq.~\eqref{eq:DJ-packet-coefficients} -- the energy modes are taken only at their on-shell values.
It is also worth noting that the sum over $q$ corresponds to both positive and negative values of $\xi_q$ -- regardless of whether the incoming state was electron or hole like.

The outgoing asymptotic transmon density matrix is thus given by
\begin{align}
    \rho_J^{\rm out}(t)
    &=\sum_{\beta,q}
      \ket{\psi_{\beta,q;i}^{\rm out}(t)}
      \bra{\psi_{\beta,q;i}^{\rm out}(t)}.
    \label{eq:DJ-rho-asymptotic}
\end{align}

\subsubsection{Definition of junction convergence}

To identify the scattering time of the quasiparticle wave packet we consider the difference between the full transmon density matrix and its asymptotic counterparts evaluated at the same time.
We compute the distance between the full density matrix and the incoming asymptotic density matrix by
\begin{align}
    D_J^{\rm in}(t)
    &=\frac12\left\|\rho_J(t)-\rho_J^{\rm in}(t)\right\|_1
    \label{eq:DJ-in-def}
\end{align}
where $\|\cdot\|_1$ the trace norm defined so that
\begin{align}
    \|A\|_1 = \sum_n\sigma_n(A)
\end{align}
for $\sigma_n(A)$ the $n^\text{th}$ singular value of $A$.
This distance is normalized so that $D_J^{\rm in}(t)\in[0,1]$.
Similarly, we define the distance between the full density matrix and the outgoing asymptotic density matrix by
\begin{align}
    D_J^{\rm out}(t)
    &=\frac12\left\|\rho_J(t)-\rho_J^{\rm out}(t)\right\|_1
    \label{eq:DJ-out-def}
\end{align}
For times $t\rightarrow -\infty$ we have that $D_J^{\rm in}(t)\rightarrow 0$, while for times $t\rightarrow \infty$ we have $D_J^{\rm out}(t)\rightarrow 0$.

Let $\epsilon$ be a chosen accuracy parameter and
\begin{align}
    t_J^{\rm in}(\epsilon) &= \inf\{t\in\mathbb{R}:D_J^{\rm in}(t)>\epsilon\}\\
    t_J^{\rm out}(\epsilon) &= \sup\{t\in\mathbb{R}:D_J^{\rm out}(t)>\epsilon\}
\end{align}
We thus define the scattering time to accuracy $\epsilon$ as
\begin{align}
    \tau_J(\epsilon) = t_J^{\rm out}(\epsilon) - t_J^{\rm in}(\epsilon).\label{eq:tau_J_def}
\end{align}
As other quasiparticles beyond the selected quasiparticle will scatter relative to the transmon density matrix, this density matrix convergence time provides the correct measure of the time scale for which many-body effects can matter.

\subsubsection{Evaluating $D_{J}^{\rm in}(t)$ and $D_{J}^{\rm out}(t)$}

We now turn to the numerical evaluation of $D_{J}^{\rm in}(t)$ and $D_{J}^{\rm out}(t)$.
While we will use the same notation as in Sec.~\ref{app:S_mat_111}, we note that the derivation follows identically in the presence of the 131 term under the replacements $\mathcal R\rightarrow\widetilde{\mathcal{R}}$, $\mathcal J\rightarrow\widetilde{\mathcal{J}}$, $\mathcal F\rightarrow\widetilde{\mathcal{F}}$, $\mathcal T\rightarrow\widetilde{\mathcal{T}}$.

It is useful to introduce the difference of the packet coefficients,
\begin{align}
    \ket{\chi_{\beta,q;i}(t)}
    &=\ket{\psi_{\beta,q;i}(t)}
      -\ket{\psi_{\beta,q;i}^{\rm out}(t)}.
    \label{eq:DJ-residual-definition}
\end{align}
The density matrix difference then follows as
\begin{align}
    \rho_J(t)-\rho_J^{\rm out}(t)
    ={}&\sum_{\beta,q}\Big(
      \ket{\psi_{\beta,q;i}^{\rm out}(t)}
      \bra{\chi_{\beta,q;i}(t)}+\mathrm{H.c.}
      \nonumber\\
    &+\ket{\chi_{\beta,q;i}(t)}
      \bra{\chi_{\beta,q;i}(t)}\Big),\label{eq:rho-difference-chi}
\end{align}
from which we can calculate
$D_J^{\rm out}(t)=\|\rho_J(t)-\rho_J^{\rm out}(t)\|_1/2$.

To simplify $\ket{\chi_{\beta,q;i}(t)}$, note that in Eq.~\eqref{eq:DJ-packet-coefficients} express $\ket{\psi_{\beta,q;i}(t)}$ in terms of $ \ket{\psi_{\beta,q;i,k}^{(+)}}$.
As shown in Eqs.~\eqref{eq:main-oneqp-source-cloud} and \eqref{eq:delta-psi-111}, the latter quantity is given by
\begin{align}
    \ket{\psi_{\beta,q;i,k}^{(+)}}
    &=\delta_{\beta\alpha_i}\delta_{qk}\ket{a_i,\alpha_i}
      +\ket{\delta\psi_{\beta,q;i,k}^{(+)}}
\end{align}
for
\begin{align}
    \ket{\delta\psi_{\beta,q;i,k}^{(+)}}
    ={}-\frac1V &R_\beta^{(+)}(\xi_q;E_i(k))
      \mathcal F_\beta^\dagger(\xi_q)
      \label{eq:DJ-mode-scattered-component}\\
    &\times\mathcal T_{\beta\alpha_i}(E_i(k))
      \mathcal F_{\alpha_i}(\xi_k)\ket{a_i,\alpha_i}.\nonumber
\end{align}
Converting to continuum notation via
\begin{align}
    \sum_{k}\Theta(s_i\xi_k)&\rightarrow
      \frac V2\int dE\,\rho_i(E)
\end{align}
and recalling that
\begin{align}
    [\mathcal J_{\alpha_i s_i}(E)]_{a_i}
    &=\sqrt{\frac{\rho_i(E)}2}\,
      \mathcal F_{\alpha_i}(s_i\xi_i(E))\ket{a_i,\alpha_i},
\end{align}
thus gives that
\begin{align}
    \ket{\psi_{\beta,q;i}(t)}
    ={}&\delta_{\beta\alpha_i}\Theta(s_i\xi_q)
      \sqrt{\frac{2}{V\rho_i(E_i(q))}}\,
      g(E_i(q))\nonumber\\
      &\times e^{-iE_i(q)t/\hbar}\ket{a_i,\alpha_i}
      \nonumber\\
    &-\frac1{\sqrt V}\int dE\,g(E)e^{-iEt/\hbar}
      R_\beta^{(+)}(\xi_q;E)\mathcal F_\beta^\dagger(\xi_q)
      \nonumber\\
    &\times\mathcal T_{\beta\alpha_i}(E)
      [\mathcal J_{\alpha_i s_i}(E)]_{a_i}.
    \label{eq:DJ-exact-coefficient-energy-integral}
\end{align}

We now turn to the asymptotic coefficient $\ket{\psi_{\beta,q;i}^{\rm out}(t)}$ given in Eq.~\eqref{eq:DJ-asymptotic-time-component}.
By Eqs.~\ref{eq:transformed-T-111} and \ref{eq:ws-S-from-T}, the S-matrix takes the form
\begin{align}
    \mathsf S_{b\beta s_f;i}(E)
    ={}&\delta_{\beta\alpha_i}\delta_{ba_i}\delta_{s_fs_i}\\
    &-2\pi i\,[\mathcal J_{\beta s_f}(E)]_b^\dagger
      \mathcal T_{\beta\alpha_i}(E)
      [\mathcal J_{\alpha_i s_i}(E)]_{a_i}\nonumber.
\end{align}
Note that for $E=E_{\beta b}(q)$,
\begin{align}
      \sqrt{\frac{2}{V\rho_{\beta b}(E)}}\,
      [\mathcal J_{\beta\,\operatorname{sgn}(\xi_q)}(E)]_b^\dagger
      =\frac1{\sqrt V}\bra{b,\beta}
      \mathcal F_\beta^\dagger(\xi_q).
\end{align}
Therefore,
\begin{align}
    \ket{\psi_{\beta,q;i}^{\rm out}(t)}
    ={}&\delta_{\beta\alpha_i}\Theta(s_i\xi_q)
      \sqrt{\frac{2}{V\rho_i(E_i(q))}}\,
      g(E_i(q))\label{eq:DJ-asymptotic-coefficient-expanded}\\
      &\times e^{-iE_i(q)t/\hbar}\ket{a_i,\alpha_i}
      \nonumber\\
    &-\frac{2\pi i}{\sqrt V}\sum_b
      g(E_{\beta b}(q))e^{-iE_{\beta b}(q)t/\hbar}
      \ket{b,\beta}\bra{b,\beta}
      \nonumber\\
    &\times\mathcal F_\beta^\dagger(\xi_q)\mathcal T_{\beta\alpha_i}(E_{\beta b}(q))
      [\mathcal J_{\alpha_i s_i}(E_{\beta b}(q))]_{a_i}.
    \nonumber
\end{align}

\begin{figure*}
    \centering
    \includegraphics[width=\linewidth]{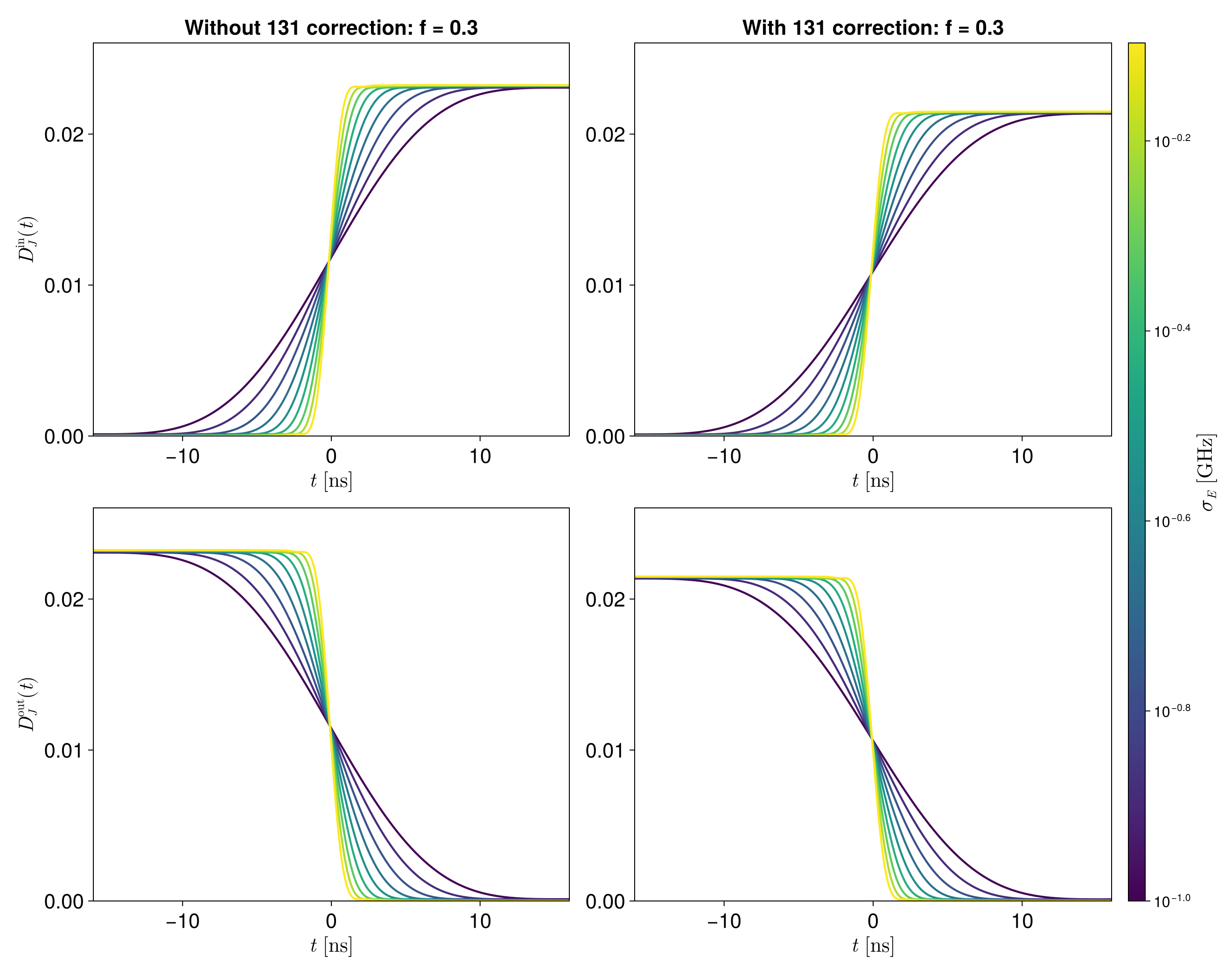}
    \caption{The value of $D_J^{\rm in(out)}(t)$ plotted as a function of time for $f = 0.3$.
    The wave packets have $E_{\rm mid} = 3$GHz chosen to be away from resonances and thresholds.
    The line color corresponds to wave packet width $\sigma_E$ chosen in $[0.1,0.8]$ spaced logarithmically.
    The left two plots show the values without the 131 correction while the right two plots show the values with the 131 correction.
    Other parameters are chosen to be identical to Fig.~\ref{fig:ge-error-ws}.}\label{fig:DJ_time_f_0_3}
\end{figure*}

Note that the second term can be written in the form
\begin{align}
    -\frac1{\sqrt V}\int dE&\,
    \left[2\pi i\sum_b\delta[E-E_{\beta b}(q)]
      \ket{b,\beta}\bra{b,\beta}\right]\label{eq:psi-S-second-term}\\
    &\times g(E)e^{-iEt/\hbar}\mathcal F_\beta^\dagger(\xi_q)
      \mathcal T_{\beta\alpha_i}(E)
      [\mathcal J_{\alpha_i s_i}(E)]_{a_i}.\nonumber
\end{align}
Recall that from Eq.~\eqref{eq:main-Galpha}
\begin{align}
    R_\beta^{(\pm)}(\xi_q;E)
    &=\sum_b\frac{\ket{b,\beta}\bra{b,\beta}}
      {E_{\beta b}(q)-E\mp i0^+}.
\end{align}
Then using the identity
\begin{align}
    \frac1{x\mp i0^+}
    &=\mathcal P\frac1x\pm i\pi\delta(x)
\end{align}
gives that
\begin{align}
    R_\beta^{(+)}(\xi_q;E)&-R_\beta^{(-)}(\xi_q;E)\\
    &=2\pi i\sum_b\delta[E-E_{\beta b}(q)]
      \ket{b,\beta}\bra{b,\beta}.\nonumber
\end{align}
Thus, Eq.~\eqref{eq:psi-S-second-term} takes the form
\begin{align}
    -\frac1{\sqrt V}\int dE&\,g(E)e^{-iEt/\hbar}
    \left[R_\beta^{(+)}(\xi_q;E)-R_\beta^{(-)}(\xi_q;E)\right]\nonumber\\
    &\times \mathcal F_\beta^\dagger(\xi_q)
      \mathcal T_{\beta\alpha_i}(E)
      [\mathcal J_{\alpha_i s_i}(E)]_{a_i}.
\end{align}

\begin{figure*}
    \centering
    \includegraphics[width=\linewidth]{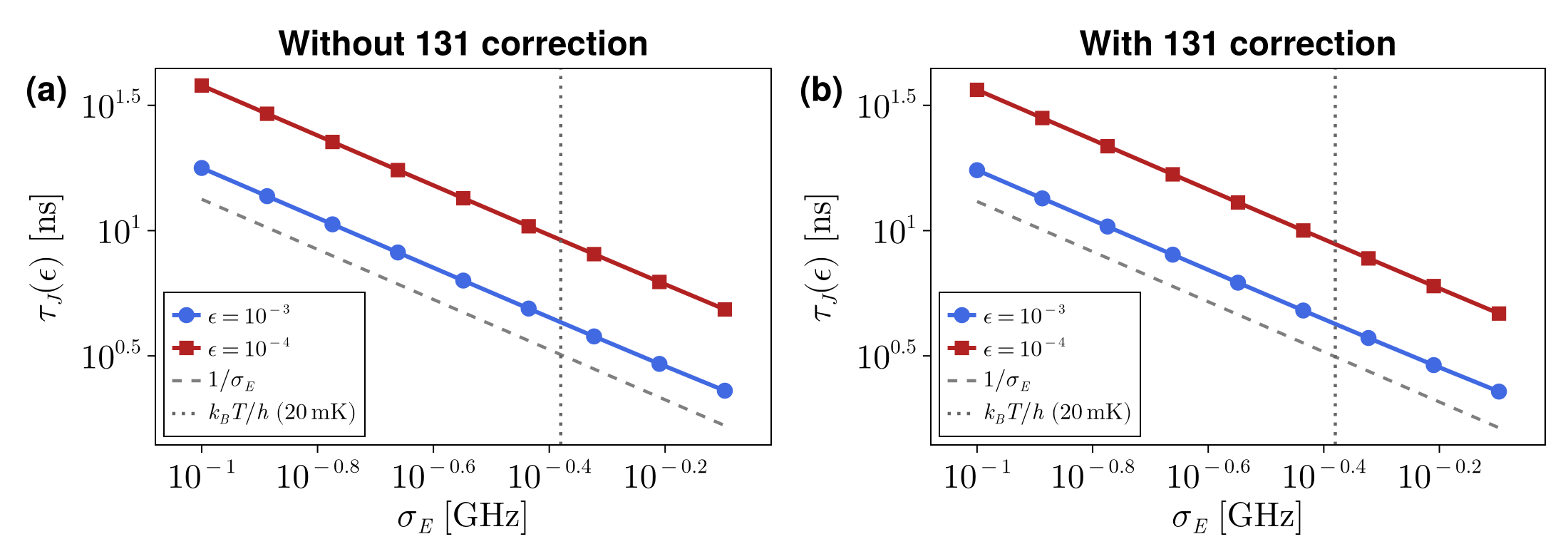}
    \caption{The scattering time $\tau_J(\epsilon)$ plotted as a function of $\sigma_E$ for $f = 0.3$ and $\epsilon = 10^{-3},10^{-4}$.
    The wave packets and other parameters are the same as shown in Fig.~\ref{fig:DJ_time_f_0_3}.
    Both curves are proportional to $1/\sigma_E$ as depicted by the gray dashed line.
    The characteristic thermal energy at $20$mK is also shown. }\label{fig:DJ_time_tau_J}
\end{figure*}

Plugging Eq.~\eqref{eq:DJ-exact-coefficient-energy-integral} and Eq.~\eqref{eq:DJ-asymptotic-coefficient-expanded} into Eq.~\eqref{eq:DJ-residual-definition}, we find that the first term of both expressions (corresponding to the unscattered component of the wavepacket) cancels entirely.
We are then left with
\begin{align}
    \ket{\chi_{\beta,q;i}(t)}
    ={}&-\frac1{\sqrt V}\int dE\,g(E)e^{-iEt/\hbar}
      \Big[R_\beta^{(+)}(\xi_q;E)
      \nonumber\\
    &-\big(R_\beta^{(+)}(\xi_q;E)
                         -R_\beta^{(-)}(\xi_q;E)\big)\Big]
      \nonumber\\
    &\times\mathcal F_\beta^\dagger(\xi_q)
      \mathcal T_{\beta\alpha_i}(E)
      [\mathcal J_{\alpha_i s_i}(E)]_{a_i}\\
    ={}&-\frac1{\sqrt V}\int dE\,g(E)e^{-iEt/\hbar}
      R_\beta^{(-)}(\xi_q;E)
      \nonumber\\
    &\times\mathcal F_\beta^\dagger(\xi_q)
      \mathcal T_{\beta\alpha_i}(E)
      [\mathcal J_{\alpha_i s_i}(E)]_{a_i}.
    \label{eq:DJ-residual-packet-integral}
\end{align}
Plugging this into Eq.~\eqref{eq:rho-difference-chi} along with Eq.~\eqref{eq:DJ-asymptotic-coefficient-expanded} allows us to compute $D^{\rm in}_J(t)$ and $D^{\rm out}_J(t)$.

\begin{figure}
    \centering
    \includegraphics[width=\linewidth]{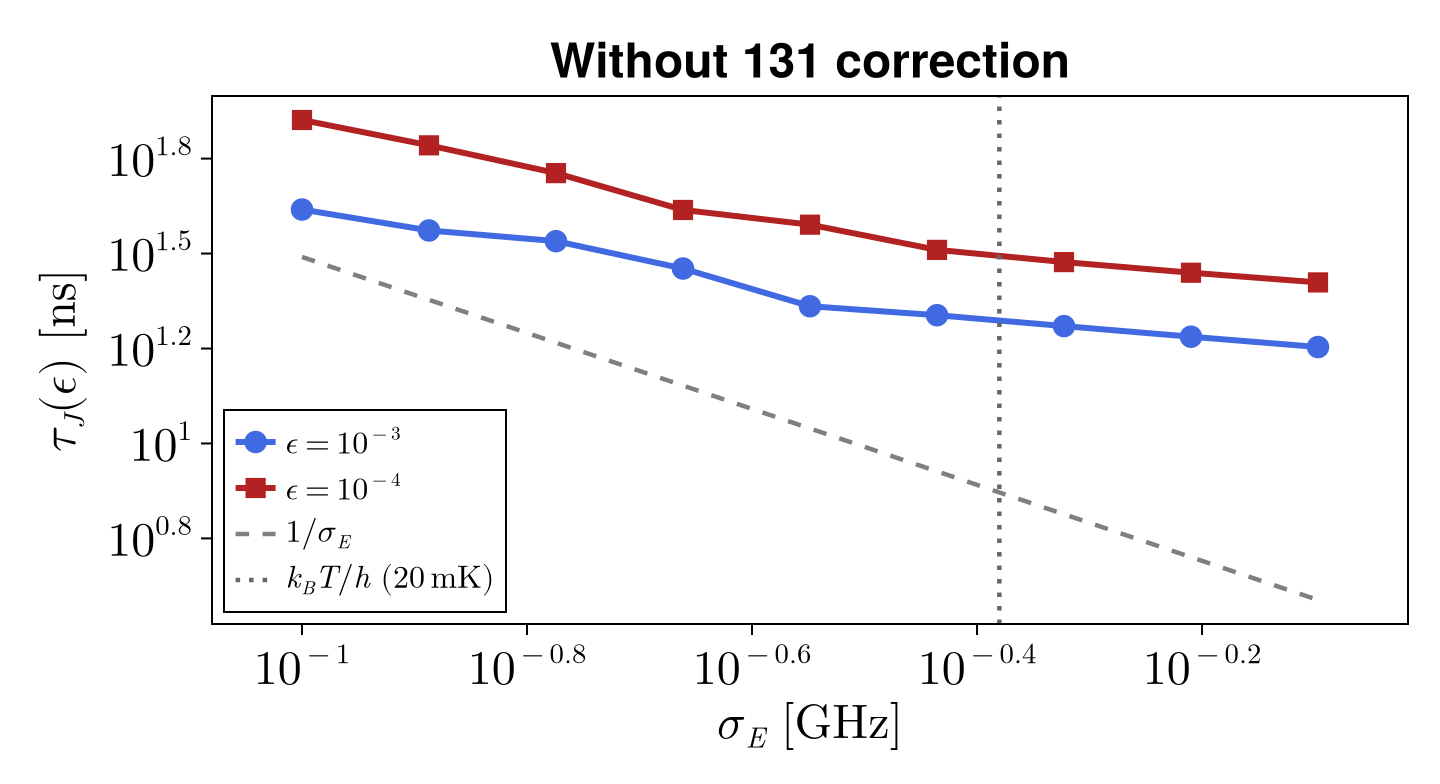}
    \caption{The scattering time $\tau_J(\epsilon)$ as a function of $\sigma_E$ for $f = 0.3$ at resonance.
    The wave packets are centered at the $K_i = 4.565$ resonance and other correspond to the same parameters as in Fig.~\ref{fig:DJ_time_f_0_3}.}\label{fig:DJ_time_tau_J_resonance}
\end{figure}

To numerically evaluate the integral in Eq.~\eqref{eq:DJ-residual-packet-integral} in the transmon eigenstate basis, we project onto each eigenstate:
\begin{align}
    \braket{b,\beta}{\chi_{\beta,q;i}(t)}
    ={}&-\frac1{\sqrt V}\int dE\,
      \frac{g(E)e^{-iEt/\hbar}}
           {E_{\beta b}(q)-E+i0^+}
      \nonumber\\
    &\times\bra{b,\beta}\mathcal F_\beta^\dagger(\xi_q)
      \mathcal T_{\beta\alpha_i}(E)
      [\mathcal J_{\alpha_i s_i}(E)]_{a_i}.
\end{align}
For simplicity take $x=E_{\beta b}(q)$ and define
$F(E)$ to be the full numerator of the integrand.
On an interval $[E_-,E_+]$ chosen to be the support of $g(E)$ with $x$ in its interior,
\begin{align}
    \int_{E_-}^{E_+}dE\,\frac{F(E)}{x-E+i0^+}
    ={}&\int_{E_-}^{E_+}dE\,\frac{F(E)-F(x)}{x-E}\label{eq:DJ-chi-PV-subtraction}
     \\
    &+F(x)\ln\left|\frac{x-E_-}{E_+-x}\right|
      -i\pi F(x). \nonumber
\end{align}
For differentiable $F$, the remaining integrand has the finite limit $-F'(x)$ at $E=x$ and can thus be evaluated by a standard quadrature.
On the other hand, if $x$ is outside the integration interval, there is no pole or delta contribution and ordinary quadrature suffices.

\subsubsection{Numerics}

To reduce simulation time, we project the wave-functions and density matrices on to the lowest $12$ transmon states (which themselves are computed using the same method as described in Sec.~\ref{sec:numerics-S-111}).
Each density matrix is thus a $12\times 12$ complex matrix.
We find this provides good convergence.
To evaluate the $E$ integrals in Eq.~\eqref{eq:DJ-chi-PV-subtraction}, we make use of a uniform midpoint rule with $640$ points over $[E_-,E_+]$.

To evaluate the sum over $q$ in Eqs.~\eqref{eq:DJ-rho-exact}, \eqref{eq:DJ-rho-asymptotic}, and \eqref{eq:rho-difference-chi} we first convert to the continuum representation by $\sum_q \rightarrow V\nu\int d\xi$.
These integrals can be written to run only over the interval $[0,\infty)$ by using two terms -- one for each sign of $\xi_q$.
To evaluate this integral, we divide it into panels of width $(E_+ - E_-)/4$ which we additionally split at each transmon threshold for the $12$ lowest transmon states that we keep.
The final panel runs from edge of the largest transmon threshold at $\xi_{\rm edge}$ to $\infty$.
Each of the finite width panels is then evaluated using a $22$ point Gauss-Legendre rule.
The last panel is evaluated using a $44$ point Gauss-Legendre rule which is mapped from $u\in[-1,1]$ to $\xi \in [\xi_{\rm edge}, \infty)$ by the transform
\begin{align}
    \xi = \xi_{\rm edge} + \xi_{\rm edge}\frac{1+u}{1-u}.
\end{align}

\begin{figure*}
    \centering
    \includegraphics[width=\linewidth]{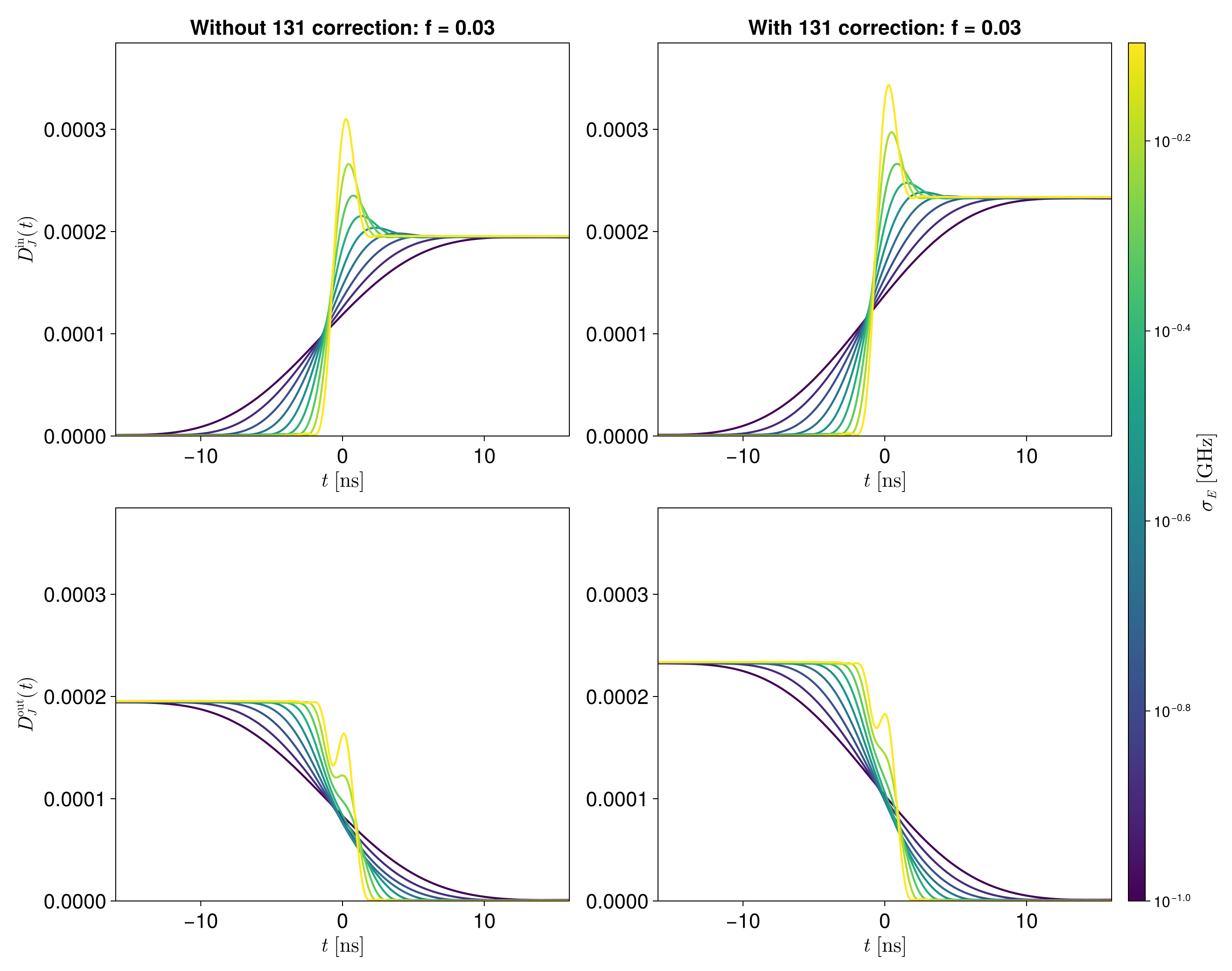}
    \caption{The value of $D_J^{\rm in(out)}(t)$ plotted as a function of time for $f = 0.03$.
    The wave packets shown are identical to those in Fig.~\ref{fig:DJ_time_f_0_3}.
    Unlike in Fig.~\ref{fig:DJ_time_f_0_3}, the curves do not smoothly interpolate between the two asymptotic values, and the maximum value of $D_J$ can even differ from the asymptotic values.}\label{fig:DJ_time_f_0_03}
\end{figure*}

\begin{figure*}
    \centering
    \includegraphics[width=\linewidth]{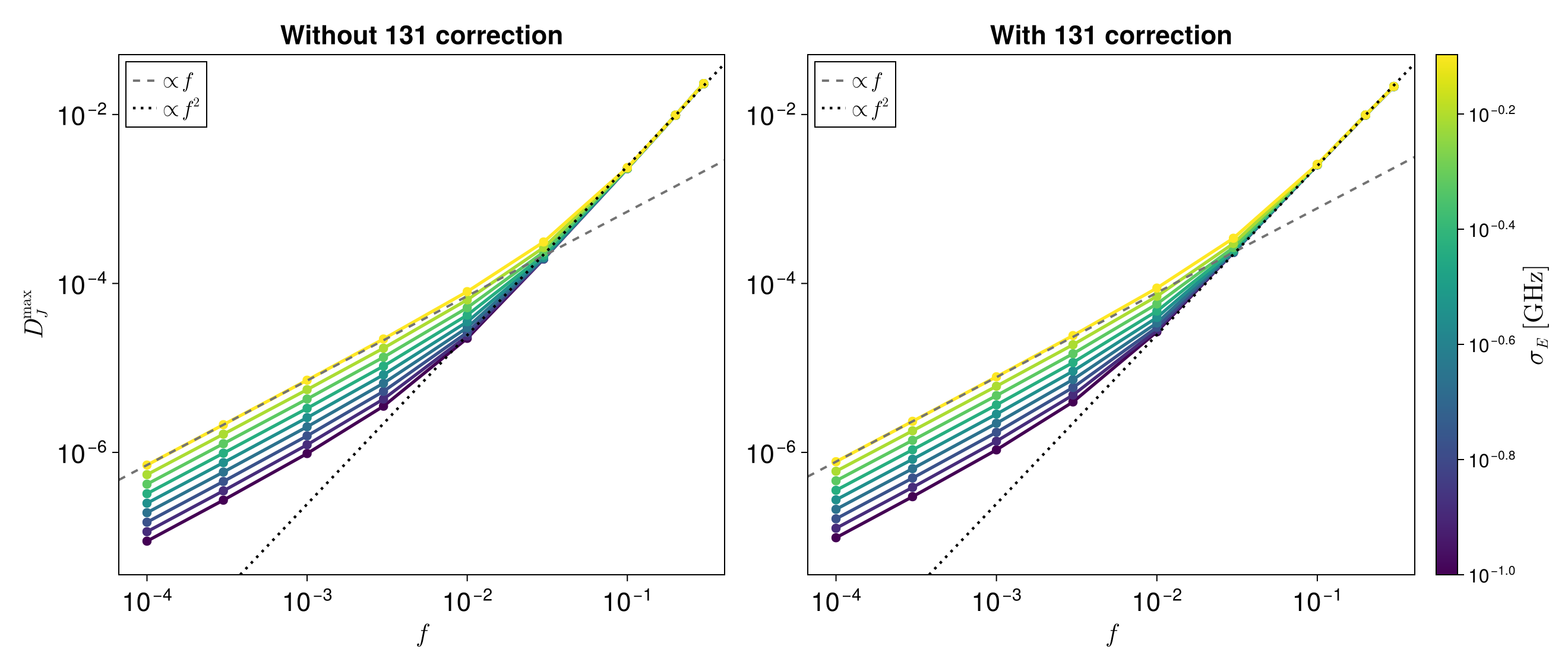}
    \caption{The value of $D_J^{\rm max}$ plotted as a function of $f$.
    The wave packets and other parameters considered are identical to in Figs.~\ref{fig:DJ_time_f_0_3} and \ref{fig:DJ_time_f_0_03}.
    We find a cross over between a $O(f^2)$ regime and $O(f)$ regime (shown by the dotted and dashed fitted lines).
    The cross over point between these two regimes increases roughly linearly with increasing $\sigma_E$.}\label{fig:DJ_max}
\end{figure*}

\subsubsection{Results}\label{subsec:scattering-time}

Using the quantities $D_J^{\rm in}(t)$, $D_J^{\rm out}(t)$ and $\tau_J(\epsilon)$ defined in Eqs.~\eqref{eq:DJ-in-def}, \eqref{eq:DJ-out-def}, and \eqref{eq:tau_J_def}, we now analyze the scattering profile of quasiparticles in our model.
As in Fig.~\ref{fig:ge-error-ws}, we initialize the transmon to the $\ket{1,R}$ state, and consider an incoming electron-like wave packet.
(We note that a hole-like wave-packet will give identical scattering.)
As the wave packet energy envelope, we choose a bump function given by
\begin{align}
    g(E)
    &=
    \mathcal N
        \exp\left[
            -\left(1-\left(\frac{2(E-E_{\rm mid})}{\sigma_E}\right)^2
            \right)^{-1}
        \right],
\end{align}
which has support over $[E_{\rm mid} - \sigma_E/2, E_{\rm mid} + \sigma_E/2]$ and is taken to be zero outside that interval.
Here $E_{\rm mid}=(E_++E_-)/2$ is the central energy of the wave packet and $\sigma_E=E_+-E_-$ is the energy with of the wave packet.
The normalization $\mathcal{N}$ is chosen so that $\int dE\,|g(E)|^2=1$.
This function is chosen as all of its derivatives vanish smoothly at $|E| = E_\pm$ -- giving a finite support over energy while simultaneously not leading to sharp behavior in the time domain.

In Fig.~\ref{fig:DJ_time_f_0_3} we plot the values of $D_J^{\rm in(out)}(t)$ for $f = 0.3$ with $E_{\rm mid}$ chosen to correspond to the quasiparticle kinetic energy $K_i = 3$GHz.
This energy is chosen to be away from resonances and other thresholds thus giving a representative picture of ``standard" scattering.
We consider nine different values of $\sigma_E$ in the interval $[0.1, 0.8]$ GHz spaced logarithmically.
These energies are chosen to align with the characteristic thermal energy scale at $20$mK of $E^{\rm thermal} \sim 0.417$ GHz.
We find that for this larger channel strength, $D_J^{\rm in(out)}(t)$ smoothly interpolates between its two asymptotic values in each case.
Smaller values of $\sigma_E$ take longer to interpolate between these values while larger values of $\sigma_E$ take less time.
This is to be expected as the temporal width of the wave packet is given by $O(1/\sigma_E)$.

In Fig.~\ref{fig:DJ_time_tau_J} we plot the scattering time $\tau_J(\epsilon)$ as a function of $\sigma_E$ for these wave packets and $\epsilon = 10^{-3},10^{-4}$.
We note that the value of $\epsilon$ has a simple interpretation.
In particular, the trace distance between two junction density matrices upper bounds the difference in probability of any subsequent measurement outcome~\cite{nielsen2010quantum}, including quasiparticle-induced decay, provided the subsequent dynamics are identical and the incoming quasiparticle is independently prepared. 
Thus, $D_J<\epsilon$ guarantees that the resulting decay probabilities differ by at most $\epsilon$. 
As a result, using $\epsilon= 10^{-3},10^{-4}$ to define the scattering time scale, implies that many-body effects before or after this time interval are bounded by $10^{-3},10^{-4}$ respectively

As anticipated, we find that indeed $\tau_J(\epsilon)\propto 1/\sigma_E$ indicating that scattering time is primarily set by wave packet width as well as the strength of the coupling between the retained channel and the transmon.
For roughly thermal values of $\sigma_E$, we thus very roughly estimate scatterings times on the order of a few (4-8) nanoseconds for $f = 0.3$ -- with longer scattering times if we choose stricter values of $\epsilon$.
We find that including the 131 correction changes the scattering times very little.
This gives the value used in Sec.~\ref{app:manybody-estimate}.

At resonance points, the scattering times are expected to increase significantly due to the corresponding sharp increase in the Wigner-Smith delay.
To see this, in Fig.~\ref{fig:DJ_time_tau_J_resonance} we plot $\tau_J$ for the same wave packet widths and parameters and value of $f$ as in Fig.~\ref{fig:DJ_time_tau_J} but centered at the $K_i =4.565$ resonance.
Unlike Fig.~\ref{fig:DJ_time_tau_J}, we find that $\tau_J(\epsilon)$ quickly diverges from $O(1/\sigma_E)$ as $\sigma_E$ is increased indicating that the scattering time is dominated by interaction with the junction rather than simply being determined by the temporal wave packet width.
At thermal $\sigma_E$, we also find significantly larger $\tau_J(\epsilon)$ on the order of 20-30ns rather than 4-8ns.
Nonetheless, we note that for thermal incoming distributions of quasiparticles, quasiparticle poisoning is dominated by non-resonance processes, so these extreme resonance times correspond to only very rare events.

We now turn to how channel strength effects scattering profile.
In Fig.~\ref{fig:DJ_time_f_0_03}, we plot $D_J^{\rm in(out)}(t)$ as a function of time for $f = 0.03$ and the same wave packets and parameters as Fig.~\ref{fig:DJ_time_f_0_3}.
As expected, the degree to which these wave packets perturb the transmon density matrices is significantly smaller than for $f = 0.3$.
Intriguingly, however, at this smaller value of $f$, the values of $D_J^{\rm in(out)}$ no longer cleanly interpolate between their asymptotic values and instead show a distinct spike at times near $t = 0$.
Indeed, the maximum perturbation to the initial/final density matrix no longer necessarily occurs at asymptotic times.

To better understand the absolute degree to which an incoming quasiparticle can perturb the junction as a function of $f$, we define
\begin{align}
    D_J^{\rm max} = \max_t\left(\max(D_J^{\rm in}(t),D_J^{\rm out}(t))\right)
\end{align}
as the maximum deviation from either the initial or final density matrix.
In Fig.~\ref{fig:DJ_max} we plot $D_J^{\rm max}$ as a function of $f$ for the same wave packets as shown in Figs.~\ref{fig:DJ_time_f_0_3} and \ref{fig:DJ_time_f_0_03}.

We observe a crossover from $D_J^{\rm max}\propto f^2$ at larger channel strengths to $D_J^{\rm max}\propto f$ for sufficiently small $f$.
The quadratic scaling reflects completed same-electrode scattering processes, which require two tunneling events and therefore have probabilities proportional to $O(f^2)$.
In contrast, the linear scaling arises from transient virtual configurations involving a single tunneling event, whose probabilities scale as $O(f)$.
While due to the presence of gap engineering, these single tunneling processes are asymptotically forbidden, for small values of $f$, they nonetheless still provide the dominant perturbation the the transmon density matrix during scattering.
These transient contributions depend on the instantaneous intensity of the incoming wave packet, which increases roughly as $O(\sigma_E)$.
As a result, broader wave packets exhibit larger perturbations in the linear regime, shifting the crossover to larger $f$ as we see in Fig.~\ref{fig:DJ_max}.
As before, we find that including the 131 correction has a negligible effect on these results.

\section{Locations of resonance poles}\label{app:resonance_poles}

In this section we discuss how the resonances considered in the main text correspond to resonance poles of the dressed Lippmann-Schwinger resolvent via Eq.~\eqref{eq:main-S-dressed-source}.
These poles live in the lower-half complex plane, corresponding to metastable states localized near the junction.
For the theory discussed in Sec.~\ref{app:S_mat_111}, the dressed, retarded resolvent Eq.~\eqref{eq:main-A-def} is given by
\begin{align}
    (\mathbf{1} - \mathcal{K}^{(+)}(E))^{-1}
\end{align}
while for the theory including the 131 correction discussed in Sec.~\ref{app:S_mat_131}, the dressed resolvent is
\begin{align}
    (\mathbf{1} - \widetilde{\mathcal{R}}^{(+)}(E)\widetilde{\mathcal{W}})^{-1}.
\end{align}
We discuss each in turn.

\subsection{Theory without 131 correction}

Resonance poles for the standard theory occur at complex energies $E$ in the lower half of the plane that satisfy
\begin{align}
    \det[\mathbf{1} - \mathcal{K}^{(+)}(E)]=0\label{eq:111_resonance_pole}.
\end{align}
Using the form of $\mathcal{K}^{(+)}$ given in Eq.~\eqref{eq:main-K-general}, evaluating this determinant numerically is equivalent to evaluating the summed quasiparticle propagator $\mathcal{R}^{(+)}_\alpha(E)$. 
This propagator takes the form of a diagonal matrix (see Eq.~\eqref{eq:bd-diagonal-resolvent}) acting on the form-factor space whose diagonal entries are
\begin{align}
    R_{\beta P}^{(+)}
    &=
    \nu\sum_a\ket{a,\beta}\bra{a,\beta}\int d\xi\,
    \frac{p_\beta(\xi)^2}
    {E_\beta(\xi)-E+\epsilon_a^{(\beta)}- i0^+}\label{eq:Rp_diag_def_again},
    \\
    R_{\beta M}^{(+)}
    &=
    \nu\sum_a\ket{a,\beta}\bra{a,\beta}\int d\xi\,
    \frac{m_\beta(\xi)^2}
    {E_\beta(\xi)-E+\epsilon_a^{(\beta)} - i0^+}\label{eq:Rm_diag_def_again}.
\end{align}
We will evaluate these integrals using the residue method.
To do so we thus first discuss the pole structure in $\xi$ of the integrand (see Fig.~\ref{fig:xi-integral-contour} for a schematic representation).

\begin{figure}
    \centering
    \includegraphics[width=0.9\linewidth]{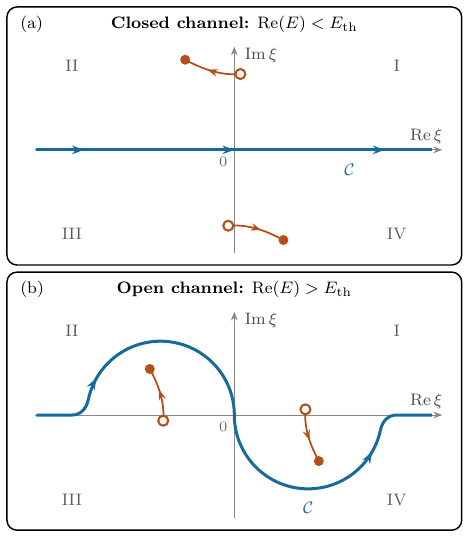}
    \caption{A schematic showing the pole structure of the integrals $r_{\beta a,\pm}(E)$ for (a) when $\Re (E)<E_{\rm th} = \Delta_\beta + \epsilon_a^{(\beta)}$ and the channel is closed and (b) $\Re (E)>E_{\rm th} =\Delta_\beta + \epsilon_a^{(\beta)}$ and the channel is open.
    When $E$ is purely real, there are two $\xi$ poles that lie in quadrants I and III. 
    When $E$ is moved into the lower half of the complex plane, these poles shift to quadrants II and IV.
    When the channel is open, we deform the contour to analytically continue the integral. 
    }\label{fig:xi-integral-contour}
\end{figure}

For a given real energy $E$, each denominator has two poles in the complex $\xi$ plane.
Their locations depend on whether the denominator corresponds to an open or closed channel.
We note that the retarded nature of the resolvent requires it to be analytic when $E$ sits in the upper-half complex plane. However, calculating the poles corresponding to the metastable states requires special care. Namely, the integrals in Eqs.~\eqref{eq:Rp_diag_def_again} and \eqref{eq:Rm_diag_def_again} contains a branch cut on $\Im E=0$, and naively substituting $\Im E<0$ would lead to the \textit{advanced} branch instead of the retarded branch. 
To stay in the retarded branch, we therefore need to deform the integration contour over $\xi$ in Eqs.~\eqref{eq:Rp_diag_def_again}and \eqref{eq:Rm_diag_def_again} as shown in Fig.~\ref{fig:xi-integral-contour}, also see more detailed discussions below.

If $E < \Delta_\beta + \epsilon_a^{(\beta)}$, then solving
\begin{align}
    \frac{\xi^2}{2\Delta_\beta} = E + i0^{+} - \Delta_\beta - \epsilon_a^{(\beta)}\label{eq:xi_pole_equation}
\end{align} thus gives that both poles for $\xi$ lie slightly off the imaginary axis in quadrants I and III.
The integration contour runs along the real axis between these two poles

Let us now consider complex $E$ in the lower half of the plane, with $\Re(E) <  \Delta_\beta + \epsilon_a^{(\beta)}$.
Continuously decreasing $\Im(E)$ away from $0$ moves the $\xi$-poles into quadrants II and IV.
However, the poles do not cross the real axis, so the original integration contour can be retained when analytically continuing the dressed resolvent.

On the other hand, let us consider an open channel at real energy $E$ satisfying $E \ge \Delta_\beta + \epsilon_a^{(\beta)}$.
This also gives rise to two poles that live slightly off the real axis again in quadrants I and III with the integration contour running between them.
However, as we then decrease $\Im(E)$ away from $0$, both poles cross the real axis to move to quadrants II and IV.
To analytically continue the retarded prescription, we thus must deform the integration contour to continue running below the pole on the right half of the plane and above the pole on the left half of the plane. 

Putting these two cases together thus gives us the appropriate contours to use when evaluating each term in Eqs.~\eqref{eq:Rp_diag_def_again} and \eqref{eq:Rm_diag_def_again} at a complex resonance pole in $E$.

With this in mind, define $r_{\beta a,\pm}$ via
\begin{align}
    R_{\beta P}^{(+)}
    &=
    \sum_a\ket{a,\beta}\bra{a,\beta}
    r_{\beta a,+}(E),
    \\
    R_{\beta M}^{(+)}
    &=
    \sum_a\ket{a,\beta}\bra{a,\beta}
    r_{\beta a,-}(E).
\end{align}
For simplicity, let us define
\begin{align}
    z_{\beta a}(E)
    &=
    \frac{\Delta_\beta+\epsilon_a^{(\beta)}-E}
    {\Delta_\beta}.
    \label{eq:poles-z}
\end{align}
Integrating along the undeformed contour (real axis) and setting $x=\xi/\Delta_\beta$ gives
\begin{align}
    r_{\beta a,\pm}(E)
    &=
    \frac{\nu}{2}
    \int_{-\infty}^{\infty}dx\,
    \frac{1\pm(1+x^2)^{-1/2}}
    {z_{\beta a}+x^2/2}
    \nonumber\\
    &=
    \frac{\nu}{w_{\beta a}}
    \left[
        \pi\pm
        \frac{2\arccos(w_{\beta a})}
        {\sqrt{1-2z_{\beta a}}}
    \right],
    \label{eq:poles-R-direct}
\end{align}
where $w_{\beta a}=\sqrt{2z_{\beta a}}$.
The square roots and inverse cosine are taken on their principal branches, with the ratio at $z_{\beta a}=1/2$ defined by continuity.

For a closed channel, the integration contour remains unchanged as $E$ is continued into the lower half of the complex plane, and Eq.~\eqref{eq:poles-R-direct} already gives the required continuation.
For an open channel, however, the contour deformation described above corresponds to continuing into the adjacent Riemann sheet, resulting in evaluating $w_{\beta a}$ on the opposite branch of the square root.

We can thus express the analytically continued propagators for both open and closed channels using Eq.~\eqref{eq:poles-R-direct}, with
\begin{align}
    w_{\beta a}(E)
    =
    \begin{cases}
        \sqrt{2z_{\beta a}(E)}, & \text{closed},\\[6pt]
        -i\sqrt{-2z_{\beta a}(E)}, & \text{open},
    \end{cases}
    \label{eq:poles-R-continued}
\end{align}
where both square roots are again taken on their principal branches.
When constructing $\mathcal{R}_\beta^{(+)}$, the functional form for each channel $\ket{a,\beta}$ should be chosen depending on whether that channel is open or closed at energy $\Re(E)$.
This in turn allows us to evaluate the right hand side of Eq.~\eqref{eq:111_resonance_pole} at arbitrary $E$ in the lower half of the complex plane.

\subsection{Theory with 131 correction}

Resonance poles for the theory including the 131 correction occur at complex energies $E$ in the lower half of the plane that satisfy
\begin{align}
    \det[\mathbf{1} - \widetilde{\mathcal{R}}^{(+)}(E)\widetilde{\mathcal{W}}]=0\label{eq:131_resonance_pole}.
\end{align}
The propagator $\widetilde{\mathcal{R}}^{(+)}(E)$ contains the same factors $\mathcal{R}_\beta^{(+)}$ as the standard theory but introduces the additional energy dependent factor $\mathcal{X}_\alpha(E)$.
Thankfully, this factor can be simply addressed.
In particular, it corresponds to simultaneously propagation of three quasiparticles.
At the energies of interest, this process is always virtual and thus does not require any contour deformation during analytically continuation, for the same reason as $r_{\beta a,\pm}$ for closed channels.
The only subtlety is that when we evaluate $\mathcal{X}^\dagger$ at complex $E$, it is important to evaluate the complex conjugate of the function first, then plug in $E$, rather than substituting $E$ and taking the complex conjugate of the resulting expression.
With this note, the analytical continuation above is sufficient to compute the theory for energies $E$ in the lower half of the plane in the regime of interest.

\subsection{Results}

\begin{figure}
    \centering
    \includegraphics[width=\linewidth]{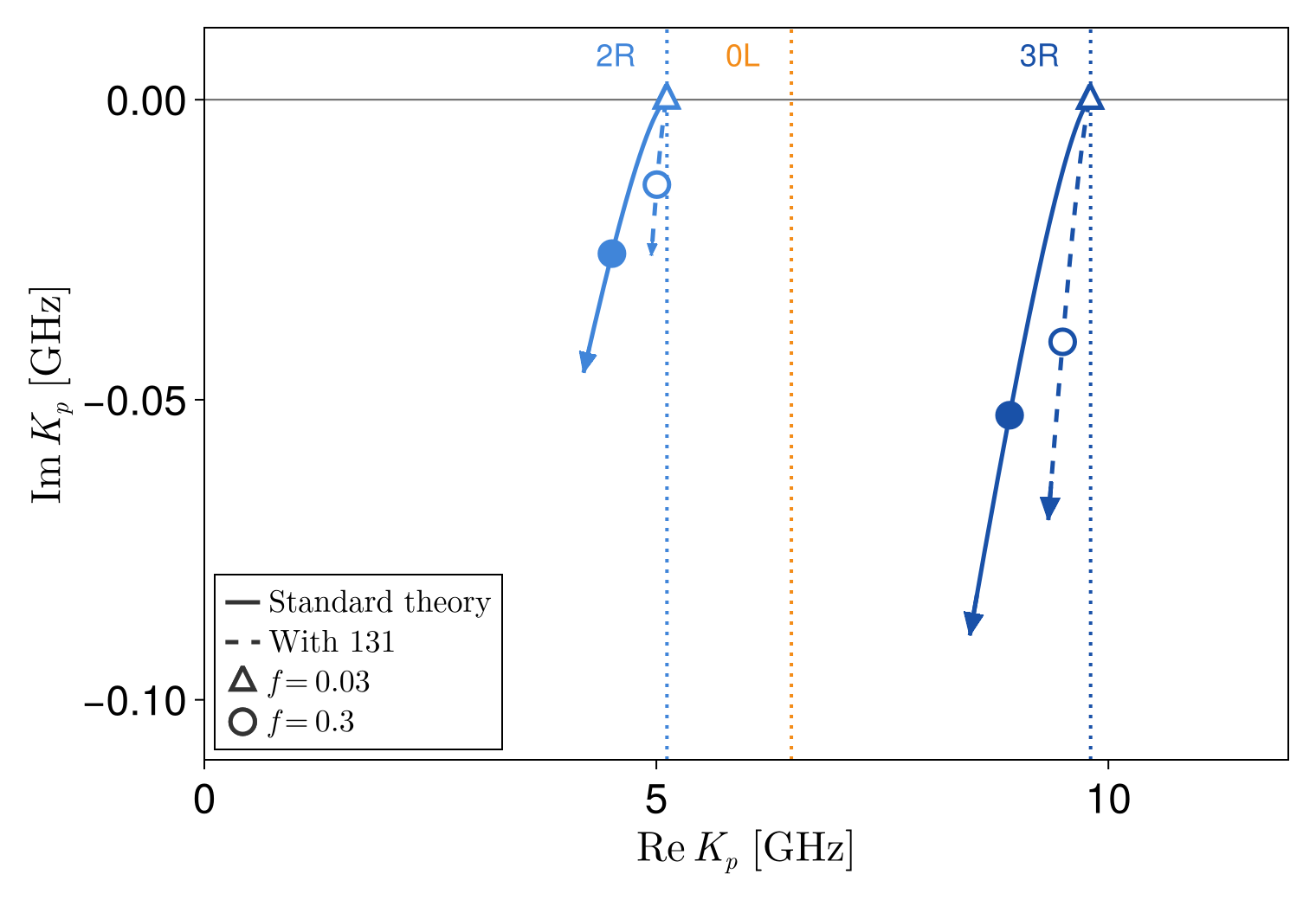}
    \caption{The locations of the lowest two resonance poles for at $f = 0.3$ and the same parameters as in Fig.~\ref{fig:ge-error-ws}.
    The poles for both the standard theory and the theory including the 131 correction are both shown.
    To allow for direct comparison with Fig.~\ref{fig:ge-error-ws} in the main text, $\Re(K_p)$ is plotted relative to the energy of the $\ket{1,R}$ state.
    The arrows show the trajectory that the poles take as we increase the value of $f$ from $0$.
    The locations of the poles at $f = 0.03$ and $f = 0.3$ are shown.
    The vertical dashed lines show the threshold energies where the corresponding channel becomes energetically open.
    }\label{fig:Gamow-poles}
\end{figure}

To compute the location of the poles, we solve Eq.~\eqref{eq:111_resonance_pole} and Eq.~\eqref{eq:131_resonance_pole} using Newton's method with a tolerance of on pole location of $10^{-8}$ and the analytical continuation given in Eq.~\eqref{eq:poles-R-continued}.

In Fig.~\ref{fig:Gamow-poles}, we plot the resulting locations of the lowest two resonance poles for $f = 0.3$.
The path the poles trace out as $f$ is increased from $0$ to $0.3$ is also shown.
The solid line corresponds to the standard theory while the dashed line corresponds to the theory with the 131 correction.
The locations of the 2R, 3R, and 0L thresholds are also shown.
We note that the resonance associated with the 0L threshold is extremely short lived and not well resolved by our numerics.
We leave a full treatment of it to future work.

\begin{figure*}
    \centering
    \includegraphics[width=\linewidth]{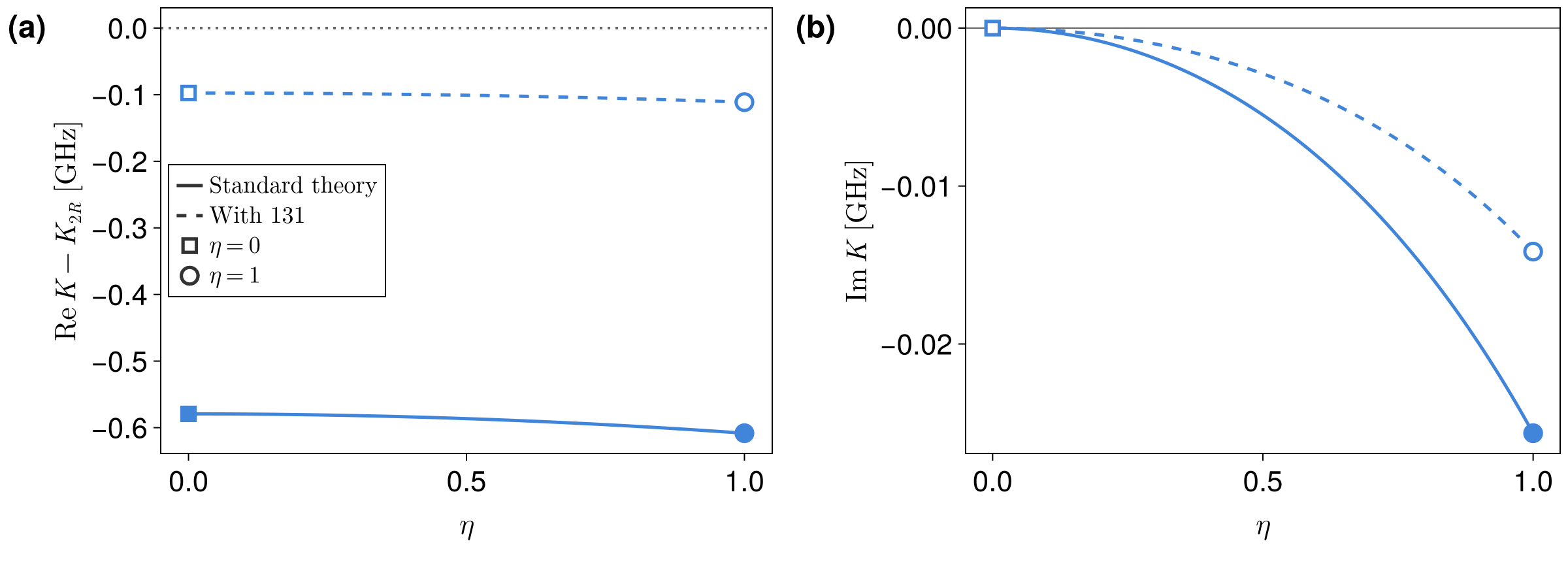}
    \caption{(a)(b) The trajectory of the the pole associated with the $\ket{2,R}$ threshold as a function of $\eta$. 
    At $\eta = 0$ an Andreev bound state forms. 
    As $\eta$ is taken to $1$, the pole moves below the real axis becoming a metastable resonance.
    We take $f = 0.3$ throughout.
    }\label{fig:adiabatic-poles}
\end{figure*}

To connect these resonance poles to bound-state formation, we now implement the adiabatic argument discussed in the main text.
For a given channel threshold (such as that corresponding to $\ket{2,R}$), we disconnect all lower scattering channels, allowing an Andreev bound state to potentially form.
We then track the corresponding pole in the complex energy plane as the scattering processes are continuously restored.

For a given threshold $E_{\rm th}$, define the projectors
\begin{align}
    P_\beta
    &=
    \sum_{b:\,\Delta_\beta+\epsilon_b^{(\beta)}<E_{\rm th}}
    \ket{b,\beta}\bra{b,\beta},
    \\
    Q_\beta&=\mathbf{1}-P_\beta,
    \label{eq:bound-state-channel-projectors}
\end{align}
where $P_\beta$ projects onto scattering channels with energy below $E_{\rm th}$ and $Q_\beta$ projects onto the remaining channels.
We define the modified scattering vertex by
\begin{align}
    W_{\beta\alpha}^{(\eta)}
    =
    (Q_\beta+\eta P_\beta)
    W_{\beta\alpha}
    (Q_\alpha+\eta P_\alpha),
    \label{eq:adiabatic-scattering-vertex}
\end{align}
for $\eta\in[0,1]$.
At $\eta=0$, all scattering processes involving the lower-energy channels are removed, while at $\eta=1$ the original interaction is recovered.
Scattering between the remaining channels is unchanged throughout.

Using Eq~\eqref{eq:bd-W-factorization}, this modification can be implemented entirely via a modification to the form factors by
\begin{align}
    \mathcal F_\beta^{(\eta)}(\xi)
    &=
    \mathcal F_\beta(\xi)(Q_\beta+\eta P_\beta),
\end{align}
leaving the vertex $\mathcal W_{\beta\alpha}$ unchanged.
As $P_\beta$ and $Q_\beta$ commute with $R_\beta^{(+)}(\xi;E)$, the modified integrated propagator takes the simple form
\begin{align}
    \mathcal R_\beta^{(+,\eta)}(E)
    &=
    \mathcal R_{\beta,Q}^{(+)}(E)
    +\eta^2\mathcal R_{\beta,P}^{(+)}(E),
    \label{eq:adiabatic-modified-R}
\end{align}
where we have defined projected propagators
\begin{align}
    \mathcal R_{\beta,D}^{(+)}(E)
    &=
    \nu\int d\xi\,
    \mathcal F_\beta(\xi)
    D_\beta R_\beta^{(+)}(\xi;E)D_\beta
    \mathcal F_\beta^\dagger(\xi),
    \label{eq:adiabatic-projected-R}
\end{align}
for $D\in\{P,Q\}$.
An identical construction can be performed for the theory including the 131 term via 
\begin{align}
    \widetilde{\mathcal F}_\beta^{(\eta)}(\xi)
    &=
    \widetilde{\mathcal F}_\beta(\xi)(Q_\beta+\eta P_\beta).
\end{align}
Note that in our construction, the virtual three-quasiparticle processes entering $\mathcal X_\beta$ remain independent of $\eta$. 

In Fig.~\ref{fig:adiabatic-poles}(a)(b), we plot the trajectory of the poles corresponding the $\ket{2,R}$ threshold as a function of $\eta$, found by solving Eqs.~\eqref{eq:111_resonance_pole} and \eqref{eq:131_resonance_pole} using the modified propagators in Eq.~\eqref{eq:adiabatic-modified-R}.
We fix $f = 0.3$ here and below.
As anticipated, at $\eta=0$, the system supports an Andreev bound state below this threshold for both theories (with and without the 131 term).
The 131 term has a repulsive effect on the tunneling (stemming from Pauli blocking) resulting in a munch more weakly bound state once we include the 131 correction.
As $\eta$ is increased to $1$ and the full vertex is restored, the poles develop an increasingly large imaginary component as the bound state can decay to the previously disconnected lower energy states. 
In this way the resonances we discuss in the main text can be continuously connected to Andreev bound states.

\begin{figure*}
    \centering
    \includegraphics[width=\linewidth]{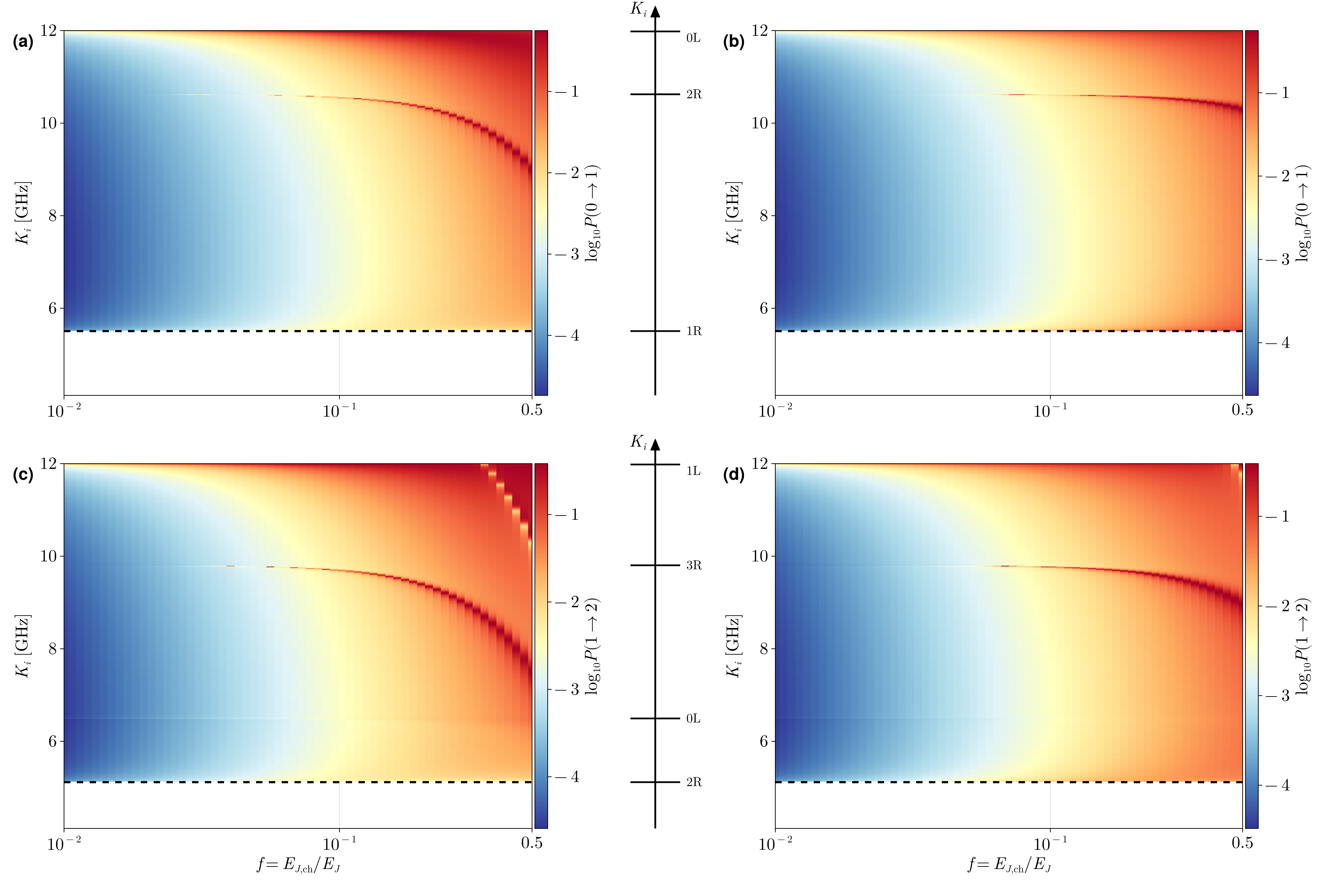}
    \caption{(a)(b) Error probability from $\ket{0}\rightarrow \ket{1}$ plotted as a function of channel strength and above-gap energy for the standard theory and theory including the 131 correction respectively.
    (c)(d) Error probability from $\ket{1}\rightarrow \ket{2}$ for both theories.
    In both cases, the same parameters are used as in Fig.~\ref{fig:ge-error-ws}.
    Note that both of these processes do not occur for arbitrarily low $K_i$.
    Their respective $K_i$ thresholds are shown by the black dashed lines.
    For (a)(b), $K_i$ is defined for the transmon starting in the state $\ket{0,R}$, while for (c)(d), $K_i$ is defined for the transmon starting in the state $\ket{1,R}$.
    The resonances observed in these plots correspond to the same set of resonance poles as the $1\rightarrow0$ process discussed in the main text.}\label{fig:other_errors}
\end{figure*}

\section{Quasiparticle induced $0\rightarrow 1$ and $1\rightarrow 2$ errors}\label{app:other-decays}

In the main text we discussed the dominant quasiparticle induced relaxation error $\ket{1}\rightarrow\ket{0}$.
Of course, quasiparticle can induce other types as well.
Here we analyze $\ket{0}\rightarrow \ket{1}$ and $\ket{1}\rightarrow \ket{2}$ errors in the same way as in Fig.~\ref{fig:ge-error-ws}.
In both cases, we only consider the case where the initial quasiparticle is on the right lower-gap side of the junction.
We also note that, unlike the $\ket{1}\rightarrow\ket{0}$ error, both of these processes cannot occur for arbitrarily low $K_i$.
As a result, they are expected to be strongly subdominant, particularly at low temperatures.

In Fig.~\ref{fig:other_errors}(a)(b) we plot $P_{0\rightarrow 1}(K_i)$ as a function of $f$ for the standard theory and theory including 131 corrections respectively and the same parameters as in Fig.~\ref{fig:ge-error-ws}.
It is worth noting that for all values of $K_i$ plotted, the transmission channel is closed, and only reflection processes are energetically open.
Furthermore, unlike the $1\rightarrow 0$ process, the channel itself is only open for $K_i\ge \epsilon_1^{(R)} -\epsilon_0^{(R)}$.
A similar set of resonances can be observed as in Fig.~\ref{fig:ge-error-ws}.
Notably, while the same resonance poles give rise to the resonances as in the main text, they appear to occur at different values of $K_i$.
This is to be anticipated, as the locations of poles themselves depends on the total energy $E$ of the initial state, not the excess quasiparticle energy $K_i$.
As the $\ket{0}\rightarrow \ket{1}$ process necessarily requires starting in the state $\ket{0,R}$ rather than $\ket{1,R}$ as in Fig.~\ref{fig:ge-error-ws}, the excess quasiparticle energies in Fig.~\ref{fig:other_errors}(a)(b) are effectively shifted up by $\epsilon_1^{(R)} - \epsilon_0^{(R)} = 5.506$GHz.
After taking this shift into account the features in Fig.~\ref{fig:other_errors}(a)(b) and Figs.~\ref{fig:ge-error-ws}, \ref{fig:ge-error-ws-131} line up exactly as expected.

In Fig~\ref{fig:other_errors}(c)(d) we plot $P_{1\rightarrow 2}(K_i)$ as a function of $f$ for the same theories and same parameters as before.
Similar to the $\ket{0}\rightarrow\ket{1}$ process, for the values of $K_i$ plotted, only reflection processes are energetically open.
As the initial junction state for this process is also $\ket{1,R}$, the features here occur at identical $K_i$ to the features in Figs.~\ref{fig:ge-error-ws} and \ref{fig:ge-error-ws-131}, though the channel is also only energetically open for $K_i\ge \epsilon_2^{(R)} -\epsilon_1^{(R)}$.

\section{Born approximation}
\label{app:born-approximation}

Standard theories of quasiparticle-induced relaxation treat the single-quasiparticle tunneling Hamiltonian perturbatively and compute transition rates to leading, non-vanishing order using Fermi's golden rule~\cite{catelani2011relaxationfrequency,catelani2012decoherence}.
To compare such a theory to the full S-matrix treatment, we now describe a Born (first order in hopping) approximation to our theory.
We additionally use this approximation in Figs.~\ref{fig:ge-thermal} and \ref{fig:ge-thermal-131} to treat the weak channels.

To leading order in $t_0$ we have that
\begin{align}
\mathcal T_{\bar\alpha\alpha}(E)
=
-\mathcal{W}_{\bar\alpha\alpha}
+O(t_0^3),\ \mathcal T_{\alpha\alpha}(E) = O(t_0^2).
\label{eq:born-T-matrix}
\end{align}
Thus, the Born approximation is equivalent to taking
\begin{align}
\mathsf T_{\bar\alpha s_f ;\alpha s_i}^{\rm B}(E)
=
-
\mathcal{J}^\dagger_{\bar\alpha s_f}(E)
\mathcal{W}_{\bar\alpha\alpha}
\mathcal{J}_{\alpha s_i}(E),
\label{eq:born-T-cross}
\end{align}
while leaving $\mathsf T_{\alpha\alpha}^{\rm B}(E)=0$.
Notably, such a leading order treatment does not allow does not describe nontrivial inelastic reflection, and cannot give rise to Andreev bound states or other poles.
We also note that as the 131 term discussed above is second order in $t_0$, the Born approximation theory is independent of the inclusion of this correction.

Recall that we have defined $\xi_{\alpha a}(E)$ to denote the positive root of
\begin{align}
    E_\alpha(\xi_{\alpha a})+\epsilon_a^{(\alpha)}=E
\end{align}
and that for a given open channel, there are two possible roots $s\xi_{\alpha a}$, with $s=\pm1$.
As $\rho_{\alpha a}(E)$ includes both roots in its definition, the Born transition amplitude between specified incoming and outgoing roots is thus
\begin{align}
    &[\mathsf T_{\bar\alpha s_f; \alpha s_i}^{\rm B}(E)]_{ba}
    \\
    &=
    -\frac{\sqrt{\rho_{\bar\alpha b}(E)
    \rho_{\alpha a}(E)}}{2}
    \bra{b,\bar\alpha}
    W_{\bar\alpha\alpha}
    (s_f\xi_{\bar\alpha b},s_i\xi_{\alpha a})
    \ket{a,\alpha}.\nonumber
\end{align}
The corresponding root-resolved transition probability thus takes the form
\begin{align}
    P_{a\alpha s_i\rightarrow b\bar\alpha s_f}^{\rm B}(E)
    =
    4\pi^2
    \left|
    [\mathsf T_{\bar\alpha s_f; \alpha s_i}^{\rm B}(E)]_{ba}
    \right|^2.
\end{align}

For the $\ket{1,R}\rightarrow\ket{0,L}$ relaxation
process considered in the main text, the Born
probability for an incoming $\xi$ sign $s_i$ is
\begin{align}
P_{{\rm B},\mathrm{ch}}^{(s_i)}(E)
={}&\pi^2\rho_{L0}(E)\rho_{R1}(E)
\nonumber\\
&\times\sum_{s_f=\pm1}
\left|
\bra{0,L}
W_{LR}(s_f\xi_{L0},s_i\xi_{R1})
\ket{1,R}
\right|^2
\nonumber\\
&\times\Theta(K_i-K_{\rm B}),
\label{eq:born-relaxation-channel}
\end{align}
where $K_{\rm B}$ is the cross-gap threshold defined in Eq.~\eqref{eq:ge-Born-threshold}.
Note that as in the main text we sum over both outgoing on-shell quasiparticle momenta and as a result $P_{{\rm B},\mathrm{ch}}^{(s_i)} = P_{{\rm B},\mathrm{ch}}$ is independent of $s_i$.
Equation~\eqref{eq:born-relaxation-channel} is equivalent to the leading-order free-quasiparticle relaxation theory of Ref.~\cite{catelani2014parity}.

Note that for a junction composed entirely of extremely weak microscopic channels, the Born probabilities add incoherently across channels.
With this in mind, we define the channel-summed Born weight used in the main text as
\begin{align}
P_{\rm B}^{\rm tot}(E)
\equiv
\sum_{\rm ch} P_{\rm B,ch}(E)
\label{eq:born-Ptot-def}
\end{align}
where the sum runs over all microscopic channels of a junction whose total Josephson energy is $E_J$.
As a result, $P_{\rm B}^{\rm tot}(E)\propto E_J$.

In the main text, we consider a simple model where a fraction
$f=E_{J,\mathrm{ch}}/E_J$ of the total Josephson coupling is assigned to a comparatively strong channel which is treated nonperturbatively, while the remaining channels are assumed to be extremely weak and accurately modeled by the Born approximation.
Due to the linearity of Eq.~\eqref{eq:born-Ptot-def}, the total contribution of the weak channels is thus $(1-f)P_{\rm B}^{\rm tot}(E)$ which in turn gives Eq.~\eqref{eq:ge-full-thermal-rate} in the main text.

It is worth emphasizing that Eq.~\eqref{eq:born-T-cross} defines a perturbative transition amplitude rather than a full scattering process.
As a result, for the larger channel strengths we consider, the first order perturbation theory result is insufficient to allow for probability conservation to high accuracy.
The full scattering theory is thus required to give sensible results.
With this in mind, we only employ the Born approximation theory when discussing the effects of strongly perturbative channels where $O(t_0^2)$ deviations from exact unitarity are negligible.

\subsection{Numerics}

We make use of the above Born approximation decay rate when computing the effects of the many small conduction channels of the junction.
This is used in particular in Fig.~\ref{fig:ge-thermal} and Fig.~\ref{fig:ge-thermal-131}.
In both cases the values in the Born approximation are computed using the same transmon basis as described in Section~\ref{sec:numerics-S-111}.

To compute the thermal distribution in those plots given by Eq.~\eqref{eq:ge-full-thermal-rate}, we compute the probabilities for incoming $K_i$ over a uniform in $\sqrt{K_i}$ grid.
This grid is chosen to more cleanly resolve the square root divergence in the density of states.
The grid contains $2500$ points and ranges over the interval $K_i\in[10^{-8}, K_i^\ast]$GHz for $K_i^\ast = \max(14,\ \delta\Delta-(\epsilon_1^{(R)}-\epsilon_0^{(L)})+12)$GHz.

\begin{table*}[t]
\centering
\begin{ruledtabular}
\begin{tabular}{lcccc}
Reference / device
& Assumed series inductance
& $|E_J^{(2)}/E_J^{(1)}|$
& Inferred $T_{\max}$
& Inferred $f_{\max}$ \\
\hline

\multirow{2}{*}{Willsch et al. (KIT-CD3)}
& Negligible
& \multirow{2}{*}{$0.024$}
& $\gtrsim 0.298$
& $\gtrsim0.28$ \\

& Fitted
&
& $\gtrsim 0.096$
& $\gtrsim0.085$ \\

\hline

Kim et al. (Chip A)
& Fitted
& $<0.001$ (intrinsic)
& N/A
& $\lesssim 0.026$--$0.044$ \\

\end{tabular}
\end{ruledtabular}
\caption{Channel strengths inferred from
Refs.~\cite{willsch2024josephsonharmonics,kim2025seriesinductance}.
For the Willsch et al. device, we consider both negligible and fitted series inductance.}
\label{table:infered-f}
\end{table*}

\section{Experimental channel strengths}
\label{app:channel-fraction-estimate}

In this section we review the results of Ref.~\cite{willsch2024josephsonharmonics} and Ref~\cite{kim2025seriesinductance} and estimate the fraction of the total Josephson energy carried by their most transparent microscopic channels.

Larger conduction channel transparencies can give rise to weak, but measurable, higher order harmonics in the Josephson energy~\cite{willsch2024josephsonharmonics,kim2025seriesinductance}.
A channel of transparency $T$ gives a contribution to the Josephson energy of the form 
\begin{align}
U_T(\phi)
=
U_T^{(0)}
-
\sum_{p\geq1}
E_{J,\mathrm{ch}}^{(p)}(T)
\cos(p\phi),
\label{eq:app-single-channel-energy}
\end{align}
for \(E_{J,\mathrm{ch}}^{(p)}(T)\) given explicitly in Ref.~\cite{willsch2024josephsonharmonics}.
Summing over all channels thus gives a qubit Hamiltonian of the form
\begin{align}
H_{\rm phase}
=
4E_C(n-n_g)^2
-
\sum_{p\geq1}
E_J^{(p)}\cos(p\phi),
\label{eq:app-harmonic-phase}
\end{align}
where $E_J^{(p)}$ is the total $p$-th Josephson harmonic~\cite{willsch2024josephsonharmonics}.
Note that in the main text we use the shorthand $E_J = E_J^{(1)}$ and $E_{J,\mathrm{ch}} = E_{J,\mathrm{ch}}^{(1)}$.
By performing transmon spectroscopy Refs.~\cite{willsch2024josephsonharmonics} and \cite{kim2025seriesinductance} estimate the ratio $|E_J^{(2)}/E_J^{(1)}|$ in their devices.

For their most homogeneous device (KIT-CD3) Ref.~\cite{willsch2024josephsonharmonics} finds $|E_J^{(2)}/E_J^{(1)}|\simeq 0.024$.
Using Eq.~\eqref{eq:app-single-channel-energy}, the authors argue that this value requires at least one channel with transparency $T_{\max}\geq T_{\min} \simeq0.298$.
Such channel corresponds to $E_{J,\mathrm{ch}}^{(1)}/\Delta\ge0.0811$.
Using the reported KIT-CD3 device parameters of $E_J/\Delta\simeq0.288$~\cite{willsch2024josephsonharmonics} (assuming $\Delta/h\simeq45~{\rm GHz}$), we thus estimate $f_{\max}=E_{J,\mathrm{ch}}^{(1)}/E_{J}^{(1)}\ge0.28$.

Contributions from stray inductances in series with the junction can result in the intrinsic second order harmonic being lower than its measured value~\cite{willsch2024josephsonharmonics,kim2025seriesinductance}.
For a fitted $0.5$nH inductance, Ref.~\cite{willsch2024josephsonharmonics} provides a lower bound of $T_{\min}\simeq 0.096$.
The authors note, however, that such a model provides a worse fit to their data than a model without a stray inductance.
We find a channel with transparency $0.096$ gives $f_{\max}\ge0.085$ for their device.

Ref.~\cite{kim2025seriesinductance} singles out the contribution of stray inductances in their devices by performing spectroscopy of nearly symmetric SQUID loops with varying junction areas.
The authors find that stray inductances provide the dominant contribution to the measured second order harmonic in their devices, and after removing the effects of stray inductances, $E_J^{(2)}/E_J^{(1)}<0.001$~\cite{kim2025seriesinductance}.
The individual-junction Josephson energies reported for the five devices on Chip A of Ref.~\cite{kim2025seriesinductance} are $E_J/h=84$, $125$, $167$, $203$, and $231\,{\rm GHz}$.
Repeating the calculation described in Ref.~\cite{willsch2024josephsonharmonics} for these values, we estimate that $f_{\max}\lesssim0.026-0.044$ depending on the device.

We summarize all these values in Table~\ref{table:infered-f}.
Given this range, we consider $f_{\max}$ between $0.03$ and $0.3$ in the main text, with the former being more consistent with Ref.~\cite{kim2025seriesinductance} and the latter with Ref.~\cite{willsch2024josephsonharmonics}.
It remains an open question to what degree these differing results stem from different fabrication techniques versus different measurement techniques~\cite{kim2025seriesinductance}.

\ifSubfilesClassLoaded{\bibliography{refs.bib}}{}

\end{document}

\fi
\end{document}